%% file: main.tex
\documentclass{aa}

\usepackage{graphicx}
\usepackage{txfonts}
\usepackage{amsmath}
\usepackage{subcaption}
\usepackage{placeins}
\usepackage{xcolor}
\usepackage[colorlinks=true,citecolor=blue,linkcolor=blue,urlcolor=blue]{hyperref}

\AtBeginDocument{\nolinenumbers\let\linenumbers\relax}

\newcommand{\bell}{B_{\ell}}           
\newcommand{\healpix}{\textsc{HEALPix}}
\newcommand{\nside}{N_{\mathrm{side}}}
\newcommand{\furax}{\textsc{furax}}
\newcommand{\toast}{\textsc{toast}}
\newcommand{\stokes}{\textit{I},\,\textit{Q},\,\textit{U}}
\newcommand{\vc}[1]{\boldsymbol{#1}}         
\newcommand{\uvec}[1]{\hat{\boldsymbol{#1}}} 
\newcommand{\tvec}[1]{\tilde{\boldsymbol{#1}}} 
\newcommand{\mat}[1]{\mathsf{#1}}            
\newcommand{\rot}{\boldsymbol{R}}            

\begin{document}

   \title{Real-space convolution for precision cosmology}

   \subtitle{} 

   \input{authors}

   \date{Received <date>; accepted <date>}

   \abstract
   {Next-generation cosmic microwave background (CMB) experiments aim to measure the tensor-to-scalar ratio $r$ with an uncertainty of about $10^{-3}$ or below.
   A detection at this level has to be validated with simulations, which require an accurate model of the instrument and of its sky response pattern, and the beam in particular.
   We present a general convolution method acting on the sky in real space at the level of the time-ordered data (TOD).
   The method takes this sky response pattern as a pixelized map, so it applies to arbitrary patterns and needs neither a parametric model nor a harmonic representation of the beam.
   It applies to any scan strategy and sky coverage, and its computational cost depends on the number of beam pixels and not on the band limit or the asymmetry of the beam.
   The simulated TOD reproduce the convolution in harmonic space for both symmetric and asymmetric beams, with errors dominated by extra smoothing due to the interpolation procedure, which our mapmaking removes, and otherwise subdominant to the subpixel error of the mapmaking.
   When projected on the sky using a standard mapmaking procedure, these simulations result in clearly discernible leakage from temperature to polarization and from $E$- to $B$-modes for asymmetric beams, but are free of such an effect for symmetric beams down to the subpixel errors, corresponding to the effective error on $r$ of order $10^{-5}$, which is below the science goals of ongoing and forthcoming CMB experiments.
   The method can be extended to sidelobes, a beam dependence on the half-wave plate angle, pointing errors, and other sky-dependent effects.
   Thus, it provides a single forward model in which the instrument observes the sky with all its known imperfections, for CMB experiments and any other telescope whose response, e.g., the point spread function, is known in real space.}


   \maketitle

\input{sections/introduction}
\input{sections/method}

\input{sections/validation}

\input{sections/leakage}
\input{sections/conclusion}

\begin{acknowledgements}
   The authors would like to thank the \textsc{SciPol} team for useful discussions and feedback during the project.
   
   This work was carried out within the \textsc{SciPol} project (\href{https://scipol.in2p3.fr}{scipol.in2p3.fr}), supported by the European Research Council (ERC) under the European Union’s Horizon 2020 research and innovation program (Grant Agreement No.~101044073, PI: J. Errard). 
   Computations were performed on the \textit{Jean Zay} supercomputer at IDRIS, using HPC resources provided by GENCI under allocations 2024-AD010414161R2, 2025-A0190416919 and 2026-AD010416919R2.
   This research used resources of the National Energy Research Scientific Computing Center (NERSC), a Department of Energy User Facility (HEP project mp107 2023-2026).
   This work has also received funding from the European Union’s Horizon 2020 research and innovation program under grant agreement no. 101007633 \emph{CMB-Inflate}.
   The authors acknowledge the use of \texttt{Claude}, a large language model developed by Anthropic, in refinement of the developed code and language editing of the manuscript.
   The authors take full responsibility for the methods, developed code, and for the content of the manuscript.
\end{acknowledgements}

\bibliographystyle{aa}
\bibliography{refs}

\begin{appendix}
\input{sections/appendix_spin2}
\input{sections/appendix_clustering}
\input{sections/appendix_healpix}
\input{sections/appendix_other_interp}
\input{sections/appendix_pointing}
\end{appendix}

\end{document}

%% file: authors.tex
%

\author{%
        A.~Basyrov\inst{1}\corrauth{basyrov@apc.in2p3.fr}
        \and J.~Errard\inst{1}
        \and R.~Stompor\inst{1}
        }

\institute{%
       Universit\'e Paris Cit\'e, CNRS, Astroparticule et Cosmologie, F-75013 Paris, France
        }

%% file: sections/introduction.tex
\section{Introduction}
\label{sec:intro}

The anisotropies of the cosmic microwave background (CMB) in temperature and polarization have constrained the parameters of the $\Lambda$CDM cosmological model at the sub-percent level \citep{Planck2020VI, Louis2025, Camphuis2026}.
Cosmic inflation, a phase of accelerated expansion in the very early Universe, is the standard theory of the origin of the primordial perturbations from which the anisotropies grew.
Inflation generates two types of perturbations, the scalar density perturbations and a background of primordial gravitational waves, i.e., tensor perturbations, whose amplitude relative to the scalar ones is called the tensor-to-scalar ratio $r$.
In the inflationary picture, the gravitational waves are the only source of the curl part of the CMB polarization, the primordial $B$-modes, because scalar perturbations produce only the curl-free $E$-modes \citep{Kamionkowski1997, Seljak1997}.
The search for primordial $B$-modes has so far set an upper limit $r < 0.034$ at 95\% confidence \citep{Balkenhol2026}, while the $R^2$ inflation model \citep{Starobinsky1980, Mukhanov1981}, which agrees with the Planck data, predicts $r \simeq 12/N_*^2 \approx 4 \cdot 10^{-3}$ for $N_* \approx 54$ e-folds of inflation \citep[Eq.~48]{Planck2020X}.
The next generation of experiments targets this level, with a forecast uncertainty $\sigma(r=0) = 1.2 \cdot 10^{-3}$ for the ground-based Simons Observatory (SO) \citep{SO2026} and a requirement $\delta r < 0.002$ on the total uncertainty of the LiteBIRD satellite, systematic effects included \citep{LiteBIRD2026}.

A CMB instrument records time-ordered data (TOD), the time sequence of samples for each detector.
A typical analysis chain combines the TOD of all detectors into maps of the Stokes parameters $I$, $Q$, and $U$, removes the Galactic foregrounds from the maps by their frequency dependence, and derives cosmological constraints, e.g., on $r$, from the statistics of the cleaned maps.
Instrumental effects anywhere along this chain can bias the measured $r$, and this bias has to stay well below the targeted uncertainty.
Therefore, any measurement of $r$ at this level has to be validated with simulations, which generate the TOD with the instrumental effects included and process them through the same analysis as the real data, as done for example in \citet{BICEPKeck2021}, \citet{Dachlythra2025}, and \citet{Stellati2026}.
Because the input sky and the instrument are known in a simulation, the bias is measured against this ground truth.
The bias measured in this way is only as accurate as the model of the instrument that was used in the TOD generation.

The TOD generation also has to reproduce how the instrument samples the sky.
While the standard mapmaking assumes that the sky signal is constant across a sub-beam size pixel, the actual sky varies inside the pixel, and this mismatch, called the subpixel error, can bias the maps \citep[e.g.,][]{Naess2023, Planck2013VII, Planck2020LVII}.
A simulation reproduces this error only when it generates each sample from the sky at its own pointing, as the real instrument observes it.

Besides the pointing of each sample, the TOD generation has to model the response function of the telescope, the angular response of a detector to the sky, hereafter referred to as the beam.
Each sample of the TOD is the convolution of the sky with the beam, evaluated at the pointing of the sample and at its orientation angle, i.e., the orientation of the detector about the line of sight.
For an azimuthally symmetric beam, this convolution reduces to a multiplication of the harmonic coefficients of the sky by the beam transfer function $B_\ell$.
An on-axis, azimuthally symmetric telescope, however, does not in general produce a symmetric polarized beam, because the beam has an ellipticity along the polarization axis of the detector and a response to the orthogonal polarization \citep{Hu2003}.
The beams of real telescopes depart from this symmetry by an amount that depends on their optics.
The elliptical Gaussians fitted to the Planck beams have a ratio of major to minor axis of up to 1.4 for the scanning beams of individual detectors of the Low Frequency Instrument at 44\,GHz \citep{Planck2016IV}, and still up to 1.2 for the effective beams of the 100\,GHz maps \citep{Planck2013VII}, although these beams average the scanning beams over the orientations at which the scan observes each pixel.
An elliptical Gaussian is itself a simplified model of a real beam, which also has sidelobes and a structure that such a fit does not describe.
\citet{Duivenvoorden2019} demonstrated that a physical-optics model of the full beam of a simulated satellite telescope produces $B$-mode systematics that differ significantly from those of an elliptical Gaussian.

Such an asymmetric beam couples temperature to polarization ($T \to P$) and $E$- to $B$-modes ($E \to B$) on the map level, unless the analysis accounts for it \citep[e.g.,][]{Hu2003, Shimon2008, King2026}.
The coupling depends on the orientations at which the scan observes each pixel, and even a scan that observes every pixel at every orientation leaves a coupling from temperature to $B$-modes unless the asymmetry of the beam is aligned with or perpendicular to the polarization direction of the detector \citep{Wallis2014}.
A correction with the transfer function $B_\ell$ of a symmetric beam removes the smoothing but not this coupling, which has to be computed from the real beam and the scan as was argued by \citet{Hivon2017}.
A small coupling can already bias $r$, because the leaking temperature and $E$-mode signals are much brighter than the primordial $B$-modes.
The best-fit $\Lambda$CDM spectra of \citet{Planck2020VI} exceed the primordial $B$-mode spectrum for $r = 10^{-3}$ by about eight orders of magnitude in temperature and by three to five orders of magnitude in $E$-modes, over the scales $\ell \lesssim 200$ where the primordial signal is searched for.
Many experiments reduce such spurious polarization at the instrument level with a rotating half-wave plate (HWP).
An ideal rotating HWP modulates only the polarized signal and hence separates it from the unpolarized one, but the interaction of the HWP with a realistic beam that has cross-polarization and sidelobes leaves significant $B$-mode residuals \citep{Duivenvoorden2021}.
Thus, the bias that the beam produces on the polarization spectra and on $r$ comes from the asymmetry of the real beam and from the part of its structure that a simplified beam model does not describe.

Current CMB experiments estimate this bias either analytically or with simulations.
The high-$\ell$ Planck likelihood \texttt{Plik} corrects the $TE$ and $EE$ spectra for the $T \to P$ leakage of the beams with templates that \texttt{QuickPol} computes analytically from the beams of the detectors and the orientation statistics of the scan \citep{Hivon2017, Planck2020V}, and the simulations of the NPIPE reprocessing of the Planck data convolve the CMB with harmonic expansions of the asymmetric scanning beams at the level of individual samples \citep{Prezeau2010, Planck2020LVII}.
ACT measures the $T \to P$ leakage of its beams on maps of Uranus as a transfer function in harmonic space, and propagates the uncertainty of this measurement to the power spectra with simulated realizations of it \citep{Louis2025}.
BICEP/Keck filters the leading-order modes of the difference between the beams of paired detectors out of the TOD, in a procedure called ``deprojection'' \citep{BICEP2_2015}, and estimates the leakage that remains with simulations that convolve the Planck temperature map with the measured beam map of each detector \citep{BICEP2Keck2019}.
Propagated through the likelihood, the leakage that these simulations measure biases $r$ by $\Delta r = (1.5 \pm 1.1) \cdot 10^{-3}$, below the statistical uncertainty $\sigma(r) = 0.009$ of the data \citep{BICEPKeck2021}.
A bias of this size is comparable to the uncertainty that SO and LiteBIRD target.
Hence, next-generation experiments have to quantify this bias accurately, not only bound it, and a complete characterization of an arbitrary beam requires simulating the TOD with the real response of the instrument, i.e., convolving the sky with its measured response pattern at every sample.

Several methods exist that describe the effect of the beam without a convolution for every sample.
\texttt{FEBeCoP} computes an effective beam for each pixel of the map from the scanning beams of the detectors and the full pointing history, and convolves sky maps with these effective beams in pixel space \citep{Mitra2011}.
For a beam that departs only slightly from azimuthal symmetry, the beam can instead be expanded about a circular Gaussian (leaving out the far sidelobes), so that each sample becomes a combination of the smoothed sky and its first and second derivatives \citep{Mirmelstein2021}.
Such expansions at first order, combined with maps that store the statistics of the scan orientations for each pixel, are able to provide the maps of systematic effects without generating the TOD \citep{Wallis2017, McCallum2021}, also for an instrument with a rotating HWP \citep{Takase2025}.
\citet{Demay2026} combine these orientation maps instead with the harmonic coefficients of the beam and of the sky, and obtain beam-convolved maps that agree to numerical precision with a convolution at each sample, once the pointing of each sample is moved to the center of its pixel.
Because these methods describe the scan by the statistics of each pixel, they apply to effects that are fixed in the frame of the instrument and change only along the scan \citep{McCallum2022}, and they do not resolve the subpixel effects, e.g., the distribution of samples inside the pixel \citep{Mitra2011}.
Therefore, these methods allow one to study such effects at the map level, but the effects that vary in time or arise inside a pixel can only appear in a sample-level simulation.

Methods that generate the TOD compute the convolution either in harmonic space or in real space.
The harmonic approach, called total convolution, expands the sky and the beam in spherical harmonics with coefficients $a_{\ell m}$ and $b_{\ell m}$, and it is exact as long as both are band-limited \citep{Challinor2000, Wandelt2001}.
It computes the convolved sky for a grid of positions and orientations of the beam and obtains the TOD by interpolating this grid at the pointing of each sample, as implemented in the \texttt{totalconvolver} of the Planck \texttt{LevelS} pipeline \citep{Reinecke2006}, in \texttt{conviqt} \citep{Prezeau2010, Galloway2023b}, in \texttt{beamconv} \citep{Duivenvoorden2019}, and in the \texttt{totalconvolve} module of \texttt{ducc0} \citep{Reinecke2023}, which is used in the LiteBIRD simulation framework \citep{Tomasi2025}.
The beam enters through its coefficients $b_{\ell m}$ truncated at an azimuthal index $m_{\max}$, so the convolution describes the azimuthal structure of the beam only up to this index, and the cost of the grid grows as $\mathcal{O}(\ell_{\max}^3 m_{\max})$, where $\ell_{\max}$ is the band limit of the sky and the beam \citep{Wandelt2001, Prezeau2010}.
Hence, a beam with fine structure requires a high $m_{\max}$ and $\ell_{\max}$, which increases the cost of the convolution.
For example, the BeyondPlanck analysis of the Planck LFI data \citep{Andersen2023} computes it with \texttt{conviqt} for the far sidelobes but not for the main beam, which would require a much higher $\ell_{\max}$ \citep{Galloway2023b}.

In real space, the convolution of each sample is a sum of the sky multiplied by the beam over the area that the beam covers.
\citet{Wehus2009} computed the TOD of WMAP in temperature in this way, summing over the sky pixels within the main lobe of the beam and interpolating the measured beam maps to their centers, and hence re-estimated the WMAP beam transfer functions without symmetrizing the beams.
The beam map simulations of BICEP/Keck instead convolve a flat projection of the sky map with the measured beam map of each detector once for each rotation of the telescope about its boresight, and interpolate the convolved map along the scan \citep{BICEP2_2015}.
This works because at the South Pole the sky does not rotate, so for a fixed rotation of the telescope each detector observes every location on the sky with one orientation only.
These conditions do not hold for a spinning satellite, for a ground-based telescope away from the South Pole, or for a field too large for a flat-sky projection.

Therefore, the validation of current and future analysis methods on realistic simulated data requires a precise and general convolution at the level of the TOD.
Such a forward model has to include the polarized response of the beam and use the measured beam map without an expansion that truncates its structure.
Because this model works at the TOD level, it can also include effects that vary during the observation, e.g., the modulation of the polarization by a rotating HWP.
In addition, since it evaluates the sky at the exact pointing of each sample, just as the real instrument observes the continuous sky, the mapmaking of the simulated TOD reproduces the subpixel effects of the real data.

In this paper, we present such a forward model, a real-space convolution of the sky with the beam at each sample.
It uses the beam in the form in which it is measured, a pixelized beam map, which we call the beam pixel map.
Such maps are typically measured on planets, as for WMAP \citep{Hill2009}, Planck \citep{Planck2013VII, Planck2016IV}, and ACT \citep{Lungu2022}, or with a drone-mounted source, as for example was done for the SO Small Aperture Telescopes (SATs) by \citet{Dachlythra2026}.
Each Stokes parameter can have its own beam pixel map, and the method rotates these maps to the pointing and orientation angle of every sample, with the correction of the polarization frame that this rotation requires, so the orientation of the beam on the sky follows the scan strategy and can change from sample to sample.
The method then interpolates the sky map at the rotated beam pixels.
At each sample, the real-space convolution method reads only the part of the sky map that the beam covers on the curved sky, so it applies to any scan strategy and to any observed field.
The method is not specific to the CMB or to the measurement of $r$, and it simulates the observation of any sky map by any telescope whose response is known as a pixelized map.
Hence, the method applies to any precision experiment that has to quantify how its instrument observes the sky.

We find that the real-space convolution reproduces the convolution in harmonic space for both symmetric and asymmetric beams, to a precision limited by the mapmaking, and that it resolves the leakage of an asymmetric beam orders of magnitude above the precision of the simulation.
We describe the method in Sect.~\ref{sec:method}, including the rotation of the beam pixel map, the correction of the polarization frame, the clustering of the beam pixels, the interpolation of the sky, and the HWP modulation.
In Sect.~\ref{sec:validation}, we validate it against the harmonic convolution with Gaussian beams and against the total convolution of an asymmetric beam, and in Sect.~\ref{sec:leakage}, we measure the $T \to P$ and $E \to B$ leakage of a symmetric and an elliptical beam.
We present our conclusions in Sect.~\ref{sec:conclusion}.

%% file: sections/method.tex
\section{Method}
\label{sec:method}

\subsection{Real-space beam convolution}
\label{sec:method:core}

The real-space convolution computes each sample of the TOD as the convolution of the sky with the instrument response function, evaluated at the pointing and orientation angle of that sample.
For each sample, we rotate a pixelized map of this response to the pointing and orientation angle of the sample, read the sky map in the direction of each rotated pixel, and sum the sky values multiplied by the response.
This operation is linear in the sky map and applies to any instrument response function and any scanning strategy.

In particular, the beam is supplied as a pixelated two-dimensional map, called beam pixel map. It consists of a set of $S$ beam pixels, each with a direction $\uvec{n}_s$ in the beam frame, which we call a beam node, and a weight $b_s$, i.e., the response of the beam at $\uvec{n}_s$ times the solid angle of the pixel.
The beam pixel map is stored once in its own frame, as a fixed pattern of angular offsets measured from the central pixel, which sits at zero offset $(0,0)$.
The sky is a \healpix\ \citep{Gorski2005} map $m$ with the Stokes components \stokes, whose pixels are at least twice the size of the beam pixels, as further discussed in Sect.~\ref{sec:method:interp:moments}.
We supply each Stokes component with its own beam pixel map with weights $b_s^{\{I,Q,U\}}$ and pixel directions $\uvec{n}_s^{\{I,Q,U\}}$ respectively.
We use this diagonal form for simplicity, and the off-diagonal terms, such as $b_s^{IQ}$ or $b_s^{UI}$, which couple the signal of one Stokes component to another, can be trivially added if needed.

For a time sample $t$, let $(\theta_t,\phi_t)$ be the pointing of the detector, i.e., the direction of the beam center on the sky, and $\psi_t$ its orientation angle, i.e., the orientation of the detector about the line of sight measured from the local north.\footnote{For a single detector at the center of the focal plane the pointing coincides with the boresight of the telescope, and the method extends to several detectors, each with its own pointing offset from the boresight.}
The TOD sample value $d_{t}$ for one Stokes component can then be written as:
\begin{equation}
   d_t = \sum_{s} b_s \,
         m\!\left[\, \rot(\theta_t,\phi_t,\psi_t)\,\uvec{n}_s \,\right],
   \label{eq:core}
\end{equation}
where $\rot(\theta_t,\phi_t,\psi_t)$ is the compound rotation that recenters the beam pixel map to the pointing of the detector and turns it by the orientation angle, and $m[\,\cdot\,]$ denotes the interpolation of the map at the rotated direction, described in Sect.~\ref{sec:method:interp}.
The rotation carries the central beam pixel onto the pointing of the detector, and the surrounding pixels carry the beam pattern as offsets from that center.
Each rotated direction $\rot\,\uvec{n}_s$ falls arbitrarily in \healpix\ pixels, so $m[\,\cdot\,]$ has to interpolate between them, and for the polarized components $Q,U$ it additionally carries the spin-2 frame correction detailed in Sect.~\ref{sec:method:spin2}.

In this work we assume that the polarization angle of the detector coincides with its orientation angle $\psi_t$, and an offset between the two would add one fixed rotation.
For a polarization-sensitive detector, we can then combine the TODs of the three Stokes components into a single one as:
\begin{equation}
    \label{eq:tod_total}
    d_{t} = d_t^I + d_t^Q\cos2\psi_t + d_t^U \sin 2 \psi_t,
\end{equation}
where $d_t^{I,Q,U}$ are the respective TODs generated for \stokes\ Stokes component. 

The rest of this section describes the parts of Eq.~(\ref{eq:core}) in turn.
Section~\ref{sec:method:rotation} constructs the rotation $\rot$, and Sect.~\ref{sec:method:spin2} the spin-2 correction that brings the $Q,U$ read from the sky map into one frame before they are summed.
Section~\ref{sec:method:clustering} reduces the number of terms in the sum over beam pixels while it preserves the beam, and Sect.~\ref{sec:method:interp} describes the interpolation $m[\,\cdot\,]$ of the sky map.
Section~\ref{sec:method:hwp} applies the modulation of an HWP to the output of the convolution, and Sect.~\ref{sec:method:impl} provides the cost of the whole convolution.

\subsection{Pointing and Rodrigues rotation}
\label{sec:method:rotation}

The rotation $\rot$ of Eq.~(\ref{eq:core}) carries the beam pattern to the pointing of the detector, and it has to be a rotation of the sphere, since a plain coordinate shift $(\theta,\phi)\mapsto(\theta-\theta_c,\phi-\phi_c)$ would distort the beam pattern.
On the sphere a longitude step $\Delta\phi$ spans an angular distance $\sin\theta \,\Delta\phi$, so an equal coordinate offset covers a different angular distance at each colatitude and degenerates at the poles.

A rotation is an isometry of the sphere and so preserves both the beam shape and the orientation of the beam frame relative to the beam at any pointing.
The compound rotation factorizes into two successive Rodrigues rotations $\rot = \rot_\psi\,\rot_c$.
The first, $\rot_c$, recenters the beam by carrying the beam center direction $\uvec{n}_c$ onto the pointing of the detector $\uvec{n}_d=\uvec{n}_d(\theta_t,\phi_t)$, parallel-transporting the beam frame along the great circle arc joining the two directions.
Its axis is the unit vector $\uvec{k}$ normal to both:
\begin{equation}
   \uvec{k} \equiv \frac{\uvec{n}_c \times \uvec{n}_d}{|\uvec{n}_c \times \uvec{n}_d|},
\end{equation}
and its angle is the angular separation $\alpha = \arccos(\uvec{n}_c\cdot\uvec{n}_d)$.
Rather than assembling a rotation matrix, $\rot_c$ acts on any beam-pixel direction $\uvec{n}_s$ through the Rodrigues rotation formula:
\begin{equation}
   \rot_c\,\uvec{n}_s
      = \uvec{n}_s\cos\alpha
      + (\uvec{k}\times\uvec{n}_s)\,\sin\alpha
      + \uvec{k}\,(\uvec{k}\cdot\uvec{n}_s)\,(1-\cos\alpha),
   \label{eq:rodrigues}
\end{equation}
which rotates $\uvec{n}_s$ by $\alpha$ around $\uvec{k}$ and is evaluated directly for every beam pixel.

\begin{figure}
    \centering
    \includegraphics[width=\columnwidth]{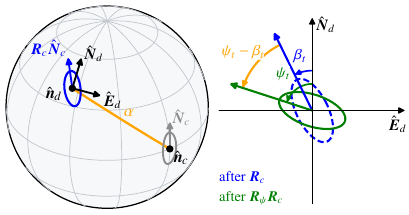}
    \caption{Two steps of the compound rotation $\rot=\rot_\psi\rot_c$ for an elliptical beam.
    Left: The sphere seen from outside.
    The rotation $\rot_c$ carries the beam center $\uvec{n}_c$ along the great circle arc with the angular separation $\alpha$ to the pointing of the detector $\uvec{n}_d$.
    Right: The tangent plane at $\uvec{n}_d$ seen from outside of the sphere.
    After $\rot_c$ (dashed blue) the beam north lies at the angle $\beta_t$ from the local north $\uvec{N}_d$.
    The rotation $\rot_\psi$ turns the beam by $\psi_t-\beta_t$ (orange) into the solid green beam outline, whose north lies at $\psi_t$ from $\uvec{N}_d$.
    The beam keeps its shape under both rotations, and its final orientation relative to the local north is $\psi_t$ at any pointing.}
    \label{fig:rodrigues}
\end{figure}

The recentering $\rot_c$ preserves the shape of the beam, but not the angle between the beam frame and the local meridian.
Figure~\ref{fig:rodrigues} illustrates both rotations for an elliptical beam.
In the left panel, the beam center north vector $\uvec{N}_c$ arrives at the pointing of the detector as $\rot_c\uvec{N}_c$, which in general differs from the local north $\uvec{N}_d$.
We call the angle between the two the parallactic-angle offset $\beta_t$.
We measure it, as the orientation angle $\psi_t$, from north toward west, which is the COSMO (\healpix) convention\footnote{\url{https://healpix.sourceforge.io/html/intro_HEALPix_conventions.htm}} of the input maps.
We compute $\beta_t$ from the components of $\rot_c\uvec{N}_c$ along the north $\uvec{N}_d$ and east $\uvec{E}_d$ basis vectors at the pointing of the detector as:
\begin{equation}
   \beta_t = \arctan\!\big(-\rot_c\uvec{N}_c\cdot\uvec{E}_d,\;
                            \rot_c\uvec{N}_c\cdot\uvec{N}_d\big),
   \label{eq:beta}
\end{equation}
where the minus sign on the east component makes the angle grow toward west.
The second rotation, $\rot_\psi$, spins the beam around the axis $\uvec{n}_d$ by the angle $\psi_t-\beta_t$.
It has the same form as Eq.~(\ref{eq:rodrigues}), built with $\uvec{n}_d$ and $\psi_t-\beta_t$ in place of $\uvec{k}$ and $\alpha$, and it is a right-handed rotation about the outward direction $\uvec{n}_d$.
As the right panel of Fig.~\ref{fig:rodrigues} shows, subtracting $\beta_t$ brings the beam north to the angle $\psi_t$ from $\uvec{N}_d$, so $\psi_t$ is applied relative to the local sky frame rather than the transported beam frame.
After both rotations the beam pixel map lies in the detector frame, whose axes are turned by $\psi_t$ from the local north at the pointing of the detector.
We apply the two rotations to each beam pixel in turn and read the sky map at the rotated direction $\rot\,\uvec{n}_s$ at once, so the set of rotated directions is never stored.

\subsection{Polarization and the spin-2 correction}
\label{sec:method:spin2}

The Stokes parameters $Q$ and $U$ are spin-2 quantities, defined relative to the local meridian, the great circle that passes through the point on the sphere and the celestial pole.
This meridian is oriented differently at the sky pixel and at the pointing of the detector, and the $Q,U$ of different pixels can be summed only in one common frame.
We take this frame to be the local sky frame at the pointing of the detector, so the $Q,U$ read from the sky map are rotated into it before they are weighted with $b_{s}$ and accumulated in the sum of Eq.~(\ref{eq:core}).
The angle of that rotation, $\delta$, is the change in orientation of the polarization frame when it is carried (parallel transported) along the great-circle arc from the pixel to the pointing of the detector.
Its construction from the two pointings is presented in Appendix~\ref{app:spin2}.
Because $Q,U$ have spin~2, the contribution of the pixel is rotated by $2\delta$.
Writing $c_{2\delta}\equiv\cos 2\delta$ and $s_{2\delta}\equiv\sin 2\delta$, we can define:
\begin{align}
   Q' &= \phantom{-}Q\,c_{2\delta} + U\,s_{2\delta}, \\
   U' &= -Q\,s_{2\delta} + U\,c_{2\delta},
\end{align}
where $Q'$ and $U'$ are the Stokes components in the local sky frame at the pointing of the detector.
Equation~(\ref{eq:tod_total}) then turns the accumulated $d_t^Q$ and $d_t^U$ by $\psi_t$ into the detector frame, where the detector measures the component along its polarization direction.

Evaluating $\delta$ is numerically delicate.
Its exact expression (Appendix~\ref{app:spin2}) carries a factor $1/\sin\beta$, where $\beta$ is the angular separation between the pixel and the pointing of the detector.
This factor diverges as $\beta\to0$, which is the regime that dominates here (because every beam pixel lies within a beam radius of the pointing of the detector).
A direct evaluation also subtracts nearly equal quantities, and so loses significant digits due to catastrophic cancellation, i.e., the agreeing leading digits of two close floating-point numbers cancel in the subtraction and leave a result dominated by rounding error.
We avoid both problems by never forming $\delta$ and instead evaluating $c_{2\delta}$ and $s_{2\delta}$ in closed form as:
\begin{equation}
   c_{2\delta}=\frac{D^{2}-N^{2}}{D^{2}+N^{2}},
   \qquad
   s_{2\delta}=\frac{2\,N D}{D^{2}+N^{2}},
   \label{eq:spin2-c2d-s2d}
\end{equation}
where $N$ and $D$ are the numerator and denominator of $\tan\delta$ from Eq.~(\ref{eq:app:tandelta}), given in Eqs.~(\ref{eq:app:N}) and (\ref{eq:app:D}) in terms of $\cos\theta$, $\sin\theta$ and $\phi$ of the two pointings.
The identities used to reach this form cancel the $1/\sin\beta$ factor analytically and remove every subtraction of nearly equal terms, as derived in Appendix~\ref{app:spin2}.
Equation~(\ref{eq:spin2-c2d-s2d}) stays well conditioned as $\delta\to0$, where $(N,D)\to(0,D)$ and $(c_{2\delta},s_{2\delta})\to(1,0)$.

Because the correction is applied to every $Q,U$ beam pixel at every sample, its cost most directly sets the throughput of the polarized convolution, so we minimize its cost per beam pixel.
Per pixel, Eq.~(\ref{eq:spin2-c2d-s2d}) costs a handful of multiplications and additions, a single division, and one trigonometric evaluation for the half-angle of the longitude difference $\Delta\phi$ between the two pointings.
The expression on purpose does not invoke any inverse trigonometric functions, which are the most expensive of the transcendental operations.
A further measure reduces the cost, since $c_{2\delta}$ and $s_{2\delta}$ depend only on the sky pixel and the pointing of the detector, not on the beam pixel, so the pair computed for a given sky pixel is stored and reused by every other beam pixel of the same sample that maps to it, rather than being recomputed.

\input{sections/clustering}

\input{sections/interpolation}

\subsection{Half-wave plate modulation}
\label{sec:method:hwp}

A polarization modulator such as a rotating HWP modulates the polarized part of the signal and leaves the intensity unchanged, which separates the two in the mapmaking.
An HWP modulates the polarized part at four times its rotation frequency.
The convolution of Eq.~(\ref{eq:core}) provides the Stokes components of each sample in the local sky frame at the pointing of the detector, $Q = d_t^Q$ and $U = d_t^U$ of Eq.~(\ref{eq:tod_total}), and an ideal HWP modulates them \citep{TsangKingSang2026} as:
\begin{align}
    \label{eq:HWP_modulation}
    Q' &=  Q \cos 4\varphi_t + U \sin 4\varphi_t,  \\
    U' &= - Q \sin 4\varphi_t + U \cos 4\varphi_t, \nonumber 
\end{align}
where $\varphi_t$ is the rotation angle of the HWP at sample $t$, measured in the detector frame from the polarization direction of the detector.
Hence, in the polarized terms of Eq.~(\ref{eq:tod_total}) the HWP turns the polarization angle of the measurement from $\psi_t$ to $\psi_t + 2\varphi_t$, while the orientation of the beam on the sky stays at $\psi_t$.

We apply the modulation of an ideal HWP after the convolution, which assumes that the HWP acts on the signal already convolved with the beam and that its properties do not change across the beam, with frequency, or with the angle of incidence.
A non-ideal HWP leaks intensity into polarization, mixes $Q$ and $U$, and couples with the cross-polar response of the beam, as was shown by \citet{Duivenvoorden2021}, \citet{Patanchon2024}, and \citet{TsangKingSang2026}.

\subsection{Implementation and performance}
\label{sec:method:impl}

The convolution of Eq.~(\ref{eq:core}) is a sum over the beam pixels, and every step described in this section takes a fixed number of operations for each beam pixel and each sample.
Hence, its algorithmic cost scales linearly per detector as:
\begin{equation}
    \mathcal{O}(S \cdot N_t),
\end{equation}
where $S$ is the number of beam pixels and $N_t$ is the number of TOD samples.
The number of TOD samples is determined by the scanning strategy and cannot be reduced without losing precision.
However, the clustering of Sect.~\ref{sec:method:clustering} reduces the number of beam pixels from $S$ to $K_{\mathrm{out}} = n_{\mathrm{main}} + K$, and hence lowers the cost by a factor of several, depending on the beam and the clustering configuration.
When $S$ grows because the beam pixel map is sampled more finely, the number of main lobe pixels $n_{\mathrm{main}}$ grows in proportion to $S$, while the number of clusters $K$ needed for a given accuracy does not, as shown in Sect.~\ref{sec:method:clustering:calib}.
When $S$ grows because the map covers a larger area at the same resolution, $n_{\mathrm{main}}$ stays nearly the same, and $K$ grows with the beam power in the added area.

The code was written in \texttt{Python} and optimized for CPUs, and it is publicly available\footnote{\url{https://github.com/ArtemBasyrov/tod_generation_mapbased_beam}}.
We use \texttt{numba} Just-In-Time compilation for performance.
It can run in parallel with parallel efficiency of $\sim 96\%$.
Performance was tested in double precision on a symmetric Gaussian beam with $\mathrm{FWHM} = 30'$ and beam grid resolution of $1'$.
The sampling was done on an $\nside = 1024$ map with a LiteBIRD-like scanning strategy \citep{LiteBIRD2026} covering the whole sky.
For one CPU core, we have measured $4272$~samples/s for the bilinear interpolation path and $7684$~samples/s for the nearest interpolation path.
The bilinear path is expected to be slower, since it requires reading four sky pixels as compared to one in the nearest interpolation path.

We have also implemented the algorithm in \texttt{JAX} as part of the \furax\footnote{\url{https://github.com/CMBSciPol/furax}} framework \citep{Chanial2026}, which runs it on GPUs.
For the same configuration, the \furax\ implementation of the bilinear path computes about $2\times10^{5}$~samples/s on one NVIDIA A100 GPU.
For the $30'$ beam used in this test, which is comparable to the beams of the SO SATs and of LiteBIRD, these performance numbers translate to roughly 6~min on one CPU core and 8~s on one GPU for one day of observation of one detector at the 19~Hz sampling rate of LiteBIRD \citep{LiteBIRD2026}, and 70~min and 90~s at the 200~Hz sampling rate of SO \citep{Bhimani2024, Haridas2024}.
Each detector and each sample is computed independently, so the TOD generation requires no communication between GPUs, and \furax\ distributes the observations over all GPUs of a job.
Therefore, the throughput grows linearly with the number of GPUs.

%% file: sections/clustering.tex
\subsection{Optimizing beam representation}
\label{sec:method:clustering}

In Eq.~(\ref{eq:core}) we sum over beam pixels for each time sample, so the cost of one $d_t$ value is proportional to the number of beam pixels $S$.
A beam sampled finely enough to resolve its structure carries many thousands of pixels, and the large majority of them sit on the faint outskirts of the pattern, where the weights are small.
This fact can be exploited by reducing the number of these lower-weighted pixels, either by discarding them or by merging them.
However, changing the number and weights of the beam pixels changes the beam itself.
The TOD are nevertheless analyzed as if they had been generated with the full beam pixel map.
Therefore, we want a reduced beam that:
\begin{enumerate}
   \item leaves the angular power spectrum of the maps unbiased after it is corrected with the transfer function of the full beam,
   \item keeps the shape of the full beam, so that it preserves the leakage between the Stokes components that the beam causes and adds none of its own,
\end{enumerate}
and has as few pixels as possible.
We quantify the last demand by the reduction factor $S/K_{\mathrm{out}}$, where $K_{\mathrm{out}}$ is the number of pixels of the reduced beam, and the first two by the metrics that we define below.

The smoothing of the sky by the beam is described by its transfer function $\bell$.
For a beam pixel map, this transfer function can be defined as:
\begin{equation}
   \bell = \sum_s b_s\, P_\ell(\cos\theta_s),
   \label{eq:bell}
\end{equation}
where $\theta_s$ is the angular distance of pixel $s$ from the center of the beam and $P_\ell$ is the Legendre polynomial of degree $\ell$.
For an asymmetric beam Eq.~(\ref{eq:bell}) gives the azimuthal average of its response.
The spectrum of a map smoothed by the beam is proportional to $\bell^2$, so a reduced beam whose transfer function differs from $\bell$ by $\delta\bell$ biases the recovered spectrum by a relative amount $(1+\delta\bell/\bell)^2 - 1 \simeq 2\,\delta\bell/\bell$.
Hence, the first demand requires the reduced beam to preserve the transfer function, and we quantify its change by the relative divergence defined as:
\begin{equation}
   \varepsilon_{\bell} =
      \frac{\mathrm{RMS}_\ell\!\left(\bell^{\mathrm{clust}}-\bell^{\mathrm{orig}}\right)}
           {\mathrm{RMS}_\ell\!\left(\bell^{\mathrm{orig}}\right)},
   \label{eq:bl-divergence}
\end{equation}
where $\bell^{\mathrm{orig}}$ is computed from the full unclustered beam, $\bell^{\mathrm{clust}}$ from the representatives of the candidate setting, and the root mean square runs over multipoles up to $\ell_{\max}=2\nside$.
We normalize the difference by a single number, the root mean square of $\bell$ over these multipoles, which is set by the multipoles where the beam has power.
Normalizing by $\bell$ at each multipole instead would divide by values that fall toward zero above the multipole of the beam scale.
Equation~(\ref{eq:bl-divergence}) measures the beam and not the spectrum, so a bound on $\varepsilon_{\bell}$ corresponds to a bias of the spectrum of about $2\,\varepsilon_{\bell}$ at the multipoles where the beam has power.

The second demand concerns the shape of the beam, because the shape sets the leakage between the Stokes components, as we show in Sect.~\ref{sec:leakage}.
A separate metric is needed, because Eq.~(\ref{eq:bl-divergence}) does not bind the shape at all.
A clustering that reshapes the beam and one that does not can score identically in $\varepsilon_{\bell}$.
The part of the shape that couples temperature into polarization is carried by the $m=\pm2$ multipoles of the beam, defined as:
\begin{equation}
   b_{\ell 2} = \sum_s b_s\,
      \bar{P}^{\,2}_{\ell}(\cos\theta_s)\, e^{-2i\phi_s},
   \label{eq:bl2}
\end{equation}
where $(\theta_s,\phi_s)$ are the geodesic polar coordinates of pixel $s$ about the center of the beam and $\bar{P}^{\,2}_\ell$ is the normalized associated Legendre function.
We then measure the change in the shape as the divergence of that quantity, evaluated for both beams in the same frame, as:
\begin{equation}
    q_2 = \mathrm{RMS}_\ell\!\left(\left|b_{\ell 2}^{\mathrm{clust}}-b_{\ell 2}^{\mathrm{orig}}\right|\right),
   \label{eq:bl2-divergence}
\end{equation}
where the root mean square runs over multipoles spaced logarithmically up to $\ell_{\max}$.
Unlike Eq.~(\ref{eq:bl-divergence}) this metric is absolute rather than relative.
A symmetric beam has no quadrupole of its own, so $b_{\ell 2}^{\mathrm{orig}}$ is a numerical floor there and cannot serve as a denominator.
Both metrics are computed from the beam geometry alone, with no scan data and no TOD generation.

\subsubsection{Beam moments}
\label{sec:method:clustering:moments}

The two metrics measure how much the beam changes, but they do not show which manipulation of the pixels causes the change.
For that we introduce a set of beam moments.
A pixelated beam with weights $b_s$ at separation $\tvec{x}_s$ from the center of the beam can be seen similarly to the distribution of mass, with its moments being weighted averages of successive powers of position.
We measure the separation $\tvec{x}_s$ as the two-dimensional offset of pixel $s$ from the center of the beam in the plane tangent to the sphere at the beam center, instead of as the three-dimensional direction $\uvec{n}_s$.
Throughout this section a tilde marks a vector that lives in that plane, so that a hatted symbol and its tilded counterpart are the same object seen on the sphere and in the tangent plane.
Projecting a patch of a sphere onto a tangent plane can be done in different ways, and the choice of projection matters.
We use the geodesic polar coordinates about the center of the beam, which keep the true angular distance and position angle of every pixel, and Appendix~\ref{app:clustering:projection} shows how a different choice adds a spurious ellipticity.

Following an analogy with the distribution of mass, the beam moments can be defined as:
\begin{equation}
   M^{(0)} \equiv \sum_s b_s ,
   \qquad
   \tvec{\mu} \equiv \sum_s b_s\,\tvec{x}_s ,
   \qquad
   M_{ij} \equiv \sum_s b_s\,x_{s,i}\,x_{s,j},
   \label{eq:moments}
\end{equation}
where $x_{s,i}$ is the $i$-th of the two components of $\tvec{x}_s$, and the indices $i$ and $j$ each run over both.
The beam weights $b_s$ are normalized to the sum of unity $\sum_s b_s = 1$, so these moments are already weighted averages.
Following the mechanical analogy, we can show a distinct physical meaning of each beam moment.
$M^{(0)}$ is the zeroth beam moment, similar to the mass, which fixes the gain of the convolution, which is why it is normalized to unity.
$\tvec{\mu}$ is the first beam moment, similar to the center of mass.
A change in $\tvec{\mu}$ would cause a pointing offset.
$M_{ij}$ are the components of the second beam moment $\mat{M}$, a symmetric $2\times2$ matrix, which is similar to the moment of inertia in mechanical analogy.
The eigenvectors of this matrix are the two main axes of the beam, while its eigenvalues are the squared width along those axes, measuring how elliptical the beam is.

Beam moments serve as a natural tool to describe how good or bad a manipulation with beam pixels is, whether clustering changes any of the said moments as compared to the unclustered beam pixels. To understand why beam moments are a good error measurement, consider the Taylor expansion of map $m$ around the beam center $\uvec{n}_c$ on a tangential flat plane in Eq.~(\ref{eq:core}) up to the second order:
\begin{equation}
    \label{eq:beam-taylor}
    d_t = \sum_s b_s \left( m(\uvec{n}_c) + \sum_i x_{s,i} \partial_i m|_{\uvec{n}_c}
    + \frac{1}{2}\sum_{i,j} x_{s,i} x_{s,j} \partial_i \partial_j m|_{\uvec{n}_c}\right),
\end{equation}
where $\partial_i m|_{\uvec{n}_c}$ are partial derivatives in direction $i$ at a point $\uvec{n}_c$. Substituting elements inside the sum with the beam moments definition from Eq.~(\ref{eq:moments}) we get:
\begin{equation}
    d_t = m(\uvec{n}_c) M^{(0)} + \tvec{\mu} \cdot \nabla m |_{\uvec{n}_c} + \frac{1}{2} \sum_{i,j} M_{ij} \partial_i \partial_j m|_{\uvec{n}_c}.
\end{equation}
Thus, an approximation to the beam is judged by which of its moments change and by how much.
If a clustered beam reproduces the three moments above, it reproduces the TOD of the original beam up to terms of third order in the offsets $\tvec{x}_s$.
The beam moments are used only to quantify the approximation error, and the beam itself is not decomposed into them.

\subsubsection{Naive approach -- truncation}
\label{sec:method:clustering:truncation}

The most direct way to exploit the wide range of weights is to completely cut the pixels below a certain power threshold of the beam.
The pixels are ordered by weight, the brightest ones accounting for a fixed fraction of the total power are kept, and the remainder is discarded.
This solution is cheap and provides a substantial computational win.
Without truncation, the number of pixels inside an angular radius $\theta$ grows as $\theta^2$, whereas the power of, for example, a Gaussian beam, falls as $\exp(-\theta^2/2\sigma^2)$, so each additional ring of pixels retains exponentially less power and costs many more pixels than the one before it.

However, truncation is a crude way of reducing the number of beam pixels, and beam moments characterize exactly how.
First, the zeroth moment $M^{(0)}$, the gain of the beam, loses weights $b_{s}$ of the truncated pixels, so the gain is obviously not conserved.
It can be rectified by renormalization of the retained weights, so that the zeroth moment is preserved, but then it changes the distribution of weights.
Renormalization spreads the weight of the truncated pixels proportionally over the remaining ones.
Next, the beam wings carry little power and yet a substantial share of the second moment, because $M_{ij}$ weights each pixel by the square of its distance from the center, so discarding them changes $\mat{M}$ appreciably.

The same holds for the metrics of Eqs.~(\ref{eq:bl-divergence}) and (\ref{eq:bl2-divergence}).
Let the truncation discard a fraction $f_{\mathrm{cut}}$ of the power, and let us split the beam pixels into the retained ones, which carry the weight $1-f_{\mathrm{cut}}$, and the discarded ones, which carry the weight $f_{\mathrm{cut}}$.
The retained pixels with their weights divided by $1-f_{\mathrm{cut}}$ form the truncated and renormalized beam, and we denote its transfer function by $\bell^{\mathrm{trunc}}$.
The discarded pixels with their weights divided by $f_{\mathrm{cut}}$ form a beam of their own, the discarded wing, with the transfer function $\bell^{\mathrm{cut}}$.
Equation~(\ref{eq:bell}) is linear in the weights, so the transfer function of the full beam is the weighted sum of the two, and it can be written as:
\begin{equation}
   \bell = (1-f_{\mathrm{cut}})\,\bell^{\mathrm{trunc}} + f_{\mathrm{cut}}\,\bell^{\mathrm{cut}}.
   \label{eq:trunc-split}
\end{equation}
Solving Eq.~(\ref{eq:trunc-split}) for $\bell^{\mathrm{trunc}}$, we can write the change of the transfer function caused by the truncation as:
\begin{equation}
   \bell^{\mathrm{trunc}} - \bell
   = \frac{f_{\mathrm{cut}}}{1-f_{\mathrm{cut}}}\left(\bell - \bell^{\mathrm{cut}}\right),
   \label{eq:trunc-bell}
\end{equation}
which is exact and holds for any beam.
Thus, the change is the discarded power $f_{\mathrm{cut}}$ times the difference between the transfer functions of the full beam and of its discarded wing, and since $|P_\ell| \le 1$, both of them are bounded by unity.
Therefore, by Eq.~(\ref{eq:bl-divergence}) the divergence of a truncated beam is $f_{\mathrm{cut}}/(1-f_{\mathrm{cut}})$ times a ratio of order unity, set by the shapes of the beam and of its discarded wing.
Equation~(\ref{eq:bl2}) is linear in the weights as well, so for an asymmetric beam the shape changes in proportion to the discarded power too.
Hence, to reach a given divergence $\varepsilon_{\bell}$, a truncated beam has to keep all but a fraction of order $\varepsilon_{\bell}$ of the power, and we compare the number of pixels this leaves with that of clustering in Sect.~\ref{sec:method:clustering:calib}.

\subsubsection{Clustering by weighted spherical k-means}
\label{sec:method:clustering:kmeans}

An alternative to truncation adopted in this work is clustering. 
It allows us to keep all the weights and reduce the pixel number by merging them instead.
The task then becomes to group the $S$ beam pixels into $K \ll S$ clusters whose members lie close together on the sphere, and to represent each group by one direction $\uvec{c}_k$.
We set the number of clusters $K$ with the calibration of Sect.~\ref{sec:method:clustering:calib}.

We can define clustering as an optimization problem following \citet{Dhillon2001}.
We want to find a set of clusters $\{\mathcal{C}_1,\dots,\mathcal{C}_K\}$ and a set of representative unit vectors $\uvec{c}_k$ that would minimize the weighted scatter:
\begin{equation}
   J \equiv \sum_{k=1}^{K}\ \sum_{s\in\mathcal{C}_k} b_s\,
       \big|\,\uvec{n}_s - \uvec{c}_k\,\big|^{2}
     = 2\sum_{s} b_s\,\big(1-\cos\rho_s\big),
   \label{eq:kmeans-objective}
\end{equation}
where $\rho_s$ is the angular separation between pixel $s$ and the representative of its own group $\uvec{c}_k$.
Each pixel $s$ belongs to exactly one cluster $k$, and hence, the sum over $k$ can be dropped in the second part of the equation.
The scatter in Eq.~(\ref{eq:kmeans-objective}) is weighted by the beam weights $b_s$, because a bright pixel misplaced by a given angle would damage the convolution more than a faint one.
We use the chordal distance $|\uvec{n}_s-\uvec{c}_k|$ rather than the great circle separation $\rho_s$ itself, and the two measures agree to relative order $\mathcal{O}(\rho^{2}_s)$ over a beam footprint.

Minimizing Eq.~(\ref{eq:kmeans-objective}) exactly over all clustering options is combinatorially difficult.
However, we can impose two conditions that a minimum must satisfy.
The algorithm alternates between the two, holding one fixed while it enforces the other.
The first step, the assignment step, has the representatives $\uvec{c}_k$ fixed and assigns every pixel $s$ to the cluster whose representative is closest to it, that is, the one maximizing $\uvec{n}_s\cdot\uvec{c}_k$.
The second step holds the assignment fixed and moves each representative onto the weighted mean of the pixels in its cluster:
\begin{equation}
   \uvec{c}_k = \frac{\vc{\mu}_k}{|\vc{\mu}_k|},
   \qquad
   \vc{\mu}_k = \sum_{s\in\mathcal{C}_k} b_s\,\uvec{n}_s ,
   \label{eq:centroid}
\end{equation}
where $\vc{\mu}_k$ is the first moment of cluster $k$.
For a given cluster $\mathcal{C}_k$, minimizing $J$ over $\uvec{c}_k$ amounts to maximizing $\uvec{c}_k\cdot\vc{\mu}_k$, which is largest when $\uvec{c}_k$ points along $\vc{\mu}_k$.
Equation~(\ref{eq:centroid}) is therefore the exact minimizer within a cluster rather than an approximation to it.
Iterating through these two steps is called Lloyd's algorithm \citep{Lloyd1982}.
Since each step can only lower $J$, and the number of possible partitions is finite, the iterations converge.
The iteration is stopped when the largest displacement of any representative between successive steps falls below a set angular tolerance, or the maximum number of steps is reached.

The minimum reached is usually a local minimum, and hence, depends on the initial conditions.
Drawing the initial representatives from a uniform random distribution tends to leave dense regions underrepresented.
Instead, we use the k-means++ seeding proposed by \citet{Arthur2007}, which spreads out the initial representatives by construction.
The first representative is drawn from the pixels with probability proportional to their beam weights $b_s$.
Each subsequent one is drawn with probability proportional to $p\propto b_s\,(1-\cos\rho_s)$, where $\rho_s$ is now the angular separation of pixel $s$ from the nearest representative $k$ already chosen.
Thus, pixels that both have high weights $b_s$ and are far from already selected pixels are the most likely candidates.
This seeding algorithm also guarantees that the initial value of the weighted scatter $J$ is within a factor $8(\ln K +2)$ of the true optimal clustering \citep{Arthur2007}.

In addition to the above, we introduce an idea from Sect.~\ref{sec:method:clustering:truncation}, in particular an idea of dividing the beam by a power threshold into a main lobe and tail.
The motivation behind it is simple.
Clustering the whole beam would blur the main lobe, where most of the beam contribution to the convolution comes from, and hence where the accuracy demand is the highest.
We split the beam by power before clustering, and the smallest set of pixels whose weights add up to a chosen tail fraction is designated as the tail.
The remaining main lobe pixels $n_{\mathrm{main}}$ are carried through without clustering, while the tail is clustered into at most $K$ representatives.
The output beam then has $n_{\mathrm{main}}+K$ pixels.
Each representative $k$ carries the summed weight of the pixels in its cluster $W_k = \sum_{s \in \mathcal{C}_{k}}b_s$, so the total weight $M^{(0)}$ is conserved by construction and no renormalization is required.
This is the opposite of truncation, where the discarded weight had to be redistributed back.
The tail fraction $f_{\mathrm{tail}}$ and $K$ are the two free parameters of this scheme, and Sect.~\ref{sec:method:clustering:calib} describes how they are chosen.

\begin{figure}
    \centering
    \includegraphics[width=\columnwidth]{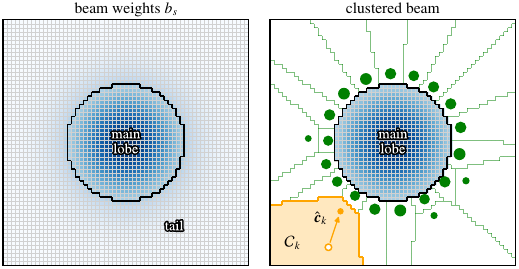}
    \caption{Clustering of a beam pixel map, shown on a coarse grid.
    Left: beam weights $b_s$.
    The black contour separates the main lobe from the tail, which holds the fraction $f_{\mathrm{tail}}$ of the power.
    Right: the clustered beam.
    The main lobe keeps its pixels, and the pixels of the tail are merged into clusters, outlined in green, each represented by $\uvec{c}_k$ (green dots, with area proportional to the summed weight $W_k$).
    For the cluster $\mathcal{C}_k$, shown in orange, the open circle is its k-means++ seed, and the arrow leads to the representative that the Lloyd iterations reach (the filled orange circle).
    Each representative lies at the weighted mean of its members, so it sits close to the inner edge of the tail, where most of their weight lies.}
    \label{fig:clustering}
\end{figure}

Figure~\ref{fig:clustering} illustrates this scheme for a symmetric beam on a coarse grid.
The tail holds only a small fraction of the power $f_{\mathrm{tail}}$ but most of the pixels, so the clustering merges most of the pixels into a few representatives and keeps the main lobe as it is.
The representative of each cluster is the mean of its members weighted by the beam weights, so the Lloyd iterations move it from its seed toward its brightest members, closer to the main lobe than the geometric center of the cluster, as the arrow shows for the cluster $\mathcal{C}_k$.

The representatives keep the zeroth and the first moments of the beam, and we show in Appendix~\ref{app:clustering:moments} that the clustering changes only the second one.
By the parallel axis theorem, the clustered beam loses the spread of the pixels about their own representatives, $\Delta\mat{M} = -\bar{\mat{\Sigma}}$ of Eq.~(\ref{eq:sigma-bar}), where $\bar{\mat{\Sigma}} = \sum_k W_k\,\mat{\Sigma}^{(k)}$ is the total scatter and $\mat{\Sigma}^{(k)}$ is the covariance of cluster $k$ about its representative.
Since $\bar{\mat{\Sigma}}$ is a positive semi-definite matrix, the clustered beam is always narrower than the true one.
The weighted scatter $J$ of Eq.~(\ref{eq:kmeans-objective}) equals $\operatorname{tr}\bar{\mat{\Sigma}}$ up to relative corrections of order $\mathcal{O}(\theta^2)$, where $\theta$ is the distance of the cluster from the beam center, as Eq.~(\ref{eq:J_and_trace_Sigma}) shows.
Therefore, the spherical k-means algorithm minimizes the change in the width of the beam.

\subsubsection{Preserving the beam shape}
\label{sec:method:clustering:connection}

The width is set by the trace of $\bar{\mat{\Sigma}}$ alone, so let us investigate what the rest of $\bar{\mat{\Sigma}}$ does to the shape of the beam.
A symmetric $2\times2$ matrix can be split into a trace and a traceless part.
The traceless part of the scatter matrix $\mat{\Sigma}$ with components $\Sigma_{ij}$, standing for either the total $\bar{\mat{\Sigma}}$ or a single cluster's $\mat{\Sigma}^{(k)}$, is carried by a single complex number:
\begin{equation}
   \mathcal{Q}[\mat{\Sigma}] = \Sigma_{11} - \Sigma_{22} + 2i\,\Sigma_{12} = |\mathcal{Q}|\,e^{2i\phi},
   \label{eq:quadrupole}
\end{equation}
where $|\mathcal{Q}|$ is the elongation of the scatter and $\phi$ is the angle that its long axis makes with the first coordinate direction of the tangent plane.
As seen in Eq.~(\ref{eq:quadrupole}), the quadrupole $\mathcal{Q}$ is a spin-2 quantity.
Applied to $\mat{\Sigma}^{(k)}$, it carries the elongation and orientation of the smear left by a cluster, and the same combination formed from $\mat{M}$ gives those of the beam itself.

However, the split into trace and traceless part is not what matters the most physically.
What matters more is whether the beam second moment and $\bar{\mat{\Sigma}}$ are proportional or not.
Let us assume $\bar{\mat{\Sigma}} = \kappa \mat{M}^{\mathrm{orig}}$.
Then $\mat{M}^{\mathrm{clust}} = (1 - \kappa) \mat{M}^{\mathrm{orig}}$.
The eigenvalues, corresponding to the width of the beam, would be rescaled by the same value $(1 - \kappa)$, making the beam narrower but not changing the ellipticity.
When the two are not proportional, the scatter retains a part that can be described as:
\begin{equation}
    \label{eq:sigma-shape}
    \bar{\mat{\Sigma}}^{\mathrm{shape}} = \bar{\mat{\Sigma}}
      - \frac{\operatorname{tr}\bar{\mat{\Sigma}}}{\operatorname{tr}\mat{M}^{\mathrm{orig}}}\,\mat{M}^{\mathrm{orig}},
\end{equation}
which does not vanish unless $\bar{\mat{\Sigma}} \propto \mat{M}^{\mathrm{orig}}$.
This term distorts the beam shape by adding an extra ellipticity component to the clustered beam.
It corresponds to a change in the $m = \pm 2$ multipoles of Eq.~(\ref{eq:bl2}) and introduces additional leakage.
This ellipticity component is additive and not proportional to the ellipticity of the beam, so it affects symmetric and asymmetric beams alike.
For a symmetric beam we cancel it by the $C_4$ rotations below, and the calibration of Sect.~\ref{sec:method:clustering:calib} bounds it for all other beams.

\subsubsection{$C_4$ rotations}
\label{sec:method:clustering:c4}
For a symmetric beam the second moment $\mat{M}^{\mathrm{orig}}$ is already isotropic.
An individual cluster still has small anisotropy that depends on the partition of the beam, so its covariance $\mat{\Sigma}^{(k)}$ carries a nonzero quadrupole $\mathcal{Q}[\mat{\Sigma}^{(k)}]$ even when the beam is absolutely symmetric.
These quadrupoles do not cancel in the sum over clusters, and since $\bar{\mat{\Sigma}}^{\mathrm{shape}}$ is additive, the clustering adds about the same $q_2$ at the same number of clusters to a symmetric and to an asymmetric beam.
For example, for an elliptical Gaussian beam with $\mathrm{FWHM} = 30'\times15'$ this is a change of about $10^{-5}$ of the quadrupole it already has, whereas for a symmetric Gaussian beam with $\mathrm{FWHM} = 30'$ it is the whole quadrupole of the clustered beam.

In order to cancel this term, we force the partition to respect the symmetry of a round beam.
Let $C_4$ denote the group of rotations by $0^\circ$, $90^\circ$, $180^\circ$ and $270^\circ$ about the center of the beam grid.
We cluster one quadrant of the beam grid and copy the resulting partition onto the other three quadrants by rotation, so every cluster has three siblings at $90^\circ$, $180^\circ$ and $270^\circ$ from it, carrying the same weight and the same internal geometry.
A rotation by $90^\circ$ flips the sign of the $m=\pm2$ term $e^{-2i\phi_s}$ of Eq.~(\ref{eq:bl2}), so the errors that the four siblings add to $b_{\ell 2}$ cancel, and so does every harmonic except $m = 0, 4, 8, \dots$, as we show in Appendix~\ref{app:clustering:c4}.
The cancellation is limited by the beam grid, whose cells are not exact rotations of one another on the sphere, and for the symmetric beam above it lowers the added $q_2$ by four orders of magnitude.
It also requires every orbit of four pixels to be complete, so the beam center has to sit on the center pixel of the grid, and the split into main lobe and tail is made orbit by orbit.
Applied to an asymmetric beam the $C_4$ rotations make the added quadrupole worse rather than better, since the four siblings carry unequal weight and add instead of cancelling.

\subsubsection{Choosing the clustering parameters}
\label{sec:method:clustering:calib}

\begin{figure*}
   \centering
   \includegraphics[width=\textwidth]{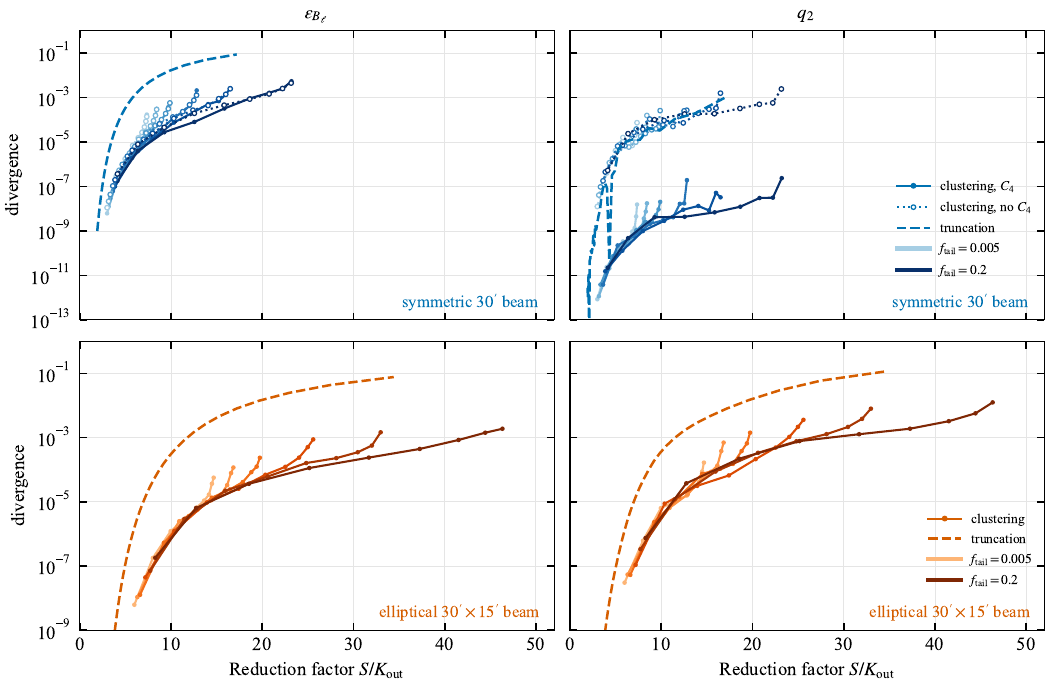}
   \caption{Divergence $\varepsilon_{\bell}$ of Eq.~(\ref{eq:bl-divergence}) (left) and change in the shape of the beam $q_2$ of Eq.~(\ref{eq:bl2-divergence}) (right) against the reduction factor $S/K_{\mathrm{out}}$ for truncation (dashed) and clustering (solid), for a symmetric Gaussian beam with $\mathrm{FWHM} = 30'$ (top) and an elliptical Gaussian beam with $\mathrm{FWHM} = 30'$ along its major axis and $15'$ along its minor axis (bottom), both sampled on a $1'$ grid.
   Each solid line is one tail fraction, from $f_{\mathrm{tail}} = 0.005$ (lightest) to $0.2$ (darkest), and the points along it are the numbers of clusters $K$ of the sweep, decreasing to the right.
   The dotted lines are the clustering of the symmetric beam without the $C_4$ rotations.
   The two panels of each row share the vertical axis, but $\varepsilon_{\bell}$ is relative and $q_2$ absolute, so the two metrics compare only to within an order of magnitude.
   At the same reduction factor both metrics of clustering are about two orders of magnitude below those of truncation, and the $C_4$ rotations lower $q_2$ of the symmetric beam by four orders of magnitude.}
   \label{fig:trunc-vs-cluster}
\end{figure*}

Three settings control the clustering: the tail fraction $f_{\mathrm{tail}}$, the number of clusters $K$, and whether the assignment uses the $C_4$ rotations.
The last one, the $C_4$ rotations, is set by the symmetry of the beam and is not calibrated, and we apply it only to symmetric beams, which are invariant under a $90^\circ$ rotation.
The other two are fixed together by a sweep that bounds the two metrics of Eqs.~(\ref{eq:bl-divergence}) and (\ref{eq:bl2-divergence}).
We set both bounds below the corresponding uncertainties of the beam model of the experiment, so that the clustering adds less than the error that the analysis of the TOD already carries.

The sweep clusters a copy of the beam for each candidate setting, evaluates both metrics, and records the reduction factor $S/K_{\mathrm{out}}$ in the number of pixels, where $K_{\mathrm{out}}$ is the number of main lobe pixels plus the $K$ representatives.
The setting that achieves the largest reduction while satisfying both bounds is adopted.
The bound on Eq.~(\ref{eq:bl2-divergence}) is expressed relative to the least added ellipticity any candidate in the sweep achieves, because what is attainable depends jointly on the beam, the beam grid spacing, and the number of clusters, so no absolute value can be known before running the calibration.
We then choose the factor over this value so that the bound stays below the uncertainty of the beam model.
If no combination of $f_{\mathrm{tail}}$ and $K$ satisfies both bounds, the candidate with the least added ellipticity is adopted, on the grounds that an $m=\pm2$ error reshapes the beam and introduces extra leakage to the system, while the $m=0$ term only rescales its width.

The bounds fail when there are too few clusters for the chosen tail.
Each cluster then covers a large part of the tail, its covariance $\mat{\Sigma}^{(k)}$ grows with its size, and both the width deficit and the added ellipticity grow with it.
The remedy is either a larger $K$ or a smaller $f_{\mathrm{tail}}$, which keeps more pixels in the main lobe, and both lower the reduction factor.
Neither requires a finer beam grid, because at a fixed $K$ well below the number of tail pixels the two metrics do not depend on the grid spacing, while the number of main lobe pixels grows in proportion to $S$.

Let us compare clustering with truncation on two Gaussian beams sampled on a $1'$ grid, a symmetric beam with $\mathrm{FWHM} = 30'$ and an elliptical beam with $\mathrm{FWHM} = 30'$ along its major axis and $15'$ along its minor axis.
The left panels of Fig.~\ref{fig:trunc-vs-cluster} show the divergence $\varepsilon_{\bell}$ for both beams.
For each beam, the divergence of truncation follows the discarded power, as Eq.~(\ref{eq:trunc-bell}) predicts.
The divergence of clustering grows with both $f_{\mathrm{tail}}$ and the reduction factor, so each tail fraction traces its own curve, and at the same reduction factor the best of them stays about two orders of magnitude below truncation.
Equivalently, at any value of $\varepsilon_{\bell}$ in the range of the figure, clustering reduces the number of beam pixels about two to four times more than truncation does.

The right panels of Fig.~\ref{fig:trunc-vs-cluster} show the same comparison for the change in the shape of the beam $q_2$.
For the elliptical beam, truncation discards the tail together with its share of the quadrupole of the beam, and at the same reduction factor its $q_2$ is about two orders of magnitude larger than that of clustering.
For the symmetric beam, clustering without the $C_4$ rotations adds about as much ellipticity as truncation, and the $C_4$ rotations lower $q_2$ by four orders of magnitude.
The truncation curve of the symmetric beam drops by several orders of magnitude where the cut removes only whole rings of pixels with equal weights, because the truncated beam then keeps the symmetry of the full beam.
Between these points the cut keeps only part of a ring, which breaks this symmetry.

Clustering keeps all the weights in the beam, and by Eq.~(\ref{eq:sigma-bar}) its error is set by the scatter inside the clusters instead of by the discarded power, as in Eq.~(\ref{eq:trunc-bell}) for truncation.
Therefore, at the same reduction factor clustering changes $\bell$ and the shape of the beam about two orders of magnitude less than truncation.
If the beam is known ahead of time to be symmetric, the $C_4$ rotations are necessary for the same gain in its shape, since without them clustering changes the shape of a symmetric beam about as much as truncation does.
Since both metrics of Eqs.~(\ref{eq:bl-divergence}) and (\ref{eq:bl2-divergence}) need only the beam pixel map, the sweep fixes the clustering of a given beam before any TOD are generated and independently of the scanning strategy.

%% file: sections/interpolation.tex
\subsection{Beam interpolation}
\label{sec:method:interp}

The rotated direction $\rot\,\uvec{n}_s$ from Sect.~\ref{sec:method:rotation} does not coincide with a \healpix\ pixel center, so the map value $m[\rot\,\uvec{n}_s]$ of Eq.~(\ref{eq:core}) must be interpolated.
We consider two interpolation methods, which trade accuracy against cost, and Appendix~\ref{app:other_interp} discusses other methods that we investigated.

\begin{figure}
    \centering
    \includegraphics[width=0.7\linewidth]{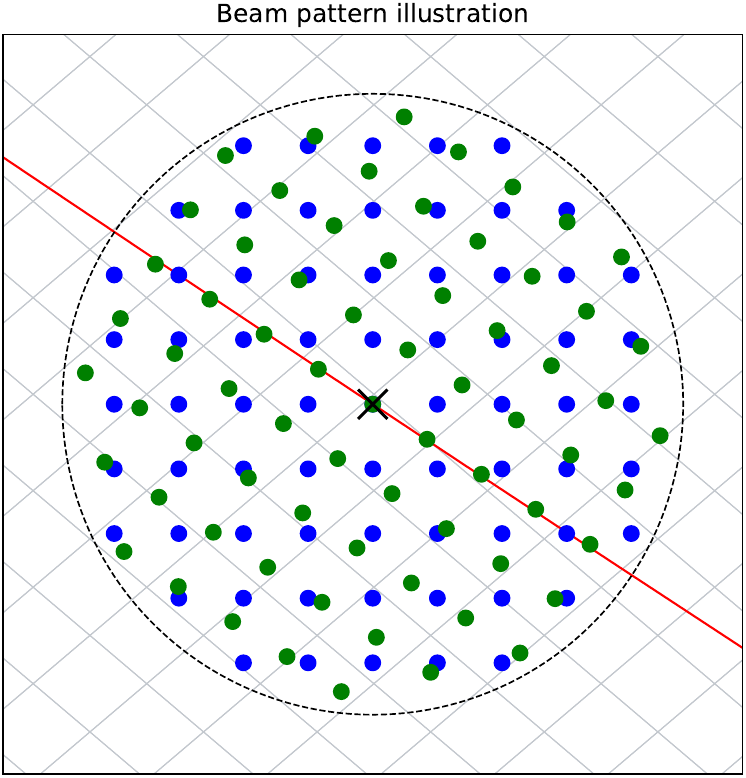}
    \caption{Illustration of the beam pattern under rotation. 
    Gray lines are the \healpix\ pixel boundaries. 
    The red line is the scanning path, and the black cross is the pointing of the detector. 
    The beam pattern presented is for a symmetric Gaussian beam. 
    Blue and green dots show the beam nodes for the same beam centered at the same pointing for two values of the orientation angle $\psi_t$.
    The dashed circle outlines the symmetric Gaussian beam.
    The two orientations place the beam pixels in different \healpix\ pixels.}
    \label{fig:interpolation_motivation}
\end{figure}

The orientation angle $\psi_t$ turns the beam about the pointing of the detector, and hence it moves every beam node relative to the \healpix\ grid of the sky map.
In Fig.~\ref{fig:interpolation_motivation} we show this for a symmetric Gaussian beam, which we discretize coarsely on purpose so that the effect is visible.
At the two orientation angles, the same beam nodes fall into different \healpix\ pixels, creating the problem of correctly attributing which sky map pixel contributes to which beam node.
For a symmetric beam this decision should not matter, because the turned beam is the same beam, and $d_t$ should not change with $\psi_t$.
We therefore want an attribution (i.e., interpolation) method that is:
\begin{enumerate}
    \item highly accurate to the value of the map at the point $\rot\,\uvec{n}_s$,
    \item rotationally stable, that is, the value of $d_t$ as defined in Eq.~(\ref{eq:core}) should be invariant to rotation $\psi_t$ for a symmetric beam.
\end{enumerate}
The first requirement concerns the sky signal and the second the representation of the beam, and an interpolation that is continuous in direction, applied with beam pixels small compared with the sky pixels, addresses both, as we show in Sect.~\ref{sec:method:interp:moments}.
The interpolation problem is further complicated by \healpix\ grid being not equispaced, and hence making most common interpolation methods not applicable.

\subsubsection{Nearest pixel interpolation}
We start with the simplest and most straightforward method, the nearest pixel interpolation.
The map value is read from the single \healpix\ pixel that contains the rotated direction $\rot \uvec{n}_s$.
This is the cheapest option and avoids any pixel mixing, but it is discontinuous under rotation. As the beam turns, a pixel direction can cross a \healpix\ boundary and snap to a new center as illustrated in Fig.~\ref{fig:interpolation_motivation}, producing a jump proportional to the local sky gradient.
The resulting error grows with the size of the sky pixel $h$ and is orientation-dependent.
The same discontinuity makes the lookup sensitive to round-off errors of the pointing, which can move a direction near a pixel boundary into the neighboring pixel, and this happens more often as the sky pixels become smaller.

\subsubsection{Bilinear interpolation}
\label{sec:method:interp:bilinear}

\begin{figure}
    \centering
    \includegraphics[width=\columnwidth]{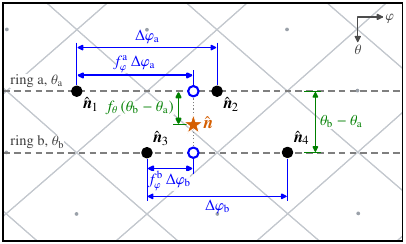}
    \caption{Geometry of the bilinear interpolation of Eq.~(\ref{eq:bilinear}) for a direction $\uvec{n}$ (star) in the equatorial belt.
    Gray lines are the \healpix\ pixel boundaries, and the dashed lines are ring a and ring b, closest latitude rings to $\uvec{n}$.
    The interpolation in longitude (blue) along each ring to the longitude of $\uvec{n}$ provides the two values in the square brackets of Eq.~(\ref{eq:bilinear}), marked by the open circles.
    The interpolation in colatitude (green) between the two open circles then provides $m[\uvec{n}]$.
    The two rings are offset in longitude, so the fractions $f_\varphi^{\mathrm{a}}$ and $f_\varphi^{\mathrm{b}}$ differ.}
    \label{fig:bilinear}
\end{figure}
The jumps of the nearest pixel lookup appear because the value at a beam node is taken from a single pixel.
Bilinear interpolation removes them by reading the four pixels that surround the rotated direction $\uvec{n} = \rot\,\uvec{n}_s$, with colatitude $\theta$ and longitude $\varphi$, as shown in Fig.~\ref{fig:bilinear}.
The centers of two of these pixels lie on the \healpix\ ring directly above $\uvec{n}$, ring a, and the centers of the two others lie on the ring directly below it, ring b.
On each ring we take the two pixels whose centers bracket $\varphi$ and interpolate linearly in longitude between them.
We then interpolate linearly in colatitude between the two rings.
The map value at $\uvec{n}$ can then be written as:
\begin{equation}
    \begin{split}
    m[\uvec{n}] = {} & (1-f_\theta)\left[(1-f_\varphi^{\mathrm{a}})\,m(\uvec{n}_1) + f_\varphi^{\mathrm{a}}\,m(\uvec{n}_2)\right] \\
    & + f_\theta\left[(1-f_\varphi^{\mathrm{b}})\,m(\uvec{n}_3) + f_\varphi^{\mathrm{b}}\,m(\uvec{n}_4)\right],
    \end{split}
    \label{eq:bilinear}
\end{equation}
where $\uvec{n}_1$ and $\uvec{n}_2$ are the centers of the two pixels on ring a, and $\uvec{n}_3$ and $\uvec{n}_4$ are the centers of the two pixels on ring b.
The fraction $f_\theta \equiv (\theta - \theta_{\mathrm{a}})/(\theta_{\mathrm{b}} - \theta_{\mathrm{a}})$ is the position of $\uvec{n}$ between ring a at colatitude $\theta_{\mathrm{a}}$ and ring b at colatitude $\theta_{\mathrm{b}}$.
The fractions $f_\varphi^{\mathrm{a}} \equiv (\varphi - \varphi_1)/\Delta\varphi_{\mathrm{a}}$ and $f_\varphi^{\mathrm{b}} \equiv (\varphi - \varphi_3)/\Delta\varphi_{\mathrm{b}}$ are the positions of $\uvec{n}$ between the two pixels of each ring, where $\varphi_1$ and $\varphi_3$ are the longitudes of $\uvec{n}_1$ and $\uvec{n}_3$, and $\Delta\varphi_{\mathrm{a}}$ and $\Delta\varphi_{\mathrm{b}}$ are the longitude spacings of the two rings.
Neighboring rings are offset in longitude, and in the polar caps they also hold different numbers of pixels, so $f_\varphi^{\mathrm{a}}$ and $f_\varphi^{\mathrm{b}}$ differ in general.
Near the poles, where $\uvec{n}$ lies beyond the last ring, the scheme takes the second pair of pixels from the same ring on the opposite side of the pole.
Figure~\ref{fig:bilinear} shows the centers of the four pixels, the interpolations in longitude along ring a and ring b, the interpolation in colatitude between them, and the three fractions of Eq.~(\ref{eq:bilinear}) for a direction between two rings in the equatorial belt.

The four products of fractions in Eq.~(\ref{eq:bilinear}) are the weights $w_p$ of the standard \healpix\ bilinear scheme, and they sum to unity.
The weights change continuously with $\uvec{n}$, so the interpolated value does not jump as the beam turns, and the interpolation satisfies the requirement of rotational stability.
The price is that each beam node reads the values of four sky pixels instead of one.
Bilinear interpolation is the interpolation kernel used for the results presented in this work.

\subsubsection{Interpolation error}
\label{sec:method:interp:moments}

Neither scheme returns the value of the sky at the rotated direction $\rot\,\uvec{n}_s$.
Both schemes read the map as a weighted sum over a small set of \healpix\ pixels, which can be written as:
\begin{equation}
    m[\uvec{n}] = \sum_p w_p(\uvec{n})\,m(\uvec{n}_p),
    \label{eq:interp-kernel}
\end{equation}
where $m[\uvec{n}]$ denotes an interpolation operation similar to Eq.~(\ref{eq:core}), the sum runs over the four neighbors of $\uvec{n}$ for bilinear interpolation and over the single containing pixel for the nearest pixel lookup, and $w_p$ are the weights that the scheme assigns to them.
The weights $w_p$ and the directions $\uvec{n}_p$ form the interpolation kernel, which has the same structure as the beam itself, a set of weights carried by a set of directions.
Therefore, we can introduce interpolation moments similar to the beam moments of Eq.~(\ref{eq:moments}):
\begin{equation}
   Z^{(0)} \equiv \sum_p w_p,
   \quad
   \tvec{\zeta} \equiv \sum_p w_p\,\tvec{u}_p,
   \quad
   Z_{ij} \equiv \sum_p w_p u_{p,i} u_{p,j}.
   \label{eq:interp_moments}
\end{equation}
The moments are built from the weights $w_p$ and the tangent plane displacements $\tvec{u}_p$ from the target direction $\uvec{n}$ to the pixel neighbor $\uvec{n}_p$.
Both schemes assign weights that sum to unity at every direction, so $Z^{(0)} = 1$ by construction.
Repeating the expansion of Eq.~(\ref{eq:beam-taylor}) about the target direction $\uvec{n}$, we can then write the error of the interpolation as:
\begin{equation}
     m[\uvec{n}] - m(\uvec{n})
    = \tvec{\zeta} \cdot \nabla m |_{\uvec{n}}
    + \frac{1}{2} \sum_{i,j} Z_{ij}\,\partial_i \partial_j m |_{\uvec{n}} + \mathcal{O}(h^3 |\nabla^3 m|),
    \label{eq:interp-expansion}
\end{equation}
where the expansion parameter is the size of a pixel $h$ measured against the scale on which the sky varies $|\nabla m|$, and we wrote the expansion up to the third order.

The weights of Eq.~(\ref{eq:interp-kernel}) depend on where the target direction falls inside its pixel, and this position changes from one sample to the next.
We therefore split the interpolation error into its average over that position and the variation about this average, which we call the subpixel error.

The first moment $\tvec{\zeta}$ displaces the direction at which the map is read, so it corresponds to a pointing offset.
The bilinear weights fall off linearly with distance, so the displacements they carry cancel and $\tvec{\zeta} = 0$ wherever the target direction falls, as Eq.~(\ref{eq:app-bil-nu}) shows for the one-dimensional case.
The nearest pixel interpolation puts all of the weight on the pixel that contains the target direction, so its first moment is the displacement to the center of that pixel, which is at most half a pixel and is nonzero in general.
This displacement averages to zero over the pixel, as the offsets of Eq.~(\ref{eq:app-uniform}) do, so the first moment does not enter the average error of either scheme.
Bilinear interpolation preserves the pointing, and the nearest pixel lookup introduces a subpixel pointing offset that changes from one sample to the next.

The second moment $\mat{Z}$, whose components are the $Z_{ij}$ of Eq.~(\ref{eq:interp_moments}), is the width of the interpolation kernel.
Similar to the beam second moment $\mat{M}$, we split it into its trace and its trace free part:
\begin{equation}
    Z_{ij} = \bar{Z}\,\delta_{ij} + \hat{Z}_{ij},
    \qquad
    \bar{Z} = \frac{1}{2}\left(Z_{11} + Z_{22}\right),
    \qquad
    \sum_i \hat{Z}_{ii} = 0,
    \label{eq:kernel-split}
\end{equation}
because the two parts act on the sky in different ways.
The trace contracts the two derivatives of Eq.~(\ref{eq:interp-expansion}) into the Laplacian $\nabla^2$, which multiplies a plane wave on a small patch of the sky by $-\ell(\ell+1)$, where $\ell$ is the multipole that corresponds to its wavenumber.
Averaged over the position of the target direction inside its pixel, the isotropic part of the interpolation kernel therefore multiplies every multipole on such a patch by a number that depends only on $\ell$:
\begin{equation}
    \tilde{T}_\ell = 1 - \frac{1}{2}\,\bar{Z}\,\ell(\ell+1),
    \label{eq:interp-transfer}
\end{equation}
so locally the interpolation acts as a second smoothing applied to the sky after the instrumental beam, and the transfer function the pipeline realizes is $\bell\,\tilde{T}_\ell$.
We call this part the interpolation transfer function term.
It is a known filter on the sky, and a mapmaker removes it when its pointing matrix uses the same interpolation kernel on a map of the same resolution.
Appendix~\ref{app:healpix:kernels} derives the second moments $\mat{Z}$ of the nearest pixel and bilinear kernels, averaged over the position of the target direction inside its pixel.
Both are diagonal in longitude and colatitude, with entries proportional to $h_\varphi^2$ and $h_\theta^2$, where $h_\varphi$ and $h_\theta$ are the local pixel spacings along these two directions.
By Eq.~(\ref{eq:interp-transfer}), the deviation $1 - \tilde{T}_\ell = \bar{Z}\,\ell(\ell+1)/2$ then scales as $\ell^2 h^2$, so the interpolation transfer function term is set by the resolution of the sky map.
The two spacings change slowly over the sphere, so $\tilde{T}_\ell$ is not the same everywhere on the sky, but changes slowly with position.

The trace free part $\hat{\mat{Z}}$ carries the elongation of the kernel and its orientation, so it makes the smoothing elliptical.
For both kernels $\mat{Z}$ is diagonal, so the trace free part reduces to the difference of its two diagonal entries $\Delta Z \equiv Z_{11} - Z_{22}$, and the elongation lies along longitude or colatitude.
The product of the two spacings is the constant pixel area $h_\varphi h_\theta = \Omega_{\mathrm{pix}} \equiv h^2$, so by Eq.~(\ref{eq:kernel-moments-values}) $\Delta Z$ depends on the shape of the pixel only through the aspect ratio $A = h_\varphi/h_\theta$.
This ratio never reaches unity, so the bilinear smoothing is elliptical everywhere on the sphere, as shown in Appendix~\ref{app:healpix:spacings}.
Unlike the ellipticity added by clustering in Eq.~(\ref{eq:sigma-shape}) as a property of the beam, which turns with the instrument and modulates as $e^{\mp 2i\psi_t}$, $\hat{\mat{Z}}$ is built from the pixelization alone and is fixed to the sky frame.
A mapmaker separates $I$ from $Q$ and $U$ by fitting $d_t = I + Q\cos 2\psi_t + U\sin 2\psi_t$ over the angles $\psi_t$ of the samples that fall into a sky pixel, so the ellipticity of the interpolation is attributed to $I$ and opens no channel from temperature into polarization.
Instead, it smooths the existing $Q$ and $U$ by different amounts along the two grid directions, which mixes their $E$ and $B$ decomposition and can lead to $E$-to-$B$ leakage.

The weights repeat from pixel to pixel, so the subpixel error is the sky multiplied by a pattern that is periodic on the pixel grid.
In the language of sampling theory the subpixel error is aliasing, the power that the interpolation places at multipoles the sky never carried, and on a \healpix\ map band limited at $\ell_{\mathrm{max}} = 3\nside$ it arises along longitude alone, as shown in Appendix~\ref{app:healpix:spacings}.
The two interpolation schemes differ in the size of the subpixel error.
The nearest pixel lookup varies already in the first moment, whose displacement sweeps the whole pixel, so its subpixel error is of order $h$.
The first moment of bilinear interpolation vanishes at every position, so its subpixel error comes from the variation of the second moment and is of order $h^2$, as shown in Appendix~\ref{app:healpix:kernels}.
The subpixel error is not part of the transfer function of Eq.~(\ref{eq:interp-transfer}), so a deconvolution of $\tilde{T}_\ell$ does not remove it.
This is the reason we use bilinear interpolation.
\citet{Naess2023} reach the same conclusion from the side of the mapmaker, and show that a pointing matrix that interpolates bilinearly removes the subpixel bias linear in $h$ of a nearest pixel pointing matrix.

The interpolation transfer function term and the subpixel error behave differently in the TOD.
Each TOD sample sums the interpolated sky at thousands of beam nodes, and these nodes fall at all positions inside the pixels.
The sum averages the subpixel error down and keeps the interpolation transfer function term.
This averaging requires beam pixels small compared with the sky pixels, because the subpixel error left in the TOD grows steeply with the size of the beam pixel up to the size of a sky pixel.
As a rule of thumb, we therefore choose the beam pixel to be at most half the size of a sky pixel, and when the resolution of the input beam pixel map is set, we lower the resolution of the sky map instead.
A pointing matrix reads the map once per sample, so a map contains the subpixel error of a single interpolation per sample.
We measure both parts for the TOD of a full scan in Sect.~\ref{sec:validation}.

%% file: sections/validation.tex
\section{Validation}
\label{sec:validation}

\begin{figure*}
    \centering
    \includegraphics[width=0.32\linewidth]{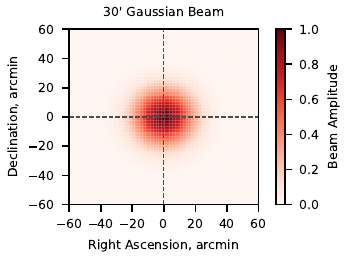}
    \includegraphics[width=0.32\linewidth]{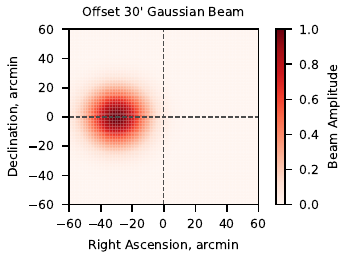}
    \includegraphics[width=0.32\linewidth]{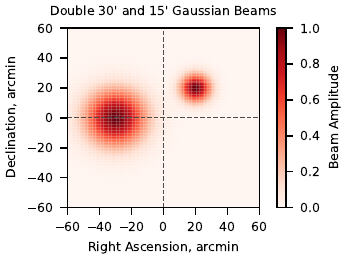}
    \caption{Beam pixel maps used in the validation tests, on a grid of $1'$ resolution.
    The axes are the offsets from the pointing, and each Gaussian component is normalized to unit peak amplitude.
    The dashed lines mark zero right ascension and zero declination, so they cross at the pointing.
    Left: Gaussian beam with $\mathrm{FWHM} = 30'$ centered on the pointing.
    Middle: the same beam offset by $30'$.
    Right: the offset $30'$ beam combined with a Gaussian beam with $\mathrm{FWHM} = 15'$ offset by $20'$ along each axis.}
    \label{fig:validation_pixel_maps}
\end{figure*}

To validate the method, we compare it with cases where accurate solutions are available.
A symmetric Gaussian beam has an analytic transfer function $\bell$, and convolution with it in spherical harmonic space is the standard against which we measure the real-space convolution.
We build the validation in three steps.
First, we compare a Gaussian beam centered on the detector pointing with the harmonic convolution.
Second, we move the same Gaussian away from the pointing.
The beam pixel map is then no longer symmetric about the pointing, but the signal of each sample can still be obtained directly from the sky map convolved with the symmetric Gaussian.
Third, we combine two offset Gaussians of different widths into a beam that has no symmetric transfer function $\bell$.
We validate this beam in the time domain, first as a superposition of two components of the kind validated in the second step, and then against its total convolution with the beam expanded in harmonic coefficients.

All three tests use only the $I$ Stokes component.
The input map contains no polarization, and the mapmaker solves for $I$ alone.
A single Stokes component is enough to establish that the real-space and the harmonic convolution agree, and we study the polarization separately in Sect.~\ref{sec:leakage}.
All tests use the same scan, in which a single detector observes the whole sky for 600 days with a LiteBIRD-like scanning strategy \citep{LiteBIRD2026}.
We validate the results in the map domain for the first two tests and in the time domain for the third, and for the centered beam we also compare the TOD directly with the exact beam smoothed sky.

\subsection{Comparison in map space}
\label{sec:validation:mapmaking}

We use the method presented in this work to produce a noiseless TOD $\vc{d}$, which we then turn into a map with a mapmaker, as described below.
To produce the maps we use the \furax\ mapmaker \citep{Chanial2026}, which finds the map $\vc{m}$ as the solution of:
\begin{equation}
    \mat{H}^T \mat{N}^{-1} \mat{H}\, \vc{m} = \mat{H}^T \mat{N}^{-1} \vc{d}.
\end{equation}
Here $\mat{H}$ is the acquisition operator, which describes how a sky map turns into a TOD, and $\mat{N}$ is the noise covariance of the TOD.
Our TODs are noiseless, so we take $\mat{N}$ to be the identity.
Without a half-wave plate and with only $I$ to solve for, $\mat{H}$ reduces to the pointing matrix $\mat{P}$, and the equation reduces to a least-squares problem, which can be written as:
\begin{equation}
    \label{eq:ls_mapmaking}
    \mat{P}^T \mat{P}\, \vc{m}_{\mathrm{out}} = \mat{P}^T \vc{d}.
\end{equation}

The choice of the pointing matrix matters here.
In Sect.~\ref{sec:method:interp} we showed that interpolating the sky at each beam node acts as a second smoothing, with the transfer function $\tilde{T}_\ell$ of Eq.~(\ref{eq:interp-transfer}), applied on top of the instrumental beam.
A pointing matrix that assigns each sample to a single pixel would leave this second smoothing in the output map, and we would be comparing $\bell \tilde{T}_\ell$ with $\bell$.
We therefore use a pointing matrix that interpolates bilinearly as well.
Each sample is shared between its four neighboring pixels with the same weights $w_p$ as in Sect.~\ref{sec:method:interp}.
The model of the mapmaker then contains the same smoothing as the TOD, and the solution of Eq.~(\ref{eq:ls_mapmaking}) returns the sky convolved with $\bell$ alone.

This choice also determines how Eq.~(\ref{eq:ls_mapmaking}) is solved.
In the nearest pixel case, with one pixel per sample, $\mat{P}^T \mat{P}$ is diagonal, and the solution is the familiar binned map, the average of the samples that fall in each pixel.
Here $\mat{P}^T \mat{P}$ only counts the samples in each pixel and does not smooth the map, so the solution removes no smoothing, while the average over the pixel smooths the TOD further and adds to the interpolation transfer function term it carries.
With bilinear weights, each time sample couples four pixels, and $\mat{P}^T \mat{P}$ couples every pixel to its neighbors.
Hence, the matrix is no longer diagonal and a simple inversion is no longer possible. 
We solve this system with a preconditioned conjugate gradient solver.

The reference map $\vc{m}_{\mathrm{harm}}$ is synthesized from the spherical harmonic coefficients of the input map $\vc{m}_{\mathrm{in}}$ multiplied by $\bell$ up to $\ell_{\max} = 2048$.
For $\vc{m}_{\mathrm{in}}$ we use a simulated CMB map at $\nside = 1024$, generated with CAMB \citep{Lewis2026}, and we create $\vc{m}_{\mathrm{out}}$ through mapmaking at the same resolution.
We judge the agreement through the difference map $\Delta\vc{m} = \vc{m}_{\mathrm{out}} - \vc{m}_{\mathrm{harm}}$ and its power spectrum.
Because the bilinear pointing matrix removes the interpolation transfer function term, the map comparison does not test this term itself, and we test it in the time domain against the exact beam smoothed sky in Sect.~\ref{sec:validation:residual}, where no mapmaking is involved.

\subsection{Single Gaussian beam}
\label{sec:validation:single}

\subsubsection{Centered beam}
\label{sec:validation:centered}

\begin{figure}
    \centering
    \includegraphics[width=1.0\linewidth]{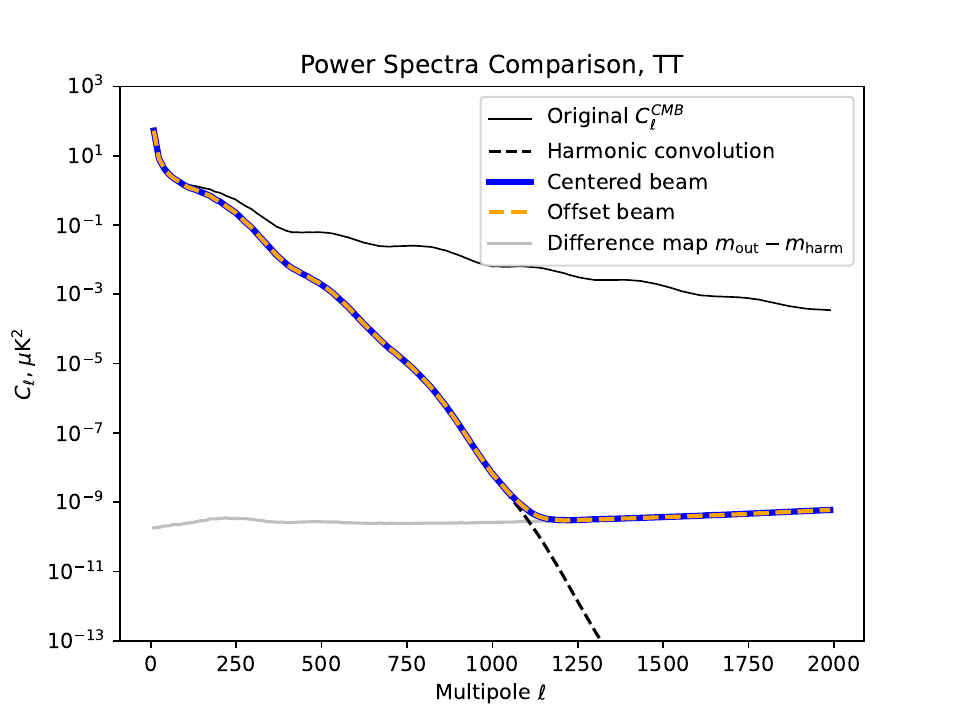}
    \caption{$C_{\ell}^{TT}$ power spectra for the Gaussian beam with $\mathrm{FWHM} = 30'$.
    The lines show the input CMB map (solid black), its convolution in spherical harmonic space (dashed black), its real-space convolution with the centered and the offset beam (solid blue and dashed orange, respectively), and the difference map $\Delta\vc{m}$ for the centered beam (grey).
    The centered and the offset beam give the same spectrum at all multipoles.
    Both follow the harmonic convolution up to $\ell \approx 1100$, and at higher multipoles they follow the spectrum of $\Delta\vc{m}$, which is set by the subpixel error of the bilinear interpolation in the pointing matrix.}
    \label{fig:offset_and_central_comp}
\end{figure}

\begin{figure}
    \centering
    \includegraphics[width=1.0\linewidth]{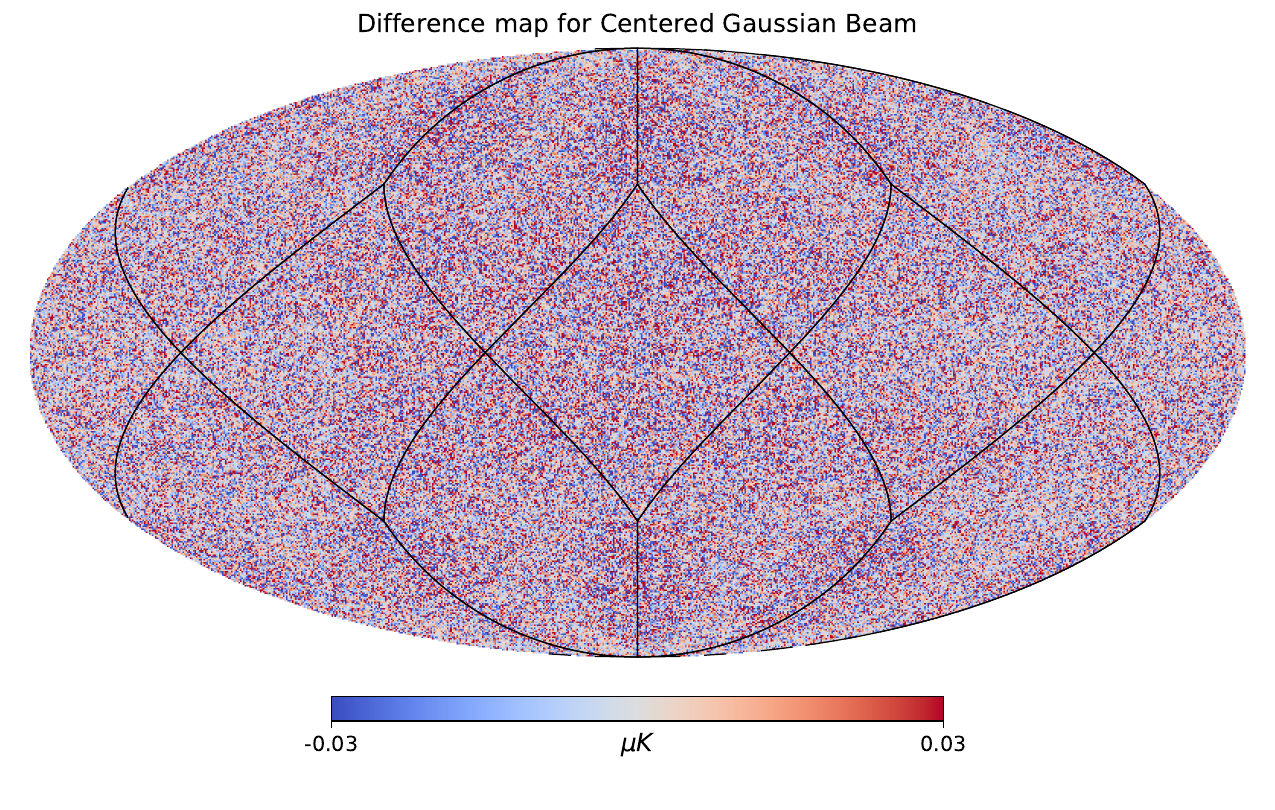}
    \caption{Difference $\Delta\vc{m}$ between the map convolved with the centered Gaussian beam in real space and the map convolved in harmonic space.
    The black lines are the boundaries of the 12 base resolution pixels of the \healpix\ grid.
    The difference map looks nearly uniform, but it is highest along these boundaries in the polar cap regions.}
    \label{fig:validation_diff_map}
\end{figure}

We start with a Gaussian beam with $\mathrm{FWHM} = 30'$ centered on the pointing, shown in the left panel of Fig.~\ref{fig:validation_pixel_maps}.
Its transfer function can be written as:
\begin{equation}
    \label{eq:gaussian_bell}
    \bell = \exp \left( -\frac{\ell (\ell+1)\, \mathrm{FWHM}^2 }{16 \ln 2} \right).
\end{equation}
The beam pixel map has a resolution of $1'$, and we cluster its pixels as described in Sect.~\ref{sec:method:clustering}, with the setting selected by the calibration of Sect.~\ref{sec:method:clustering:calib}.
For this beam the divergence of Eq.~(\ref{eq:bl-divergence}) is $\varepsilon_{\bell} = 7 \cdot 10^{-6}$, which changes the spectrum of $\Delta\vc{m}$ by less than $0.3\%$ at any multipole, so the clustering does not affect the comparison below.

Figure~\ref{fig:offset_and_central_comp} shows the power spectrum of the map made from the TOD of the centered beam, together with the spectra of the harmonic reference $\vc{m}_{\mathrm{harm}}$ and of the difference map $\Delta\vc{m}$ between the two.
The spectrum of $\Delta\vc{m}$ is nearly flat at about $10^{-10}$~$\mu$K$^2$.
As long as the beam smoothed CMB spectrum $C_\ell \bell^2$ lies above this level, the map of the centered beam follows the harmonic reference.
Near $\ell \approx 1100$ the beam smoothed CMB falls below the spectrum of $\Delta\vc{m}$, and at higher multipoles the map of the centered beam follows the spectrum of $\Delta\vc{m}$ instead.

Figure~\ref{fig:validation_diff_map} shows the difference map $\Delta\vc{m}$ itself, which has an RMS of $0.03$~$\mu$K and is not uniform over the sky.
\healpix\ builds its grid from 12 base resolution pixels \citep{Gorski2005}, whose boundaries we draw as black lines in Fig.~\ref{fig:validation_diff_map}, and although the difference map looks nearly uniform, in the polar cap regions it is highest along these boundaries.
In Sect.~\ref{sec:validation:residual} we show that this pattern comes from the pointing matrix of the mapmaking itself and not from the TOD generation.

\subsubsection{Understanding the residual map}
\label{sec:validation:residual}

\begin{figure*}
    \centering
    \includegraphics[width=\linewidth]{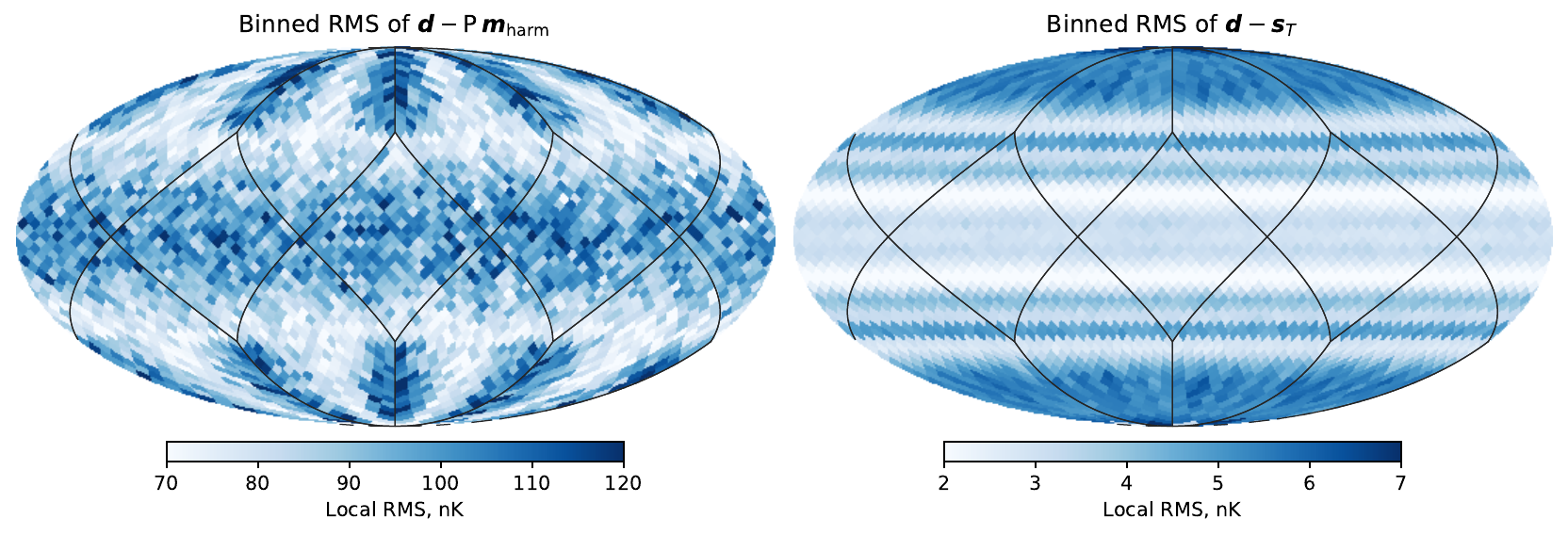}
    \caption{Local RMS of two TOD residuals for the centered Gaussian beam, taken over the samples whose directions fall in each region of $\nside = 16$.
    Left: the TOD minus the harmonic map read by the pointing matrix $\vc{d} - \mat{P}\,\vc{m}_{\mathrm{harm}}$, which contains the subpixel errors of the generator and of the pointing matrix.
    Right: the TOD minus the exact beam smoothed sky with the predicted transfer function term $\vc{d} - \vc{s}_T$, which contains the subpixel errors of the generator alone.
    The black lines are the boundaries of the 12 base resolution pixels, and the two panels have separate color scales.
    Only the left residual is larger along these boundaries in the polar caps, as is the difference map $\Delta\vc{m}$ in Fig.~\ref{fig:validation_diff_map}, while the right residual changes only with latitude, so the pattern of the difference map along these boundaries comes from the subpixel error of the pointing matrix.}
    \label{fig:validation_residual}
\end{figure*}

The TOD generation and the pointing matrix of the mapmaking both interpolate the sky bilinearly, but, as discussed in Sect.~\ref{sec:method:interp:moments}, each TOD sample averages the subpixel error down over thousands of beam nodes and keeps the interpolation transfer function term, while the pointing matrix commits the full subpixel error of a single interpolation, which we measure across the sphere in Appendix~\ref{app:pointing}.
To test the interpolation transfer function term, which the map comparison does not test, and to find which of the two interpolations sets the difference map, we compare the TOD with the exact beam smoothed sky at every sample direction.
We obtain these exact values, which we collect into the TOD $\vc{s}$, by evaluating the spherical harmonic coefficients of the beam smoothed sky directly at the sample directions with \texttt{ducc0} \citep{Reinecke2023}.

We compare the two interpolation methods of Sect.~\ref{sec:method:interp}, bilinear interpolation and the nearest pixel lookup, by generating the TOD with each of them for the same input sky, scan and beam.
Each method smooths the sky by its own interpolation transfer function term of Eq.~(\ref{eq:interp-transfer}).
We predict this term at every sample from Eq.~(\ref{eq:interp-expansion}), with the average moments of each kernel at the local pixel spacings, given by Eq.~(\ref{eq:app-bil-avg}) for bilinear interpolation and by Eqs.~(\ref{eq:app-nn-belt}) and (\ref{eq:app-nn-cap-avg}) for the nearest pixel lookup.
We add it to $\vc{s}$ to obtain $\vc{s}_T$, the TOD of a generator that commits the interpolation transfer function term alone.
This is the same term that the bilinear pointing matrix removes in the mapmaking of Sect.~\ref{sec:validation:mapmaking}.

\begin{figure}
    \centering
    \includegraphics[width=\columnwidth]{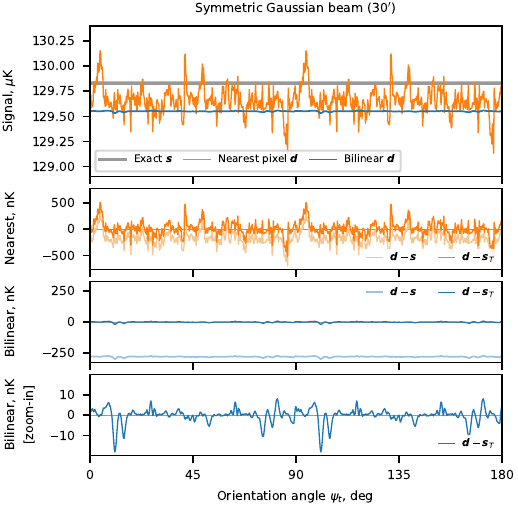}
    \caption{TOD of the centered Gaussian beam shown in the left panel of Fig.~\ref{fig:validation_pixel_maps} at a fixed pointing of the detector, as the beam turns through the orientation angles $\psi_t$ from $0^\circ$ to $180^\circ$.
    Top: the exact value $\vc{s}$, i.e., the sky evaluated exactly at the beam nodes and summed with the beam weights, and the TOD $\vc{d}$ of nearest pixel and of bilinear interpolation.
    Second panel: the residuals $\vc{d} - \vc{s}$ and $\vc{d} - \vc{s}_T$ of nearest pixel interpolation, where $\vc{s}_T$ adds the predicted interpolation transfer function term of the interpolation method to $\vc{s}$.
    Third panel: the same residuals for bilinear interpolation.
    Bottom: the residuals of bilinear interpolation, zoomed in around zero.
    The error of bilinear interpolation is dominated by its removable interpolation transfer function term, while the error of nearest pixel interpolation is dominated by its subpixel error.}
    \label{fig:validation_rotation}
\end{figure}

Figure~\ref{fig:validation_rotation} shows the TOD of both methods at a fixed pointing of the detector, where we turn the beam through the orientation angles $\psi_t$ from $0^\circ$ to $180^\circ$.
The beam is symmetric, so by the second requirement of Sect.~\ref{sec:method:interp} the TOD should not change with $\psi_t$.
At this pointing we evaluate the sky exactly at every beam node with \texttt{ducc0} and sum these values with the beam weights.
This sum is Eq.~(\ref{eq:core}) with the interpolated map values replaced by the exact values of the sky, so it differs from $\vc{d}$ only by the error of the interpolation, and we take it as $\vc{s}$ at this pointing.
It agrees with the harmonic smoothing of Eq.~(\ref{eq:gaussian_bell}) evaluated with \texttt{ducc0} at the same pointing to about $0.2$~nK, which is the total error of the beam pixel map and of its clustering.

In the top panel of Fig.~\ref{fig:validation_rotation}, $\vc{s}$ does not change with $\psi_t$, and the TOD of bilinear interpolation lies below it by a nearly constant offset.
The TOD of nearest pixel interpolation jumps as the beam turns, and on average it lies between $\vc{s}$ and the TOD of bilinear interpolation, because both methods smooth the sky and the nearest pixel kernel is narrower along longitude, as the second moments of Eq.~(\ref{eq:kernel-moments-values}) show.
In the second panel, the residual $\vc{d} - \vc{s}$ of nearest pixel interpolation has a mean of about $-170$~nK, and our prediction of its interpolation transfer function term accounts for this offset, since the residual $\vc{d} - \vc{s}_T$ has a mean close to zero.
The jumps that remain have an RMS of about $130$~nK and occur whenever a beam node crosses a boundary between \healpix\ pixels, as illustrated in Fig.~\ref{fig:interpolation_motivation}, so these jumps represent the subpixel error of nearest pixel interpolation.
In the third panel, the residual $\vc{d} - \vc{s}$ of bilinear interpolation lies at about $-280$~nK, and in the bottom panel its residual $\vc{d} - \vc{s}_T$ stays within about $20$~nK of zero.
Hence, we can conclude that the error of bilinear interpolation is dominated by its interpolation transfer function term, which we can predict and which the mapmaking removes exactly through the bilinear pointing matrix, while the error of nearest pixel interpolation is dominated by its subpixel error, which changes with $\psi_t$.

The full scan confirms this result, and we quote each residual over the full scan by its RMS over all samples, relative to the RMS of the exact signal, $\sigma_s = 84.2$~$\mu$K.
The residual $\vc{d} - \vc{s}$ has an RMS of $3.78 \cdot 10^{-3}\,\sigma_s$ for bilinear interpolation and $2.19 \cdot 10^{-3}\,\sigma_s$ for the nearest pixel lookup, so the two are comparable.
The TOD generation does not subtract the interpolation transfer function term, and we subtract our prediction here only to separate the two parts of the error.
The residual $\vc{d} - \vc{s}_T$ has an RMS of $4.47 \cdot 10^{-5}\,\sigma_s$ for bilinear interpolation and $1.68 \cdot 10^{-3}\,\sigma_s$ for the nearest pixel lookup, so the subpixel error of the nearest pixel lookup is almost forty times larger.
Therefore, bilinear interpolation is the better choice for the TOD generation, because most of its error is the interpolation transfer function term, which the mapmaking removes through its pointing matrix.
We treat the bilinear value as an upper bound on its subpixel error, because the residual also contains the part of the interpolation transfer function term that our second order prediction misses, and the error of the beam pixel map and its clustering, which at the pointing of Fig.~\ref{fig:validation_rotation} is about $0.2$~nK and is small compared with the residual.

The difference map is built from a different TOD residual, in which the pointing matrix takes the place of the exact synthesis.
The pointing matrix reads the harmonic reference map $\vc{m}_{\mathrm{harm}}$ at the sample directions by bilinear interpolation, so $\mat{P}\,\vc{m}_{\mathrm{harm}}$ is the TOD from which the mapmaking would return $\vc{m}_{\mathrm{harm}}$ exactly.
Subtracting $\vc{m}_{\mathrm{harm}} = (\mat{P}^T \mat{P})^{-1} \mat{P}^T \mat{P}\, \vc{m}_{\mathrm{harm}}$ from the solution of Eq.~(\ref{eq:ls_mapmaking}), we can write the difference map as:
\begin{equation}
    \Delta\vc{m} = (\mat{P}^T \mat{P})^{-1} \mat{P}^T \left(\vc{d} - \mat{P}\,\vc{m}_{\mathrm{harm}}\right).
    \label{eq:diff-map-residual}
\end{equation}
The TOD $\vc{d}$ and the TOD $\mat{P}\,\vc{m}_{\mathrm{harm}}$ carry the same transfer function term, so it cancels in $\vc{d} - \mat{P}\,\vc{m}_{\mathrm{harm}}$, and only the subpixel errors of the generator and of the pointing matrix remain.
The RMS of $\vc{d} - \mat{P}\,\vc{m}_{\mathrm{harm}}$ is $1.09 \cdot 10^{-3}\,\sigma_s$, which is 24 times the RMS of the bilinear $\vc{d} - \vc{s}_T$, so the subpixel error of the pointing matrix sets the difference map.

However, the two TOD residuals remove the interpolation transfer function term in different ways.
In $\vc{d} - \mat{P}\,\vc{m}_{\mathrm{harm}}$ it cancels, because the generator and the pointing matrix interpolate bilinearly on the same grid, and what remains are the subpixel errors of both.
In $\vc{d} - \vc{s}_T$ we subtract our prediction of the term, and what remains are the errors of the generator alone.
Comparing how the two residuals are distributed over the sky therefore shows which of the two interpolations produces the pattern of the difference map $\Delta\vc{m}$ in Fig.~\ref{fig:validation_diff_map}.

Figure~\ref{fig:validation_residual} shows this comparison.
Both residuals fluctuate from sample to sample, so for each region of $\nside = 16$ we take their RMS over all samples whose directions fall in that region.
Each region collects enough samples to average over these fluctuations, while each base resolution pixel still spans $16 \times 16$ regions, which is enough to resolve the pattern across it.
The residual $\vc{d} - \mat{P}\,\vc{m}_{\mathrm{harm}}$ is larger along the boundaries of the base resolution pixels in the polar caps, as is the difference map $\Delta\vc{m}$.
The residual $\vc{d} - \vc{s}_T$ changes with latitude but shows no visible change between the boundaries of the base resolution pixels and their centers, so the pattern of the difference map $\Delta\vc{m}$ comes from the subpixel error of the pointing matrix, which Eq.~(\ref{eq:diff-map-residual}) carries from $\vc{d} - \mat{P}\,\vc{m}_{\mathrm{harm}}$ into the map.
The larger residual along the boundaries of the base resolution pixels follows from how neighboring rings are offset in longitude in the polar caps, as we show in Appendix~\ref{app:pointing}.

The TOD residual $\vc{d} - \mat{P}\,\vc{m}_{\mathrm{harm}}$ consists of the subpixel errors of the generator and of the pointing matrix, which change from sample to sample with the position inside the pixel and place power at multipoles the sky never carried.
After the mapmaking they give the nearly flat spectrum of the difference map $\Delta\vc{m}$ in Fig.~\ref{fig:offset_and_central_comp}.
This spectrum rises slowly toward the highest multipoles, because to recover the sky Eq.~(\ref{eq:ls_mapmaking}) undoes the smoothing $\tilde{T}_\ell$ of the pointing matrix, and it undoes this smoothing for the subpixel errors as well, which amplifies them more at smaller scales.

A small part of the difference map $\Delta\vc{m}$ is correlated with the input sky, and it comes from the same subpixel error of the pointing matrix.
The pointing matrix smooths the sky by an amount that depends on where the sample falls inside its pixel, from no smoothing on a pixel center to the most smoothing halfway between centers, while the TOD carries the smoothing averaged over the pixel.
The two agree on average, but each pixel is visited by a finite number of samples, so the average is not reached exactly and leaves a small bias in the map.
The size of this bias depends on the pixel size, on the number of samples per pixel, and on how they fall inside the pixels, so it is a property of the scan and of the map resolution.
For our scan, over the multipoles up to $\ell \approx 900$, where the beam smoothed CMB lies at least three orders of magnitude above the spectrum of the difference map $\Delta\vc{m}$, the bias is equivalent to a change of the beam width by $0.018''$ on a $30'$ beam.
At this level it lies far below the cosmic variance of the TT spectrum at every multipole.

For a centered Gaussian beam, the real-space convolution therefore reproduces the harmonic convolution up to the subpixel error of the pointing matrix.
The sensitivity of the map comparison is set by the pointing matrix of the mapmaking and not by the convolution method, whose own subpixel error is 24 times smaller in the TOD.
A pointing matrix based on the nearest pixel lookup would make the comparison less sensitive still, because its error is larger than the bilinear one at every band limit that a map of a given resolution can carry, as shown in Appendix~\ref{app:pointing}, and it would leave the interpolation transfer function term in the map.

\subsubsection{Offset beam}
\label{sec:validation:offset}

To test the real-space convolution with a beam pixel map that is asymmetric about the pointing, we consider the symmetric Gaussian beam of Sect.~\ref{sec:validation:centered} offset by $30'$ from the pointing, as shown in the middle panel of Fig.~\ref{fig:validation_pixel_maps}, and we generate the TOD with the same scan as in Sect.~\ref{sec:validation:centered}.
Each sample then measures the sky in a region centered $30'$ away from the pointing.
As the beam is still symmetric about its offset center, each sample is the value of the sky smoothed by the beam of Sect.~\ref{sec:validation:centered} at the direction of the beam center.
While we simulate the TOD with the offset beam, we give the pointing matrix the direction of the beam center as the pointing of each sample.
The mapmaking then recovers the sky map convolved with the symmetric Gaussian beam, to which the harmonic reference of Eq.~(\ref{eq:gaussian_bell}) applies.

Figure~\ref{fig:offset_and_central_comp} shows the power spectrum of the map made with the offset beam as the dashed orange line.
This spectrum coincides with the spectrum for the centered beam at all multipoles, so it follows the harmonic reference up to $\ell \approx 1100$.
The difference map $\Delta\vc{m}$ for the offset beam, which we do not present here for the sake of brevity, has the same RMS and power spectrum as the difference map for the centered beam, and it shows the pattern along the boundaries of the base resolution pixels in the polar caps of Fig.~\ref{fig:validation_diff_map}.
The two difference maps are nevertheless uncorrelated, since the samples of the offset beam fall in other pixels, where the subpixel error of the pointing matrix has other values.
The pattern appears in both difference maps, which confirms that it is set by the pointing matrix in the mapmaking process, as explained in Sect.~\ref{sec:validation:residual}.
Thus, the real-space convolution with a beam pixel map that is asymmetric about the pointing reproduces the harmonic convolution to the same precision as the convolution with the centered beam.

\subsection{Two-component Gaussian beam}
\label{sec:validation:twobeam}

\begin{figure}
    \centering
    \includegraphics[width=1.0\linewidth]{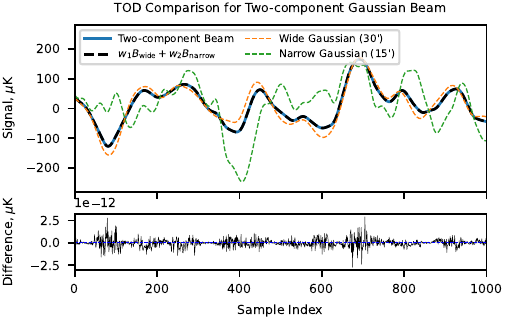}
    \caption{Section of the TOD for the two-component Gaussian beam of the right panel of Fig.~\ref{fig:validation_pixel_maps}.
    Top: TOD of the two-component beam (solid blue), TODs of its wide and narrow components (dashed orange and green, respectively), and their weighted sum of Eq.~(\ref{eq:superposition}) (dashed black).
    Bottom: difference between the TOD of the two-component beam and the weighted sum.
    Either component alone differs from the two-component beam by up to about $100~\mu$K, while the weighted sum follows it to about $10^{-12}~\mu$K, the round-off of double-precision arithmetic.}
    \label{fig:double_beam_tod}
\end{figure}

In Sect.~\ref{sec:validation:offset} the offset beam is still a symmetric Gaussian about its own center, and this symmetry gives the harmonic reference.
Let us now consider a beam that has no such center, which we build as the sum of two offset Gaussian components, a wide component with $\mathrm{FWHM} = 30'$ and a narrow component with $\mathrm{FWHM} = 15'$, shown in the right panel of Fig.~\ref{fig:validation_pixel_maps}.
No change of pointing makes this beam symmetric, so it has no transfer function $\bell$, and the harmonic reference of Eq.~(\ref{eq:gaussian_bell}) does not apply.
Instead, we use the linearity of Eq.~(\ref{eq:core}) in the weights $b_s$.

\subsubsection{Superposition of the components}
\label{sec:validation:superposition}

The beam pixel map of the two-component beam is the sum of the beam pixel maps of its two components, and after the weights $b_s$ are normalized to unit sum, each component enters it with the fraction of the total power that it carries.
We can then write the TOD of the two-component beam $d_t$ as the weighted sum of the TODs of the wide and the narrow component $d_t^{\mathrm{wide}}$ and $d_t^{\mathrm{narrow}}$ as:
\begin{equation}
    d_t = w_1\, d_t^{\mathrm{wide}} + w_2\, d_t^{\mathrm{narrow}},
    \label{eq:superposition}
\end{equation}
where the weights $w_1$ and $w_2$ are the power fractions of the wide and the narrow component.
Both components have unit peak amplitude, and the power of a Gaussian with unit peak amplitude is $2\pi\sigma^2$, with $\sigma = \mathrm{FWHM}/\sqrt{8\ln 2}$.
The power fraction of each component is therefore set by the square of its FWHM,\footnote{The weights $w_1$ and $w_2$ that we compute as the sums of the weights $b_s$ of the two component beam pixel maps differ from the values of Eq.~(\ref{eq:weights}) by $5.5 \cdot 10^{-7}$.
Each beam pixel map samples its Gaussian at the nodes of a grid with $1'$ spacing, and the sum of these samples, weighted by the solid angle of each grid cell, approximates the integral of the continuous Gaussian only up to the discretization error of the grid.}
which gives:
\begin{equation}
    \begin{aligned}
        w_1 &= \frac{\mathrm{FWHM}_{\mathrm{wide}}^2}{\mathrm{FWHM}_{\mathrm{wide}}^2 + \mathrm{FWHM}_{\mathrm{narrow}}^2} = 0.8, \\
        w_2 &= \frac{\mathrm{FWHM}_{\mathrm{narrow}}^2}{\mathrm{FWHM}_{\mathrm{wide}}^2 + \mathrm{FWHM}_{\mathrm{narrow}}^2} = 0.2.
    \end{aligned}
    \label{eq:weights}
\end{equation}
Each component is an offset Gaussian beam of the kind validated in Sect.~\ref{sec:validation:offset}, so Eq.~(\ref{eq:superposition}) carries that validation over to the two-component beam.
Clustering gives each beam pixel map its own set of clusters, so it is not linear in the weights $b_s$, and we generate the three TODs without the clustering of Sect.~\ref{sec:method:clustering}.

Figure~\ref{fig:double_beam_tod} shows a section of the four TODs.
In the top panel, the TODs of the wide and the narrow component differ from the TOD of the two-component beam by up to about $100~\mu$K, while their weighted sum of Eq.~(\ref{eq:superposition}) lies on top of it.
The bottom panel shows the difference between the TOD of the two-component beam and the weighted sum, which stays at about $10^{-12}~\mu$K, a relative difference of about $10^{-14}$.
This difference is the round-off of double-precision arithmetic, so the real-space convolution satisfies Eq.~(\ref{eq:superposition}) exactly.
Thus, the real-space convolution with a beam that has no symmetric transfer function agrees with the superposition of its two components, each of which reproduces the harmonic convolution as validated in Sect.~\ref{sec:validation:offset}.

\subsubsection{Comparison with total convolution}
\label{sec:validation:totalconv}

\begin{figure}
    \centering
    \includegraphics[width=1.0\linewidth]{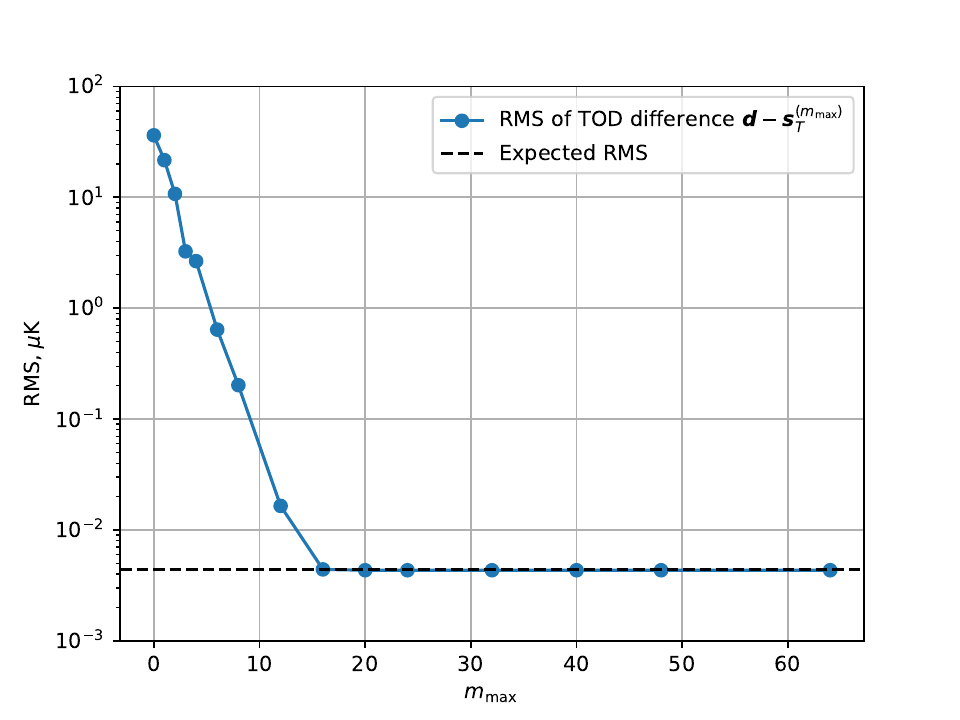}
    \caption{RMS of the residual $\vc{d} - \vc{s}_T^{(m_{\max})}$ between the TOD of the two-component beam and its total convolution, as a function of the largest azimuthal index $m_{\max}$ kept in the beam coefficients $b_{\ell m}$ (solid blue), and $\mathrm{RMS}_{\mathrm{exp}}$ of Eq.~(\ref{eq:tc_expected}), expected without truncation (dashed black).
    The residual falls as $m_{\max}$ grows and reaches $\mathrm{RMS}_{\mathrm{exp}}$ at $m_{\max} \approx 16$, above which the real-space and the total convolution agree to the subpixel error of the generator.}
    \label{fig:tc_mmax}
\end{figure}

So far we have validated the two-component beam through its components, because the beam itself has no transfer function $\bell$.
A harmonic convolution with an asymmetric beam nevertheless exists, and it is called ``total convolution'' \citep{Wandelt2001, Prezeau2010}.
Total convolution expands the sky in its spherical harmonic coefficients $a_{\ell m}$ and the beam in its coefficients $b_{\ell m}$ about the pointing, where for the beam the index $m$ describes its azimuthal structure around the pointing.
Its cost scales as $\mathcal{O}(\ell_{\max}^3 m_{\max})$, where $m_{\max}$ is the largest $|m|$ of the beam kept in the sum (\citealt[Sect.~V]{Wandelt2001}; \citealt[Sect.~3.1]{Prezeau2010}), so in practice the coefficients $b_{\ell m}$ are truncated at the smallest $m_{\max}$ that describes the beam.
Let us compare the TOD of the two-component beam directly with its total convolution, and find how large $m_{\max}$ must be for the two to agree.

We compute the coefficients $b_{\ell m}$ from the beam pixel map of the two-component beam itself, as the harmonic coefficients of the weights $b_s$ placed at the beam nodes, expanded about the pointing at the center of the beam pixel map.
These coefficients describe the same discrete beam as Eq.~(\ref{eq:core}), so any difference between the two results comes from the convolution and not from the beam.
We evaluate the total convolution with the \texttt{totalconvolve} module of \texttt{ducc0} \citep{Reinecke2023}, with $\ell_{\max} = 2048$ and a requested accuracy of $10^{-10}$, for values of $m_{\max}$ from 0 to 64.
For each $m_{\max}$ we take its values at the pointings of the samples of $\vc{d}$ from Sect.~\ref{sec:validation:twobeam} and collect them into $\vc{s}^{(m_{\max})}$, which approaches the exact signal $\vc{s}$ of the two-component beam as $m_{\max}$ grows.
The TOD $\vc{d}$ contains the interpolation transfer function term of the bilinear kernel, and the total convolution does not, so as in Sect.~\ref{sec:validation:residual} we add this term, predicted for the two-component beam, to $\vc{s}^{(m_{\max})}$ and obtain $\vc{s}_T^{(m_{\max})}$.
The residual $\vc{d} - \vc{s}_T^{(m_{\max})}$ then contains the subpixel error of the generator and the error of the truncation of $b_{\ell m}$.

Without truncation, $\vc{s}_T^{(m_{\max})}$ equals $\vc{s}_T$ of the two-component beam, which is the weighted sum of Eq.~(\ref{eq:superposition}) of $\vc{s}_T^{\mathrm{wide}}$ and $\vc{s}_T^{\mathrm{narrow}}$, in the same way as $\vc{d}$ is the weighted sum of $\vc{d}^{\mathrm{wide}}$ and $\vc{d}^{\mathrm{narrow}}$.
The residual $\vc{d} - \vc{s}_T^{(m_{\max})}$ is then the weighted sum of the residuals of the two components, $\vc{d}^{\mathrm{wide}} - \vc{s}_T^{\mathrm{wide}}$ and $\vc{d}^{\mathrm{narrow}} - \vc{s}_T^{\mathrm{narrow}}$, which we compute from the exact synthesis of Sect.~\ref{sec:validation:residual} for each component.
The two components are centered at different directions, so their samples fall in different pixels, and their residuals are uncorrelated, as in Sect.~\ref{sec:validation:offset}.
We can then write the RMS of $\vc{d} - \vc{s}_T^{(m_{\max})}$ expected without truncation as:
\begin{equation}
    \mathrm{RMS}_{\mathrm{exp}} = \sqrt{w_1^2\, \mathrm{RMS}_{\mathrm{wide}}^2 + w_2^2\, \mathrm{RMS}_{\mathrm{narrow}}^2},
    \label{eq:tc_expected}
\end{equation}
where $\mathrm{RMS}_{\mathrm{wide}}$ and $\mathrm{RMS}_{\mathrm{narrow}}$ are the RMS of the residuals of the wide and the narrow component.

Figure~\ref{fig:tc_mmax} shows the RMS of the residual $\vc{d} - \vc{s}_T^{(m_{\max})}$ as a function of $m_{\max}$.
At $m_{\max} = 0$ the total convolution keeps only the part of the beam that is symmetric about the pointing, and the residual has an RMS of about $40~\mu$K, about half of the RMS of the signal.
As $m_{\max}$ grows, the RMS falls by about an order of magnitude for every increase of $m_{\max}$ by four, until it reaches $\mathrm{RMS}_{\mathrm{exp}} \approx 4 \cdot 10^{-3}~\mu$K at $m_{\max} \approx 16$.
Above this value the residual stays at $\mathrm{RMS}_{\mathrm{exp}}$, so the truncation error has fallen below the subpixel error of the generator.
Thus, once $m_{\max}$ resolves the azimuthal structure of the beam, the real-space convolution and the total convolution of the same beam pixel map agree to the subpixel error expected from the two components.

The value $m_{\max} \approx 16$ is set by the azimuthal structure of this beam about the pointing, which comes from the offsets of its two components, so it holds for this beam only.
The real-space convolution uses the beam pixel map directly, so it needs no choice of $m_{\max}$, and its cost depends on the number of beam nodes and not on $\ell_{\max}$, $m_{\max}$, or the asymmetry of the beam.

\subsection{Summary of the validation}
\label{sec:validation:summary}

Together, the three tests show that the real-space convolution reproduces the harmonic convolution.
For the centered and the offset beam, the difference map $\Delta\vc{m}$ lies orders of magnitude below the sky smoothed by the beam, so the map made from the TOD follows the harmonic reference at all multipoles where the beamed sky lies above $\Delta\vc{m}$.
This difference map is set by the subpixel error of the pointing matrix in the mapmaking, while the subpixel error of the real-space convolution is smaller in the TOD, because each TOD sample averages it over many beam nodes.
In the time domain, where no mapmaking is involved, the TOD agrees with the exact beam smoothed sky once the predicted interpolation transfer function term is added, and the remaining subpixel error of bilinear interpolation is almost forty times smaller than that of the nearest pixel lookup.
The two-component beam extends this agreement to a beam that has no symmetric transfer function, because its TOD is the exact superposition of the TODs of two offset Gaussian beams, and this TOD agrees with the total convolution of the same beam pixel map once the expansion of the beam resolves its azimuthal structure.
Hence, the real-space convolution agrees with the harmonic convolution to the precision that the map comparison can resolve, and this precision is limited by the mapmaking and not by the convolution.
All three tests use the $I$ component alone, and we study the polarization in Sect.~\ref{sec:leakage}.

%% file: sections/leakage.tex
\section{Beam leakage analysis}
\label{sec:leakage}

\begin{figure*}
    \centering
    \includegraphics[width=0.4\textwidth]{figures/gaussian_beam_pixel_map.pdf}
    \includegraphics[width=0.4\textwidth]{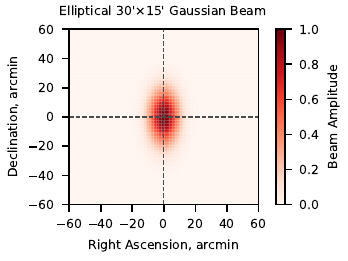}
    \caption{Beam pixel maps used in the leakage analysis.
    The dashed lines mark zero right ascension and zero declination, so they cross at the pointing.
    Left: symmetric Gaussian beam with $\mathrm{FWHM} = 30'$.
    Right: elliptical Gaussian beam with $\mathrm{FWHM} = 30'$ along its major axis and $15'$ along its minor axis.
    The major axis, vertical in the right panel, is aligned with the scan direction.
    The two beams have the same width along the scan direction, and the elliptical beam is half as wide across it.}
    \label{fig:leakage:beam_maps}
\end{figure*}

The $B$-modes of the CMB polarization carry the signature of primordial gravitational waves, and the asymmetry of a beam leaks temperature and $E$-modes into them, as we discussed in Sect.~\ref{sec:intro}.
The real-space convolution method applies the same operation to $Q$ and $U$ as to $I$, the weighted sum over beam nodes of Eq.~(\ref{eq:core}), so polarization requires no change to the beam description and adds only the spin-2 frame correction in the formalism of Sect.~\ref{sec:method:spin2}.
The validation of Sect.~\ref{sec:validation} established the accuracy of this operation, and the spin-2 frame correction adds no measurable error to it, since for an $E$-only sky the residual $\vc{d} - \vc{s}_T$ of Sect.~\ref{sec:validation:residual} agrees to within a few percent with the residual of a temperature sky with the same power spectrum, with and without the HWP.
A validation of one Stokes component cannot test the leakage of one Stokes component into the others, and this leakage depends on the beam, on the scan, and on the mapmaking, so it is not a property of the TOD generation alone.
In this section we therefore first test the TOD generation on the signal from which the leakage of an asymmetric beam originates, and then show, as an example of an application, the leakage that this beam creates in the maps.

In real experiments the mapmaking usually treats the beams as symmetric, so the asymmetry of the beams leaks temperature into polarization in the maps, and the analysis has to model this leakage \citep{Planck2020V, Lungu2022}.
The part of the beam that the model does not describe leaves a residual leakage that biases cosmological results \citep{Planck2020V, BICEP2_2015, BICEP2Keck2019, Elwood_2026}.
In our simulations we assume the beam to be perfectly known, so the simulated leakage is the leakage of the beam the detector actually has.

A beam that is not axially symmetric about its center couples the Stokes components in two ways.
For the unpolarized signal, the asymmetric beam makes each TOD sample depend on the orientation angle $\psi_t$, and the mapmaking attributes part of this dependence to $Q$ and $U$.
For the polarized signal, the asymmetric beam smooths $Q$ and $U$ differently along its two axes, and the orientation of these axes on the sky changes with the orientation angle $\psi_t$, which mixes the $E$- and $B$-modes.
We study the first leakage in Sect.~\ref{sec:leakage:t2p} and the second in Sect.~\ref{sec:leakage:e2b}, each with and without the HWP modulation of Sect.~\ref{sec:method:hwp}.

The two leakages originate from different Stokes components of the sky, and in order to isolate them we use two different input maps, each containing only one of these components.
In both cases we use the CMB map simulated in Sect.~\ref{sec:validation:mapmaking} and keep only the relevant part of its spherical harmonic coefficients $a_{\ell m}$.
For the temperature-only map we discard the $Q$ and $U$ signals, and for the $E$-only map we set the $a_{\ell m}$ coefficients of $I$ and of the $B$-modes to zero and synthesize the $Q$ and $U$ maps again without them.
By construction, neither map contains $B$-modes, so any $B$-mode power in the output maps is leakage, from temperature into polarization ($T \to P$) for the first map, which creates both spurious $E$- and $B$-modes, and from $E$-modes into $B$-modes ($E \to B$) for the second.

Figure~\ref{fig:leakage:beam_maps} shows the two beams that we convolve both maps with.
As in Sect.~\ref{sec:validation}, the first beam is a symmetric Gaussian beam with $\mathrm{FWHM} = 30'$, shown in the left panel.
The second beam, in the right panel, is an elliptical Gaussian beam with the same FWHM of $30'$ along the scan direction and $15'$ across it.
We chose this extreme axis ratio of two deliberately, to separate the leakage of the elliptical beam from the errors of the simulation at high contrast.

\begin{figure}
    \centering
    \includegraphics[width=\columnwidth]{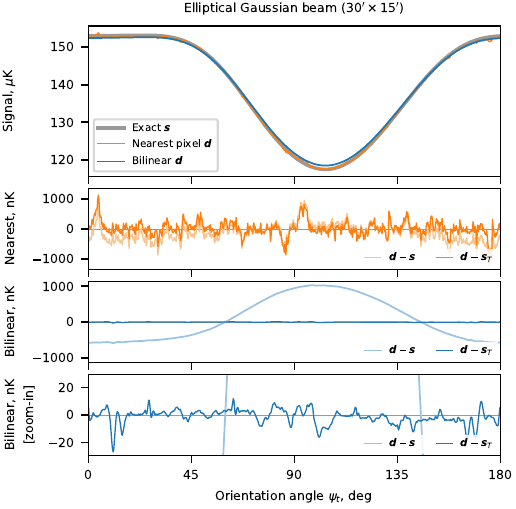}
    \caption{TOD of the elliptical beam shown in the right panel of Fig.~\ref{fig:leakage:beam_maps} for the temperature-only map at a fixed pointing of the detector, as the beam turns through the orientation angles $\psi_t$ from $0^\circ$ to $180^\circ$, with the same panels as Fig.~\ref{fig:validation_rotation}.
    Both interpolation methods reproduce the dependence of the exact value $\vc{s}$ on the orientation of the beam.
    Similar to the symmetric beam, the error of bilinear interpolation is dominated by its removable interpolation transfer function term, which now changes with the orientation of the beam, while the error of nearest pixel interpolation is dominated by its subpixel error.}
    \label{fig:leakage:rotation}
\end{figure}

Before we turn to the maps, let us consider the effects of the asymmetry at the TOD level, where they appear as an additional dependence of each sample on the orientation angle $\psi_t$, from which both leakages originate.
Figure~\ref{fig:leakage:rotation} shows this dependence for the elliptical beam and the temperature-only map, as we turn the beam about a fixed pointing of the detector from $\psi_t = 0^\circ$ to $180^\circ$.
As in Sect.~\ref{sec:validation:residual}, we obtain the exact value $\vc{s}$ by evaluating the sky exactly at the beam nodes with \texttt{ducc0} \citep{Reinecke2023} and summing these values with the beam weights.
In the top panel, $\vc{s}$ changes by about $35$~$\mu$K as the beam turns, and the TOD of both interpolation methods follows it.
In the second panel, the residuals of nearest pixel interpolation jump as for the symmetric beam, and its residual $\vc{d} - \vc{s}_T$ has an RMS of about $240$~nK.
In the third panel, the residual $\vc{d} - \vc{s}$ of bilinear interpolation follows the orientation of the beam, since the interpolation kernel of Sect.~\ref{sec:method:interp:moments} is fixed to the sky while the beam turns with $\psi_t$, so the same smoothing acts on a signal that changes with $\psi_t$.
Our prediction $\vc{s}_T$ follows this dependence as well, and in the bottom panel the residual $\vc{d} - \vc{s}_T$ of bilinear interpolation stays within about $30$~nK of zero, the same order as for the symmetric beam.
Therefore, the TOD generation reproduces the dependence on $\psi_t$ that causes the leakage of the elliptical beam, and the asymmetry of the beam does not increase its error.

We simulate a single detector without noise, which observes the full sky with the same scanning strategy as in Sect.~\ref{sec:validation}.
The detector measures a combination of $I$, $Q$, and $U$ set by its polarization angle $\psi_t$ through Eq.~(\ref{eq:tod_total}), so the mapmaking separates $Q$ and $U$ from $I$ in each pixel through the different angles $\psi_t$ of the samples that fall into this pixel.
An uneven distribution of these angles leaves part of the TOD signal in $Q$ and $U$.

Let us quantify this distribution by representing the polarization angle of each sample, $\psi_t$ without the HWP, as a unit vector $e^{2i\psi_t}$ in the complex plane.
We take the length $|\langle e^{2i\psi_t} \rangle|$ of the average of these vectors over the samples in a pixel as the measure of the spread.
This length is equal to one when all samples share the same angle and zero when the angles are spread evenly in all directions.

Without the HWP, the median of $|\langle e^{2i\psi_t} \rangle|$ over all pixels of our scan is about 0.3, so the angles are spread somewhat unevenly.
A rotating HWP turns the polarization angle of the measurement from $\psi_t$ to $\psi_t + 2\varphi_t$, as shown in Sect.~\ref{sec:method:hwp}.
The added angle $2\varphi_t$ spreads the angles in every pixel independently of the scan.
With the HWP, the median of $|\langle e^{2i(\psi_t+2\varphi_t)} \rangle|$ drops by a factor of ten, to about 0.03, an almost even angle distribution.
Henceforth, we compare each TOD both with and without the HWP.
We assume the HWP to be ideal and the beam not to change with the HWP angle, so the maps contain none of the effects of a real HWP, which could produce $B$-modes of their own \citep{Duivenvoorden2021}.

We create the maps with the same mapmaker and the same bilinear pointing matrix as in Sect.~\ref{sec:validation:mapmaking}, now solving for all Stokes components ($I$, $Q$, $U$) together.
In addition to the spin-2 correction applied during the TOD generation, we apply a similar correction to the pointing matrix during the mapmaking.
The correction is needed because $Q$ and $U$ of the four neighboring pixels are defined relative to different local meridians.
Their weighted sum without the correction would mix the $E$- and $B$-modes, same as in the TOD generation.

Spurious $B$-modes can then come from three sources: the asymmetry of the beam, the errors of the TOD generation, and the errors from the mapmaking procedure.
In the validation of Sect.~\ref{sec:validation}, the error from the mapmaking dominated the difference map, as discussed in Sect.~\ref{sec:validation:residual}.
There we showed that the subpixel error of the pointing matrix is much larger than that of the TOD generation, because the pointing matrix interpolates the map once per sample, while the TOD generation sums the interpolated sky over many beam nodes, whose subpixel errors average out.
The mapmaking then averages both errors over the samples in each pixel in the same way, so the difference between them remains in the maps.
The maps of this section come from the same pointing matrix, so the same argument holds for them.
To tell the errors of the TOD generation and of the mapmaking apart from the leakage caused by the asymmetry, we use the symmetric beam as the reference, which has no asymmetry.
The $B$-modes of its maps therefore come from the errors of the TOD generation and of the mapmaking alone, and they give the reference level against which we read the leakage of the elliptical beam.

\subsection{Temperature-to-polarization leakage}
\label{sec:leakage:t2p}

\begin{figure*}
    \centering
    \includegraphics[width=\textwidth]{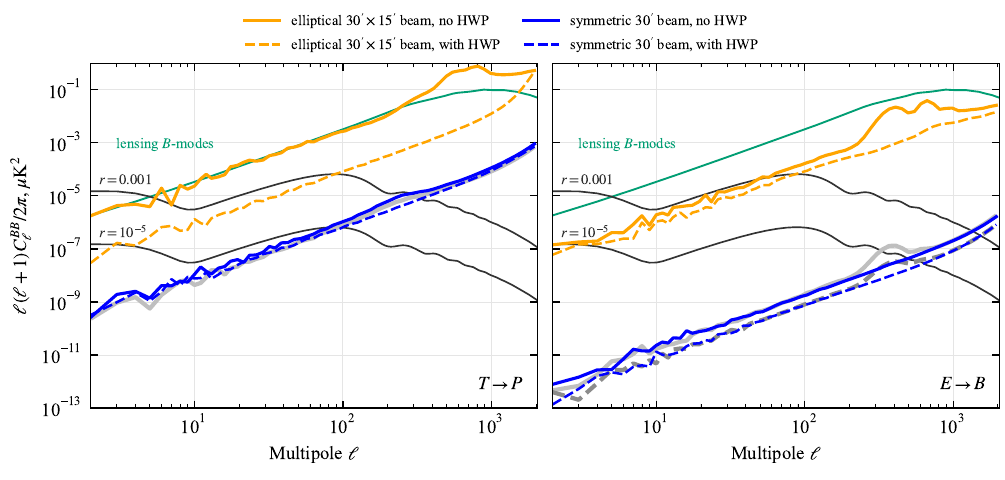}
    \caption{$B$-mode power spectra of the maps made from the temperature-only sky (left) and the $E$-only sky (right), without beam deconvolution.
    The dashed and solid curves show the maps with and without the HWP, respectively.
    The reference curves show the primordial $B$-modes for $r = 10^{-3}$ and $10^{-5}$ and the lensing $B$-modes, all without a beam.
    In the left panel the light grey curve shows twice the $TT$ spectrum of the residual map of the symmetric beam without the HWP, the difference map $\Delta\vc{m}$ of Sect.~\ref{sec:validation:centered}.
    In the right panel the dashed and solid light grey curves show the $EE$ spectra of the residual maps of the symmetric beam with and without the HWP, respectively.
    In both panels the leakage of the elliptical beam lies orders of magnitude above the level of the symmetric beam, which follows the residual, and the HWP reduces the $T \to P$ leakage much more than the $E \to B$ leakage.}
    \label{fig:leakage:spectra}
\end{figure*}

Let us first consider the leakage from temperature into polarization.
In power, the temperature anisotropies of the CMB are about eight orders of magnitude brighter than the primordial $B$-modes for $r = 10^{-3}$, so even a small fraction of the temperature signal that leaks into polarization can exceed the $B$-modes we search for.
This is the leakage that the analyses of real experiments have to model, as discussed at the beginning of this section.
We quantify it as the $B$-mode power of the maps made from the temperature-only sky, with the symmetric and the elliptical beam, each with and without the HWP.
We then compare the leakage of the elliptical beam with the reference level of the symmetric beam, which bounds the leakage of the TOD generation and of our mapmaking from above.

The left panel of Fig.~\ref{fig:leakage:spectra} shows the $B$-mode power spectra of these maps, as dashed curves with the HWP and as solid curves without the HWP.
The reference curves of the primordial $B$-modes and of the lensing $B$-modes, which gravitational lensing by the large-scale structure converts from the $E$-modes \citep{Zaldarriaga1998}, are not convolved with the beam.
We express the amplitude of each leakage spectrum as an equivalent $r$, which we obtain by a least-squares fit of the primordial $B$-mode spectrum to the leakage spectrum over $20 \le \ell \le 200$.
We choose this range, because it covers the recombination bump of the primordial $B$-modes.

In the left panel, both curves of the symmetric beam rise as $\ell^2$, so their spectrum $C_\ell^{BB}$ is nearly white, and both lie at an equivalent $r$ of about $10^{-5}$.
We take this level as the upper bound on the $T \to P$ leakage that the TOD generation and our mapmaking create together.

Let us investigate what sets this level.
The map of Sect.~\ref{sec:validation:centered} comes from the same TOD as the map of the symmetric beam without the HWP, and the two maps differ only in the mapmaking, which solves for $I$ alone there and for $I$, $Q$, and $U$ here.
The sky has no $B$-modes and the symmetric beam creates no leakage, so the expected $B$-mode power of these maps is zero, and all the power we see is the residual of the TOD generation and of the mapmaking.
The difference map $\Delta\vc{m}$ of Sect.~\ref{sec:validation:centered} is the residual of the same chain in $I$, so its spectrum predicts this level.
The residual of each sample enters $Q$ and $U$ through the weights $\cos 2\psi_t$ and $\sin 2\psi_t$ of Eq.~(\ref{eq:tod_total}), and for evenly spread angles the estimates of $Q$ and $U$ have twice the variance of the estimate of $I$.
This residual has no preferred pattern, so it splits equally into $E$- and $B$-modes, and we expect the $B$-mode spectrum of these maps to be twice the spectrum of $\Delta\vc{m}$.
In the left panel, the light grey curve shows twice the spectrum of $\Delta\vc{m}$, and it lies on the curve of the symmetric beam with the HWP at all multipoles.
Without the HWP, the uneven spread of the angles raises the variance of $Q$ and $U$ further, and the curve lies less than a factor of two higher.
This curve also shows a small bump at $\ell \approx 250$, at the first acoustic peak of the temperature spectrum.
A small part of $\Delta\vc{m}$ is correlated with the input sky, as shown in Sect.~\ref{sec:validation:residual}, and without the HWP the uneven spread of the angles carries part of it into $Q$ and $U$.
In Sect.~\ref{sec:validation:residual} we showed that $\Delta\vc{m}$ is set by the subpixel error of the pointing matrix, so the level of the symmetric beam is dominated by the error of the mapmaking.
The TOD generation of the symmetric beam adds no leakage through the orientation angle $\psi_t$.
Its residual $\vc{d} - \vc{s}_T$ repeats itself after every turn of the beam by $90^\circ$, as seen in the bottom panel of Fig.~\ref{fig:validation_rotation}, since the beam pixel map is clustered using the $C_4$ rotations of Sect.~\ref{sec:method:clustering:c4}.
Therefore, this residual contains no part that changes with $\cos 2\psi_t$ or $\sin 2\psi_t$, and as long as the polarization angles in a sky pixel are spread evenly, the mapmaking attributes none of it to $Q$ and $U$.
Hence, the leakage of the symmetric beam with the HWP, which spreads the polarization angles almost evenly, receives no contribution from the orientation of the beam in the TOD generation and is set by the error of the mapmaking.

The TOD generation and the mapmaking are linear operations, so their residuals add cumulatively to the leakage in the maps of the elliptical beam.
This residual depends on the sky smoothed by the beam, because the subpixel error acts on the second derivatives of the smoothed sky, as shown in Sect.~\ref{sec:validation:residual}.
The light grey curve therefore gives the level of the residual for the symmetric beam, but not exactly for the elliptical beam, which is half as wide across the scan.

The curve of the elliptical beam without the HWP lies three to four orders of magnitude above the curve of the symmetric beam at all multipoles, so the simulation resolves the leakage of the elliptical beam.
Up to $\ell \approx 200$ its spectrum is nearly white and lies close to the lensing $B$-modes level.
This agreement is specific to this strongly elliptical beam, because the leakage depends on the ellipticity of the beam.
At higher multipoles the curve shows bumps at $\ell \approx 500$ and $\ell \approx 800$, at the positions of the second and third acoustic peaks of the temperature spectrum, because the leakage carries the temperature anisotropies into polarization.
The equivalent $r$ of this curve is about 0.02, about five times the prediction $r \approx 4 \cdot 10^{-3}$ of the $R^2$ inflation model discussed in Sect.~\ref{sec:intro}.

The HWP reduces this leakage for two reasons.
First, it spreads the polarization angles in each pixel almost evenly, which separates $Q$ and $U$ from $I$ better in the mapmaking.
Second, the HWP modulates only the polarized part of the TOD, through Eq.~(\ref{eq:HWP_modulation}), while the dependence of the TOD on the orientation of the elliptical beam stays a function of $\psi_t$ alone.
The mapmaking fits $Q$ and $U$ to the dependence on $\psi_t + 2\varphi_t$, so most of the dependence on $\psi_t$ averages out.
In the left panel, the curve of the elliptical beam with the HWP lies about 30 times below the curve without the HWP over the range of the fit.
Its equivalent $r$ is about $5 \cdot 10^{-4}$, just below the curve for $r = 10^{-3}$, and it still lies about two orders of magnitude above the curve of the symmetric beam with the HWP.

Thus, the $T \to P$ leakage of an elliptical beam lies orders of magnitude above the reference level of the symmetric beam, both with and without the HWP, and the HWP reduces this leakage but does not remove it.
This reference level is set mostly by the subpixel error of the pointing matrix, the same error that set the difference map in the validation of Sect.~\ref{sec:validation}, so our measurement of the leakage that the TOD generation creates is limited by the larger leakage that the mapmaking creates.

\subsection{$E$-to-$B$ leakage}
\label{sec:leakage:e2b}

\begin{figure}
    \centering
    \includegraphics[width=\columnwidth]{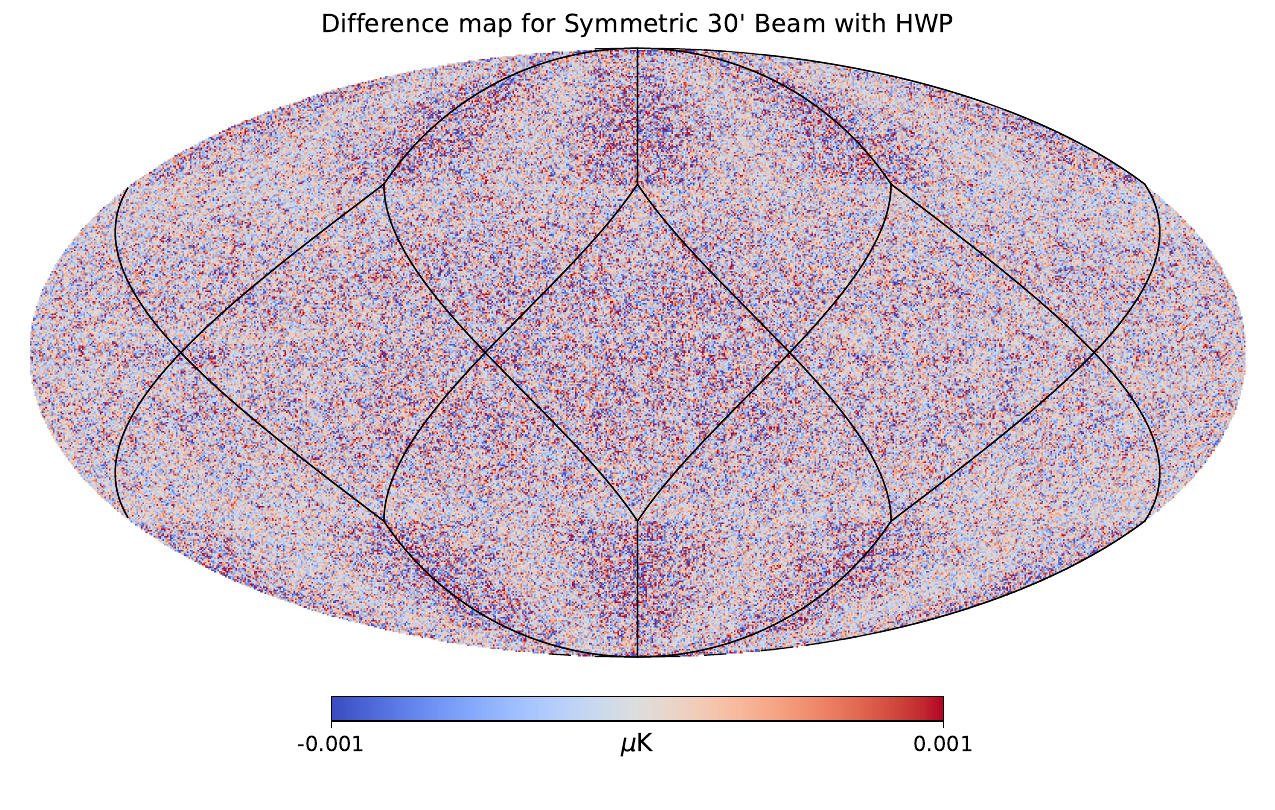}
    \caption{$E$-mode map of the residual of the symmetric beam with the HWP for the $E$-only sky.
    The residual is the map minus the input sky smoothed in spherical harmonic space, and we synthesize the map from its $E$-mode harmonic coefficients.
    The black lines are the boundaries of the 12 base resolution pixels of the \healpix\ grid.
    The $E$-mode spectrum of this map is the dashed light grey curve in the right panel of Fig.~\ref{fig:leakage:spectra}.
    Similar to the difference map $\Delta\vc{m}$ in Fig.~\ref{fig:validation_diff_map}, this residual is highest along these boundaries in the polar caps.}
    \label{fig:leakage:difference_map_E}
\end{figure}

The second leakage path originates from the polarized signal.
Looking at the power spectrum, the $E$-modes of the CMB are three to five orders of magnitude brighter than the primordial $B$-modes for $r = 10^{-3}$ over $20 \le \ell \le 200$, so even a small fraction of them that leaks into $B$-modes can exceed the primordial $B$-modes.
We quantify this leakage as the $B$-mode power of the maps made from the $E$-only sky, with the same beams and the same mapmaking as in Sect.~\ref{sec:leakage:t2p}, each with and without the HWP.
Similar to the $T \to P$ case, we compare the leakage of the elliptical beam with the reference level of the symmetric beam, and we test whether the HWP reduces this leakage as it reduces the $T \to P$ leakage.

The right panel of Fig.~\ref{fig:leakage:spectra} shows the $B$-mode power spectra of these maps, with the same line styles as the left panel, and we express them again as an equivalent $r$.
In the right panel, both curves of the symmetric beam are nearly white, similar to the $T \to P$ case, but lie at a much lower equivalent $r$ of about $10^{-8}$, about three orders of magnitude below their level in the left panel.
We attribute it to the fact that the residual of the symmetric beam scales with the sky, and the $E$-only sky is much fainter than the temperature-only sky.

To find what sets this level, we define the residual map for the $E$-only sky in the same way as $\Delta\vc{m}$ in Sect.~\ref{sec:validation:centered}, i.e., the map of the symmetric beam minus the input sky smoothed in spherical harmonic space.
Figure~\ref{fig:leakage:difference_map_E} shows the $E$-modes of the symmetric beam residual map with the HWP.
Like $\Delta\vc{m}$ in Fig.~\ref{fig:validation_diff_map}, it is the highest along the boundaries of the base resolution pixels in the polar caps, and in Sect.~\ref{sec:validation:residual} we traced the source of this pattern to the pointing matrix of the mapmaking.
The residual of the symmetric beam for the $E$-only sky is therefore dominated by the error of the mapmaking, same as it was for the temperature-only sky.

Both the $E$- and the $B$-modes of the symmetric beam residual are estimated from $Q$ and $U$, so the factor of two of Sect.~\ref{sec:leakage:t2p} does not enter.
Hence, we expect the $B$-mode spectrum of the maps of the symmetric beam to be equal to the $E$-mode spectrum of its residual.
In the right panel of Fig.~\ref{fig:leakage:spectra}, the light grey curves show this $E$-mode spectrum with and without the HWP, and each lies on the curve of the symmetric beam with the same HWP setting, except for a bump at $\ell \approx 400$.
This bump is the part of the symmetric beam residual that is correlated with the input sky, as was shown for the residual in Sect.~\ref{sec:validation:residual}.
The pointing matrix interpolates $Q$ and $U$ with the same weights, so averaged over many samples this part acts on both as the same smoothing, which changes the power of the $E$-modes but does not mix them into $B$-modes.
With the HWP, both curves lie two to three times lower, which is consistent with the better separation of $Q$ and $U$ for evenly spread angles.
The level of the symmetric beam is therefore set by its residual, which is dominated by the error of the mapmaking, as in Sect.~\ref{sec:leakage:t2p}.

The curve of the elliptical beam without the HWP lies about five orders of magnitude above the curve of the symmetric beam, so the simulation resolves the leakage caused by the asymmetry as well, and the residuals of the TOD generation and of the mapmaking add to it as in Sect.~\ref{sec:leakage:t2p}.
At higher multipoles the curve shows bumps at $\ell \approx 370$, $670$, and $960$, which correspond to the acoustic peaks of the $E$-mode spectrum, since the leakage caused by the asymmetry carries the $E$-modes into $B$-modes.
The equivalent $r$ of this curve is about $10^{-3}$, about one order of magnitude below the $T \to P$ leakage of the same beam.

Unlike the $T \to P$ leakage, most of this leakage cannot be averaged out by the HWP.
The HWP rotates the polarization angle of the measurement through Eq.~(\ref{eq:HWP_modulation}), but it does not rotate the beam itself.
The orientation of the beam on the sky is still set by $\psi_t$, so the beam smooths $Q$ and $U$ along the same axes as without the HWP, and this mixing of $E$- and $B$-modes remains.
In the right panel, the curve of the elliptical beam with the HWP lies only about two times lower over the range of the fit, at an equivalent $r$ of about $6 \cdot 10^{-4}$.
The bumps at the acoustic peaks, however, mostly disappear, and at $\ell \approx 370$ and $670$ the HWP lowers the curve 10 to 20 times.
We attribute the part of the leakage that follows the $E$-mode spectrum to the dependence of the TOD on $\psi_t$, which the HWP averages out same as for the $T \to P$ leakage, and the smooth part that remains we attribute to the smoothing along the axes of the beam.
The HWP reduces the $T \to P$ leakage about 30 times, so with the HWP the leakage of the elliptical beam from the temperature-only and from the $E$-only sky reach the same level.

Thus, the $E \to B$ leakage of an elliptical beam lies orders of magnitude above the reference level of the symmetric beam, both with and without the HWP.
This reference level is lower than for the $T \to P$ leakage, because the residual of the symmetric beam scales with the sky, and the $E$-only sky is fainter.

\subsection{Discussion}
\label{sec:leakage:discussion}

In this section, a single detector with a perfectly known beam observes a CMB-only sky without noise through an ideal HWP.
In this setup the leakage has only two sources, the asymmetry of the beam and the errors of the TOD generation and of the mapmaking, and the symmetric beam bounds the second from above.
On both leakage paths, from temperature into polarization and from $E$- into $B$-modes, the real-space convolution resolves the leakage of the elliptical beam orders of magnitude above this bound.
We chose the test beam to be strongly elliptical on purpose, so that its leakage stands apart at high contrast.
For both input maps, the leakage of the symmetric beam follows the residual of the mapmaking, the same error that set the difference map in the validation of Sect.~\ref{sec:validation}, so the leakage that the TOD generation itself creates lies below what these tests can resolve.
The TOD-level test of Fig.~\ref{fig:leakage:rotation} shows this explicitly, without the mapmaking, since the TOD generation reproduces the dependence of the elliptical beam on the orientation angle to within about $30$~nK on a dependence of about $35$~$\mu$K.
Therefore, the equivalent $r$ of the elliptical beam measures the leakage of its asymmetry alone.

The simulated leakage behaves as the two coupling mechanisms described at the beginning of this section predict.
The leakage carries the input sky into the $B$-modes, so its spectrum shows the acoustic peaks of the input sky.
The HWP averages out the part of the leakage that depends on the orientation angle, which removes most of the $T \to P$ leakage.
However, the HWP does not rotate the beam, so the $E \to B$ leakage from the smoothing along the axes of the beam remains, and with the HWP the two leakage paths reach the same level.
Without the HWP, in contrast, the $E \to B$ leakage of the elliptical beam lies about one order of magnitude below its $T \to P$ leakage.

The equivalent $r$ of the elliptical beam does not predict the leakage of a real experiment, which is set by the rest of the instrumental systematics and by the analysis.
A real experiment combines many detectors, and the beams of these detectors differ from each other \citep[e.g.,][]{Planck2013VII, Planck2016IV}.
Crosstalk adds to the TOD of each detector weak copies of the signals of other detectors \citep{BICEP2_2015, Elwood_2026}, and the cross-polarization and the sidelobes of the beams interact with an HWP and leave $B$-mode residuals of their own \citep{Duivenvoorden2021}.
The analysis of such an experiment often describes the beam by an idealized model, such as a symmetric beam, and removes only the leakage that this model predicts, as discussed at the beginning of this section.
The leakage from the part of the beam that the model does not describe stays in the maps and biases the results.
For BICEP3, the differences between the beams of paired detectors that the deprojection does not remove still leave an equivalent $r$ between about $10^{-3}$ and $5 \cdot 10^{-3}$ in a preliminary estimate, depending on the set of deprojected modes \citep{Elwood_2026}.
The real-space convolution takes the measured beam pixel map of each detector as it is, so it simulates the leakage of the full beam, including the part that an idealized beam model misses.
Applied to every detector of a focal plane, it also simulates the differences between their beams, so it provides the residual leakage that these differences leave in the maps after the analysis removes the leakage of its beam model.

%% file: sections/conclusion.tex
\section{Conclusions}
\label{sec:conclusion}

We have presented a novel real-space convolution method for precision cosmology experiments that allows the generation of the TOD from a sky map together with the effects of the instrument.
At the pointing of each sample, the method sums the sky with the weights that the instrument sets around this pointing.
Those effects that vary across the sky or during the observation can only be captured at the TOD level, and in this method they enter the TOD as they act in the real observation, without a parametric model of their form.
In this work we applied the method to the beam of a CMB experiment, which extends over the sky around the pointing, and to a rotating HWP, which modulates the polarized signal in time.

The simulation pipeline accepts the beam in the same form as the beam pixel map measured in calibrations \citep[e.g.,][]{Planck2013VII, Planck2016IV, BICEP2Keck2019, Dachlythra2026}, and it can take a separate beam pixel map for each Stokes component.
A parallel transport carries this pixel map to the pointing at each sample, which preserves the shape of the beam everywhere on the sphere, and a correction of the polarization frame keeps $Q$ and $U$ in the local sky frame at the pointing of the detector.
The map is then turned to the orientation angle of the sample, so the orientation of the beam on the sky follows the scan strategy of the experiment and can change from sample to sample.
The method reads only the part of the sky that the beam covers, so it can be applied both to full and to partial sky coverage.
We control the errors of the approximations that remain: the interpolation of the sky map, the pixelization that any measured beam map carries, and the optional clustering of its pixels.

We validated the method against the harmonic convolution for a centered, an offset, and a two-component Gaussian beam.
For all three beams, the sky maps made from the simulated TOD agree with the harmonic reference to the precision that the map comparison can resolve.
The two-component beam has no symmetric transfer function $B_{\ell}$, and it agrees with the total convolution of the same beam pixel map once that expansion resolves the azimuthal structure of the beam, while the real-space convolution needs no such expansion.
For the $30'$ Gaussian beam on a map with $\nside = 1024$, the residual of the TOD against the exact convolution is a few nanokelvin, at about $4.47 \cdot 10^{-5}$ of the RMS of the signal, as shown in Sect.~\ref{sec:validation:residual}.
Because the method evaluates the sky at the exact pointing of each sample, the maps made from the simulated TOD also contain the subpixel error of the pointing matrix, as the maps of real data do.
In this setup that error is about 24 times larger than the residual of the TOD, so it sets the precision of the map comparison.
For polarization, the symmetric beam bounds the leakage that the TOD generation and our mapmaking create together at an equivalent $r$ of about $10^{-5}$ from temperature into polarization and $10^{-8}$ from $E$- into $B$-modes.
An elliptical beam of a single detector leaks far above these bounds, at an equivalent $r$ of about $0.02$ and $10^{-3}$ on the two paths without an HWP.
A rotating HWP lowers the $T \to P$ leakage about 30 times but the $E \to B$ leakage only about two times, since the HWP modulates the polarized signal and does not rotate the beam.
With and without the HWP, these bounds lie two to five orders of magnitude below the leakage of the elliptical beam, and their equivalent $r$ of at most about $10^{-5}$ lies two orders of magnitude below the uncertainty on $r$ of about $10^{-3}$ that upcoming experiments target \citep{SO2026, LiteBIRD2026}.

The most direct extension of this work is the far sidelobes of the beam.
Unlike the main beam, they extend over most of the sphere but vary slowly with direction, and for example, for LiteBIRD the requirement on their knowledge is set for a map resolution of $0.25$~deg$^2$ \citep{Matsuda2025}, much coarser than the sampling that resolves the shape of the main beam.
Coarse beam pixels therefore suffice for the far sidelobes, with fine pixels kept only for compact stray-light features, which allows simulations of the complete beam, from the main lobe to the far sidelobes, with a single beam pixel map.
In particular, the clustering of Sect.~\ref{sec:method:clustering} is well suited to such a beam pixel map, because it merges faint beam pixels into clusters, and the number of clusters grows with the beam power in the area that the map covers and not with the area itself.

Beyond the beam, the sum of each sample can carry any effect that weights the sky around the pointing, and this weighting may change from sample to sample, as for a beam that changes with the angle of the HWP, cross-polarization that couples the Stokes components, or pointing errors such as a random jitter \citep{MacTavish2008} or an error that follows the rotation of the HWP \citep{Stellati2026}.
Because all of these effects act on the same samples, they can be simulated together for every detector of a focal plane, each with its own measured beam.
Such a simulation also contains the differences between the beams of the detectors, which leave the residual leakage of real analyses, as discussed in Sect.~\ref{sec:leakage:discussion}, and the couplings between effects, such as those of a non-ideal HWP \citep{TsangKingSang2026} with the beam.
The observed field itself may also change in time, so the same simulation can include the atmosphere as layers of emission, each observed through the near-field beam of the telescope at the height of the layer.

The implementation of the real-space convolution method is publicly available for CPUs and, within the \furax\ framework \citep{Chanial2026}, for GPUs, and its integration into the \toast\ simulation framework \citep{TOAST} is in progress.
On one GPU, one day of observation of one detector takes roughly 8~s for LiteBIRD and 90~s for the SO SATs.
None of the steps of the method is specific to the CMB, so the same implementations simulate the observation of any sky map by a telescope whose response is known in real space, such as the point spread function of an optical survey, which changes from exposure to exposure with the turbulence of the atmosphere \citep{Mandelbaum2018}, or the beam of a 21-cm intensity-mapping telescope, whose dependence on frequency mixes the bright foregrounds into the cosmological signal \citep{Shaw2015}.
The method therefore provides a single forward model in which the instrument of such an experiment observes the sky, with its known imperfections, as it does in the real observation.

%% file: sections/appendix_spin2.tex
\section{Numerically stable evaluation of the spin-2 correction}
\label{app:spin2}

This appendix derives the closed form of $c_{2\delta}\equiv\cos2\delta$ and $s_{2\delta}\equiv\sin2\delta$ used in Sect.~\ref{sec:method:spin2} (Eq.~\ref{eq:spin2-c2d-s2d}).
A direct evaluation of $\delta$ loses precision at the small angular separations that dominate a beam footprint, because of a factor that diverges as the separation goes to zero and the subtraction of nearly equal terms.
Therefore, we look for an exact expression for $c_{2\delta}$ and $s_{2\delta}$ that is free of inverse trigonometric functions and stays accurate in this regime.

\subsection{Geometry and the transport angle}
\label{app:spin2:exact}

Let the sky pixel and the pointing of the detector have colatitudes and longitudes $(\theta_{\mathrm{p}},\phi_{\mathrm{p}})$ and $(\theta_{\mathrm{d}},\phi_{\mathrm{d}})$, and their difference is then:
\begin{equation}
   \Delta\phi=\phi_{\mathrm{d}}-\phi_{\mathrm{p}},
   \qquad
   \Delta\theta=\theta_{\mathrm{d}}-\theta_{\mathrm{p}}.
\end{equation}
The pixel, the pointing of the detector, and the celestial pole are the three corners of a triangle whose sides are arcs of great circles.
The side opposite the pole is the angular separation $\beta$ between the two pointings, fixed by the spherical law of cosines:
\begin{equation}
   \cos\beta
     = \sin\theta_{\mathrm{p}}\sin\theta_{\mathrm{d}}\cos\Delta\phi
       + \cos\theta_{\mathrm{p}}\cos\theta_{\mathrm{d}}.
   \label{eq:app:cosbeta}
\end{equation}
The angles $\alpha$ and $\gamma$ of this triangle at the pixel and detector corners, respectively, are the angles between the great-circle arc joining the two pointings and the local meridian at each end.
The spin-2 transport angle is their difference, $\delta=\alpha-\gamma$.
Following the conventions of \citet{Lavaux2010}, the spherical laws of sines and cosines provide the sines and cosines of $\alpha$ and $\gamma$ as:
\begin{align}
   \sin\alpha &= \frac{\sin\theta_{\mathrm{d}}\sin\Delta\phi}{\sin\beta},
   \label{eq:app:sinalpha}\\
   \cos\alpha &= \frac{\sin\theta_{\mathrm{d}}\cos\theta_{\mathrm{p}}\cos\Delta\phi
                       - \cos\theta_{\mathrm{d}}\sin\theta_{\mathrm{p}}}{\sin\beta},
   \label{eq:app:cosalpha}\\
   \sin\gamma &= \frac{\sin\theta_{\mathrm{p}}\sin\Delta\phi}{\sin\beta},
   \label{eq:app:singamma}\\
   \cos\gamma &= -\frac{\sin\theta_{\mathrm{p}}\cos\theta_{\mathrm{d}}\cos\Delta\phi
                       - \cos\theta_{\mathrm{p}}\sin\theta_{\mathrm{d}}}{\sin\beta}.
   \label{eq:app:cosgamma}
\end{align}
All four expressions share the factor $1/\sin\beta$, which diverges as $\beta\to0$, the regime that dominates a beam footprint.
The angles $\alpha$ and $\gamma$ are themselves poor intermediates, because each passes through $\pi/2$ when the joining arc meets the meridian at a right angle, with $\tan\alpha$ and $\tan\gamma$ diverging even though their combination $\delta$ stays small.
Therefore, we work with $\tan\delta$, which follows from the tangent subtraction formula as:
\begin{equation}
   \tan\delta = \frac{\tan\alpha-\tan\gamma}{1+\tan\alpha\tan\gamma}.
   \label{eq:app:tandelta}
\end{equation}
Since $\tan\alpha=\sin\alpha/\cos\alpha$ and $\tan\gamma=\sin\gamma/\cos\gamma$, the factor $1/\sin\beta$ cancels in Eq.~(\ref{eq:app:tandelta}).

\subsection{Cancellation-free numerator and denominator}
\label{app:spin2:stable}

For small $\Delta\phi$, the denominators of $\tan\alpha$ and $\tan\gamma$ are differences of nearly equal terms.
Using $\cos\Delta\phi = 1-2\sin^{2}(\Delta\phi/2)$ and $\sin\theta_{\mathrm{d}}\cos\theta_{\mathrm{p}}-\cos\theta_{\mathrm{d}}\sin\theta_{\mathrm{p}}=\sin\Delta\theta$, we can rewrite the two tangents as:
\begin{align}
   \tan\alpha &= \frac{\sin\theta_{\mathrm{d}}\sin\Delta\phi}
                      {\sin\Delta\theta
                       - 2\sin\theta_{\mathrm{d}}\cos\theta_{\mathrm{p}}
                         \sin^{2}\tfrac{\Delta\phi}{2}},\\[2pt]
   \tan\gamma &= \frac{\sin\theta_{\mathrm{p}}\sin\Delta\phi}
                      {\sin\Delta\theta
                       + 2\sin\theta_{\mathrm{p}}\cos\theta_{\mathrm{d}}
                         \sin^{2}\tfrac{\Delta\phi}{2}}.
\end{align}
Writing $\tan\delta=N/D$ and combining the two tangents through Eq.~(\ref{eq:app:tandelta}) over their common denominator $\sin^{2}\Delta\theta\cos\Delta\phi - \sin2\theta_{\mathrm{d}}\sin2\theta_{\mathrm{p}}\sin^{4}(\Delta\phi/2)$, that denominator cancels between $N$ and $D$, and we can then write them as:
\begin{align}
   N &= 2\,\sin\Delta\phi\,
        \bigl(\cos\theta_{\mathrm{d}}+\cos\theta_{\mathrm{p}}\bigr)\,h,
   \label{eq:app:N}\\[2pt]
   D &= \sin^{2}\Delta\theta\,\cos\Delta\phi
        - \sin2\theta_{\mathrm{d}}\,\sin2\theta_{\mathrm{p}}\,
          \sin^{4}\tfrac{\Delta\phi}{2}
        \nonumber\\
     &\quad + \sin\theta_{\mathrm{p}}\sin\theta_{\mathrm{d}}\,\sin^{2}\Delta\phi,
   \label{eq:app:D}
\end{align}
where $h=\sin^{2}(\beta/2)$ is the haversine of the angular separation, which can be written as:
\begin{equation}
   h = \sin^{2}\tfrac{\Delta\theta}{2}
       + \sin\theta_{\mathrm{p}}\sin\theta_{\mathrm{d}}\,
         \sin^{2}\tfrac{\Delta\phi}{2}.
   \label{eq:app:haversine}
\end{equation}

Finally, $\delta$ itself is never needed.
Applying the double-angle identities to $\tan\delta=N/D$ provides $c_{2\delta}$ and $s_{2\delta}$ directly as:
\begin{align}
   c_{2\delta}&=\frac{1-\tan^{2}\delta}{1+\tan^{2}\delta}
              =\frac{D^{2}-N^{2}}{D^{2}+N^{2}},
   \label{eq:app:c2d}\\[2pt]
   s_{2\delta}&=\frac{2\tan\delta}{1+\tan^{2}\delta}
              =\frac{2\,N D}{D^{2}+N^{2}},
   \label{eq:app:s2d}
\end{align}
which need a single reciprocal $1/(N^{2}+D^{2})$ and no division by $\sin\beta$ or by $D$.
When the two pointings coincide, $N$ and $D$ both vanish, and the transport reduces to the identity, $(c_{2\delta},s_{2\delta})=(1,0)$.

\subsection{Implementation form}
\label{app:spin2:impl}

Every quantity in Eqs.~(\ref{eq:app:N})--(\ref{eq:app:s2d}) is expressed through $z=\cos\theta$, $\sin\theta$ and $\phi$ of the two pointings, never through $\theta$ itself.
This is the natural representation in this setting.
\healpix\ returns pixel centers, and the Rodrigues rotation of Sect.~\ref{sec:method:rotation} returns the recentered pointings, directly as $(z=\cos\theta,\,\sin\theta,\,\phi)$, so the colatitude is never recovered through an $\arccos$.
The half-angle of $\Delta\phi$ follows from $\sin(\Delta\phi/2)$ and $\cos(\Delta\phi/2)$, which provide $\sin\Delta\phi$ and $\cos\Delta\phi$ by the double-angle formulas, and the half-angle of $\Delta\theta$ from the chord identity:
\begin{align}
   \sin^{2}\tfrac{\Delta\theta}{2}
     &= \tfrac14\bigl[(\cos\theta_{\mathrm{d}}-\cos\theta_{\mathrm{p}})^{2}
                     + (\sin\theta_{\mathrm{d}}-\sin\theta_{\mathrm{p}})^{2}\bigr],
   \\[2pt]
   \sin^{2}\Delta\theta
     &= 4\sin^{2}\tfrac{\Delta\theta}{2}
        \bigl(1-\sin^{2}\tfrac{\Delta\theta}{2}\bigr).
\end{align}
The differences $\cos\theta_{\mathrm{d}}-\cos\theta_{\mathrm{p}}$ and $\sin\theta_{\mathrm{d}}-\sin\theta_{\mathrm{p}}$ are differences of the input coordinates, so they add no rounding error to the error already in the inputs.
The evaluation then needs two trigonometric functions, the sine and cosine of $\Delta\phi/2$, together with a few multiplications and additions and the single reciprocal of Eqs.~(\ref{eq:app:c2d})--(\ref{eq:app:s2d}).
As $\beta\to0$, both $N$ and $D$ tend to zero, but neither is computed as a difference of nearly equal numbers.
Therefore, each keeps its relative precision in this limit, and so do the ratios of Eqs.~(\ref{eq:app:c2d})--(\ref{eq:app:s2d}), while a direct evaluation of Eqs.~(\ref{eq:app:sinalpha})--(\ref{eq:app:cosgamma}) would lose digits to the $1/\sin\beta$ factor.

%% file: sections/appendix_clustering.tex
\section{Derivations for the beam clustering}
\label{app:clustering}

This appendix defines the projection behind the beam moments of Sect.~\ref{sec:method:clustering}, derives how the clustering changes these moments, and shows how the $C_4$ rotations cancel the error that the clustering adds to the $m=\pm2$ multipoles of the beam.

\subsection{Choice of the projection}
\label{app:clustering:projection}

The offsets $\tvec{x}_s = \operatorname{P}(\uvec{n}_s - \uvec{n}_c)$ of the pixels from the center of the beam $\uvec{n}_c$ are formed by a projection $\operatorname{P}$ onto the tangent plane at $\uvec{n}_c$.
Projections at two different points on a sphere can agree on which point of the plane a given pixel maps to and still disagree on how far two pixels are from each other.
Hence, we choose a projection so that it does not distort the distance between two pixels and the solid angle that one pixel covers.
The beam moments of Eq.~(\ref{eq:moments}) are built from both, so they would inherit distortion in either.
Let $(\uvec{e}_1,\uvec{e}_2)$ be an orthonormal basis of the tangent plane at the center of the beam $\uvec{n}_c$.
We take the offset of a pixel $\tvec{x}_s$ to be its geodesic polar coordinates about $\uvec{n}_c$ in that basis.
The distance of $\tvec{x}_s$ from the origin is then the true arc length along the sphere, and its position angle about the origin is the true position angle on the sphere.

For example, let us take the latitude $y$ and the longitude $x$ of a pixel about the beam center as its two coordinates.
The beam is discretized on a grid with equal steps in $x$ and $y$, whose cells cover a solid angle proportional to $\cos y$, and the weights $b_s$ carry this factor through normalization.
Expanding it as $\cos y \simeq 1 - y^2/2$ lowers the second moment along $y$ by the fourth moment $\langle y^4\rangle$ and along $x$ only by the cross moment $\langle x^2y^2\rangle$, which is three times smaller for a symmetric Gaussian beam.
Hence, this projection produces ellipticity out of a symmetric beam, while in the geodesic polar coordinates a beam that depends only on the angular distance has an exactly isotropic second moment.

\subsection{Connection between $J$ and beam moments}
\label{app:clustering:moments}

Equations~(\ref{eq:centroid}) and (\ref{eq:moments}) introduce two different first moments.
The first is $\vc{\mu}_k$, a three-dimensional vector on the sphere built from the members of a single cluster, along which the algorithm places the representative of that cluster $\uvec{c}_k$.
The second is $\tvec{\mu}$, a two-dimensional vector in the tangent plane built from the beam as a whole.
Its change would correspond to a pointing offset.
The two first moments live in different spaces and are formed from different sets of pixels.
This raises the question of how the beam moments from Eq.~(\ref{eq:moments}) connect to the minimization target of the spherical k-means algorithm $J$ from Eq.~(\ref{eq:kmeans-objective}).

In order to answer this question, we need to consider the two-dimensional offset $\tvec{x}_s = \operatorname{P}(\uvec{n}_s - \uvec{n}_c)$ of a beam pixel $s$ from the beam center, defined in Appendix~\ref{app:clustering:projection}.
The geodesic polar coordinates are not linear across the beam as a whole, whose size can reach angular distances $\theta$ far greater than the size of any single cluster $\rho$.
Across a single cluster at a distance $\theta$ from the beam center, however, they are linear up to a relative error of order $\mathcal{O}(\rho\,\theta)$.

The two-dimensional first moment $\tvec{\mu}_k$ of cluster $k$ is defined as a projection of the three-dimensional first moment $\vc{\mu}_k$ on a tangential plane. Substituting $\tvec{x}_s$ in Eq.~(\ref{eq:centroid}), we get:
\begin{equation}
    \label{eq:mu_transform3Dto2D}
    \tvec{\mu}_k = \sum_{s\in\mathcal{C}_k} b_s\,\operatorname{P}(\uvec{n}_s - \uvec{n}_c) \approx \operatorname{P} \sum_{s\in\mathcal{C}_k} b_s\,\uvec{n}_s = \operatorname{P}\,\vc{\mu}_k = |\vc{\mu}_k|\,\operatorname{P}\uvec{c}_k ,
\end{equation}
where we have used the linearity of $\operatorname{P}$ over the cluster and that $\operatorname{P}\uvec{n}_c = 0$ by definition.
The modulus of the three-dimensional first moment can be found as $|\vc{\mu}_k| = \vc{\mu}_k \cdot \uvec{c}_k$.
Using $|\uvec{n}_s| = |\uvec{c}_k| = 1$ and the linearity of the dot product, we can find:
\begin{equation}
    \label{eq:momentum_modulus}
    |\vc{\mu}_k| = \sum_{s\in\mathcal{C}_k} b_s\,(\uvec{n}_s \cdot \uvec{c}_k) = \sum_{s\in\mathcal{C}_k} b_s\cos\rho_s = W_k-\mathcal{O}(\rho^2),
\end{equation}
where $\rho_s$ is the angular separation between pixel $s$ and the representative of its own cluster.
The remaining error term is of the same order as the one dropped in Eq.~(\ref{eq:kmeans-objective}), so $|\vc{\mu}_k| \approx W_k$ and $\tvec{c}_k \approx \operatorname{P}\uvec{c}_k$.
We can then rewrite $\tvec{\mu}_k$ and $\tvec{c}_k$ as:
\begin{equation}
    \label{eq:mu_k_2D}
    \tvec{\mu}_k = \sum_{s\in\mathcal{C}_k} b_s\,\tvec{x}_s ,
    \qquad
    \tvec{c}_k \approx \frac{\tvec{\mu}_k}{W_k}.
\end{equation}
The two-dimensional cluster representative $\tvec{c}_k$ sits at the weighted mean of the offsets of the pixels in its cluster up to the error term introduced by a chosen projection $\operatorname{P}$.

Since every pixel belongs to exactly one cluster, summing Eq.~(\ref{eq:mu_k_2D}) over $k$ recovers the first moment of the whole beam:
\begin{equation}
    \label{eq:moment_conserved}
    \tvec{\mu} = \sum_s b_s\,\tvec{x}_s = \sum_k \tvec{\mu}_k = \sum_k W_k\,\tvec{c}_k .
\end{equation}
The left hand side is the first moment of the original beam and the right hand side is that of the clustered one, a set of $K$ points of weight $W_k$ at positions $\tvec{c}_k$.
We have demonstrated that the zeroth and first moments of the beam grid do not change after clustering.
Therefore, this operation introduces neither a gain error nor a pointing offset.

Next, let us consider the second beam moment $\mat{M}$.
The offset of a member of a cluster $k$ from its own representative $\tvec{c}_k$ is defined as $\tvec{u}_s = \tvec{x}_s-\tvec{c}_k$.
Substituting it into Eq.~(\ref{eq:moments}), we get:
\begin{align}
   M_{ij} &= \sum_k \sum_{s\in\mathcal{C}_k} b_s\,
             \big(c_{k,i}+u_{s,i}\big)\big(c_{k,j}+u_{s,j}\big)
             \nonumber = \\
          &= \sum_k W_k\,c_{k,i}c_{k,j}
             + \sum_s b_s\,u_{s,i}u_{s,j} + \nonumber \\
          &+ \sum_k \left( c_{k,i} \sum_{s\in\mathcal{C}_k} b_s u_{s,j} + c_{k,j} \sum_{s\in\mathcal{C}_k} b_s u_{s,i} \right),
   \label{eq:parallel-axis}
\end{align}
where the last line is the sum over $k$ of the outer product $\tvec{c}_k \otimes \tvec{\mu}_{k,\mathrm{inside}}$ and its transpose, with $\tvec{\mu}_{k,\mathrm{inside}} = \sum_{s\in\mathcal{C}_k} b_s \tvec{u}_s$, i.e., the first moment created by the offset of the members of the cluster from their own representative.
By the definition of $\tvec{c}_k$ in Eq.~(\ref{eq:mu_k_2D}) this moment is $\tvec{\mu}_k - W_k \tvec{c}_k$, and it vanishes for every cluster up to a relative error of order $\mathcal{O}(\rho\,\theta)$.
Hence, the last line of Eq.~(\ref{eq:parallel-axis}) vanishes.

Drawing a mechanical analogy, Eq.~(\ref{eq:parallel-axis}) can be seen as the parallel axis theorem.
It states that the moment of inertia about any axis is the moment about a parallel axis through the center of mass plus the mass times the squared separation of the two axes.
Applied here, it says that the spread of the pixels about the beam center is the spread of the representatives about that center plus the spread of the pixels about their own representatives.
After clustering the beam keeps only the first sum, since each group $\mathcal{C}_k$ has collapsed to a single point of mass $W_k$ at $\tvec{c}_k$.
The second sum is therefore exactly what is lost during clustering.
We define this inside-cluster spread as:
\begin{equation}
   \Delta M_{ij} = -\,\bar\Sigma_{ij},
   \qquad
   \bar\Sigma_{ij} = \sum_s b_s\,u_{s,i}u_{s,j},
   \label{eq:sigma-bar}
\end{equation}
where $\Delta M_{ij} = M_{ij}^{\mathrm{clust}} - M_{ij}^{\mathrm{orig}}$ is the difference between the second moment of the clustered beam and the original one and $\bar{\mat{\Sigma}}$ is the total scatter of the pixels $s\in\mathcal{C}_k$ about their representatives $\tvec{c}_k$.
We can also rewrite $\bar{\mat{\Sigma}}$ in terms of its cluster representatives:
\begin{equation}
   \bar\Sigma_{ij} = \sum_s b_s\,u_{s,i}u_{s,j} = \sum_k W_k\,\Sigma^{(k)}_{ij},
\end{equation}
where $\mat{\Sigma}^{(k)}$ is the covariance of group $k$ about its own representative.
Here $\mat{\Sigma}^{(k)}$ does not assume anything about the beam shape, beam weights, or the size of the group $\mathcal{C}_k$, and the only assumption that goes into it is that the representative $\tvec{c}_k$ is sitting at the weighted mean of the pixels in its cluster.
Since $\bar{\mat{\Sigma}}$ is a positive semi-definite matrix and is subtracted from $\mat{M}^{\mathrm{orig}}$, the clustered beam is always narrower than the true one.

Comparing Eq.~(\ref{eq:sigma-bar}) with Eq.~(\ref{eq:kmeans-objective}) we can see that:
\begin{align}
    \label{eq:J_and_trace_Sigma}
    J &= \sum_{k=1}^{K}\ \sum_{s\in\mathcal{C}_k} b_s\, \big|\,\uvec{n}_s - \uvec{c}_k\,\big|^{2} = \sum_s b_s\, |\vc{u}_s|^2 \\
    &\approx \sum_s b_s\, |\tvec{u}_s|^2 = \sum_s b_s (u_{s,1}^2 + u_{s,2}^2) = \bar\Sigma_{11} + \bar\Sigma_{22} = \operatorname{tr}\bar{\mat{\Sigma}}, \nonumber
\end{align}
where $\vc{u}_s = \uvec{n}_s - \uvec{c}_k$ is the three-dimensional offset of pixel $s$ from its own representative and $\tvec{u}_s = \operatorname{P}\,\vc{u}_s$ is its image in the tangent plane.
The quantity that the spherical k-means algorithm minimizes is precisely the trace of the second moment deficit, up to relative corrections of order $\mathcal{O}(\theta^{2})$.

\subsection{Cancellation by $C_4$ rotations}
\label{app:clustering:c4}

The added asymmetry cancellation follows from the azimuthal dependence of the harmonic itself.
We can calculate $m = \pm2$ harmonic contribution $b_{\ell 2}$ the beam receives from each pixel as the summand of Eq.~(\ref{eq:bl2}):
\begin{equation}
   F_\ell(\theta_s,\phi_s) = \bar{P}^{\,2}_{\ell}(\cos\theta_s)\, e^{-2i\phi_s},
   \label{eq:c4-summand}
\end{equation}
where $(\theta_s,\phi_s)$ are the geodesic polar coordinates of pixel $s$ about the beam center and $\bar{P}^{\,2}_\ell(\cos\theta_s)$ is the normalized associated Legendre function.
Under every $90^\circ$ rotation the sign of $F_\ell(\uvec{n}_s)$ flips.
We can quantify the error that a cluster $k$ adds to the total as the difference between the contribution of its representative $\uvec{c}_k$ and the contribution of the pixels in its group $s \in \mathcal{C}_k$:
\begin{equation}
   D_k = W_k\,F_\ell(\uvec{c}_k) - \sum_{s\in\mathcal{C}_k} b_s\,F_\ell(\uvec{n}_s),
   \label{eq:c4-cellerror}
\end{equation}
and the total change the clustering makes to $b_{\ell 2}$ harmonic of the beam as a whole is the sum of $D_k$ over all clusters.
On the orbit $g$ of four sibling clusters, every cluster carries the same weight $W_k$ and the exact rotation of the same pixel set.
Hence, the contribution of each $n = 0,\dots,3$ siblings $D_{g^n k}$ is the same contribution $D_k$ with a different sign, and $D_{g^n k} = (-1)^n D_k$.
Summing over all four clusters on an orbit $g$, their error contributions cancel each other, and the total error for that orbit is zero.

The same argument holds for any azimuthal order $m$, for which the four contributions of an orbit add up as $\sum_{n=0}^{3} D_{g^n k} \propto \sum_{n=0}^{3} e^{imn \frac{\pi}{2}}$.
This sum vanishes for every $m$ that is not a multiple of four, while for $m = 0, 4, 8, \dots$ the four contributions add up.
Hence, the $C_4$ rotations remove the error in the $m = \pm 2$ multipoles, which carry the ellipticity of the beam, and leave the error in the width, the $m = 0$ term, which is bounded by one of the calibration targets in Sect.~\ref{sec:method:clustering:calib}.

However, the cancellation is exact only if the four siblings are exact rotations of one another on the sphere carrying equal weight, and the beam grid violates this assumption in two ways.
The grid map exchanges the two angular coordinates while the area factor of Appendix~\ref{app:clustering:projection} follows only one of the coordinates.
The four weights of an orbit siblings are then $b\,\{\cos y,\,\cos x,\,\cos y,\,\cos x\}$ rather than four equal values.
The grid map also preserves the angular distance from the beam center but not the position angle about it, so it is a rotation by $90^\circ$ plus a wobble.
Both departures are of relative order $\theta^2/4$ and both are themselves $m = \pm2$ patterns, and neither averages away on an orbit.
This leaves a floor on the residual.

One of the important conditions for the cancellation is that every orbit is complete, and two requirements follow from that.
First, the rotations are taken around the center of the beam grid, and the beam axis is required to sit on that center pixel of a square grid.
Second, we make the split into main lobe and tail orbit by orbit rather than pixel by pixel as was described in Sect.~\ref{sec:method:clustering:kmeans}.
It is necessary so that the power threshold $f_{\mathrm{tail}}$ never separates the four members of an orbit.

%% file: sections/appendix_healpix.tex
\section{Local geometry of the \healpix\ grid and the interpolation kernels}
\label{app:healpix}

This appendix derives the grid geometry that Sect.~\ref{sec:method:interp:moments} uses.
It gives the two local pixel spacings and their aspect ratio, and the second moments of the two interpolation kernels.

\subsection{The two spacings and the aspect ratio}
\label{app:healpix:spacings}

\healpix\ builds its grid from 12 base resolution pixels of equal area, arranged in three rings of four, one around each pole and one along the equator \citep[Sect.~5]{Gorski2005}.
Each base resolution pixel is divided into $\nside \times \nside$ pixels.
The four base resolution pixels around a pole meet at the pole, and their boundaries divide each polar cap into four quadrants in longitude.
\healpix\ arranges its pixels on $4\nside - 1$ rings of constant colatitude $\theta$, equidistant in longitude within each ring \citep{Gorski2005}.
A ring at height $z = \cos\theta$ holds $4i$ pixels in the polar caps $|z| > 2/3$ and $4\nside$ pixels in the equatorial belt $|z| \le 2/3$, with $i$ the ring index counted from the pole.
The ring index sets the height as $z = 1 - i^2/3\nside^2$ in the cap and $z = 4/3 - 2i/3\nside$ in the belt \citep[Eqs.~4 and 8]{Gorski2005}.
The local spacing along longitude is the ring circumference divided by the number of pixels it holds, $h_\varphi = 2\pi\sin\theta / n_{\mathrm{ring}}$, and the local spacing along colatitude is the separation between neighboring rings, $h_\theta = |\mathrm{d}\theta/\mathrm{d}i|$.
We differentiate the two height laws and obtain the spacings as:
\begin{align}
   h_\varphi &=
   \begin{cases}
      \dfrac{\pi}{2\sqrt{3}\,\nside}\sqrt{1+|z|}, & \text{polar caps},\\[2ex]
      \dfrac{\pi\sin\theta}{2\nside}, & \text{equatorial belt},
   \end{cases}
   \label{eq:app-hphi}\\[3ex]
   h_\theta &=
   \begin{cases}
      \dfrac{2}{\sqrt{3}\,\nside\sqrt{1+|z|}}, & \text{polar caps},\\[2ex]
      \dfrac{2}{3\nside\sin\theta}, & \text{equatorial belt}.
   \end{cases}
   \label{eq:app-htheta}
\end{align}
The product of the two is the same in both regimes and at every point on the sphere, and can be written as:
\begin{equation}
   h_\varphi\,h_\theta = \frac{\pi}{3\nside^{2}} = \Omega_{\mathrm{pix}} \equiv h^{2},
   \label{eq:app-equal-area}
\end{equation}
which is the equal-area property of the pixelization written locally.
Therefore, the two spacings are not independent, and the grid has a single free local parameter.
We take it to be the aspect ratio $A = h_\varphi/h_\theta$, so that $h_\varphi = h\sqrt{A}$ and $h_\theta = h/\sqrt{A}$.
Dividing Eq.~(\ref{eq:app-hphi}) by Eq.~(\ref{eq:app-htheta}), we can write the aspect ratio as:
\begin{equation}
   A =
   \begin{cases}
      \dfrac{\pi\left(1+|z|\right)}{4}, & \text{polar caps},\\[2ex]
      \dfrac{3\pi\sin^{2}\theta}{4}, & \text{equatorial belt}.
   \end{cases}
   \label{eq:app-aspect}
\end{equation}
The aspect ratio falls from $3\pi/4$ at the equator to $5\pi/12$ at the cap boundary $|z| = 2/3$, and rises again to $\pi/2$ at the pole.
It never reaches unity, so a \healpix\ pixel is nowhere locally square, and it is closest to square at the polar cap boundary.

The two spacings also set the highest multipole that the grid samples along each direction.
The Nyquist multipole $\pi/h_\theta$ set by the spacing between rings is at least $3.5\,\nside$ by Eq.~(\ref{eq:app-htheta}), so it lies above $\ell_{\mathrm{max}} = 3\nside$ everywhere on the sphere, while a ring of at most $4\nside$ pixels resolves azimuthal orders only up to $2\nside$, which lies below $\ell_{\mathrm{max}}$ everywhere.
Hence, on a map band limited at $\ell_{\mathrm{max}} = 3\nside$, the subpixel error of Sect.~\ref{sec:method:interp:moments} aliases power along longitude alone.
This is a property of the grid, so it holds for both interpolation kernels.

\subsection{Second moments of the interpolation kernels}
\label{app:healpix:kernels}

The weights of Eq.~(\ref{eq:interp-kernel}) depend on where the target direction falls inside its pixel.
That position changes from one sample to the next, so the moments below are averaged over it.
We obtain them as:
\begin{equation}
    \mat{Z}^{\mathrm{bil}} = \mathrm{diag}\!\left(\frac{h_\varphi^2}{6},\ \frac{h_\theta^2}{6}\right),
    \qquad
    \mat{Z}^{\mathrm{nn}}_{\mathrm{belt}} = \mathrm{diag}\!\left(\frac{h_\varphi^2}{24},\ \frac{h_\theta^2}{6}\right),
    \label{eq:kernel-moments-values}
\end{equation}
where the first entry is along longitude and the second along colatitude.
$\mat{Z}^{\mathrm{bil}}$ holds everywhere on the sphere, while $\mat{Z}^{\mathrm{nn}}_{\mathrm{belt}}$ holds only in the equatorial belt, and we derive its polar cap form $\mat{Z}^{\mathrm{nn}}_{\mathrm{cap}}$ below.

Bilinear interpolation splits the weight linearly along each of the two grid directions, so its kernel is the product of two one-dimensional triangular kernels and one direction can be treated at a time.
Let the two nodes of that direction be separated by $h$, and let the target direction sit a fraction $s$ of the way from the first node to the second.
The two nodes then lie at the displacements $-sh$ and $(1-s)h$, and they carry the weights $1-s$ and $s$.
The moments of Eq.~(\ref{eq:interp_moments}) in that direction can then be written as:
\begin{align}
   \zeta(s) &= -(1-s)\,sh + s\,(1-s)h = 0,
   \label{eq:app-bil-nu}\\[1ex]
   Z(s) &= (1-s)\,s^{2}h^{2} + s\,(1-s)^{2}h^{2} \nonumber\\
        &= s(1-s)\,h^{2}.
   \label{eq:app-bil-k}
\end{align}
The first moment vanishes at every $s$.
The second moment does not, and its average over $s$ uniform on $[0,1]$ is:
\begin{equation}
   \big\langle Z \big\rangle = h^{2}\int_{0}^{1} s(1-s)\,\mathrm{d}s = \frac{h^{2}}{6}.
   \label{eq:app-bil-avg}
\end{equation}
Applying Eq.~(\ref{eq:app-bil-avg}) along longitude with the spacing $h_\varphi$ and along colatitude with the ring spacing $h_\theta$ provides $\mat{Z}^{\mathrm{bil}}$ of Eq.~(\ref{eq:kernel-moments-values}).

The nearest pixel kernel is the pixel cell itself, because the scheme reads the center of whichever cell contains the target direction.
Its second moment is the second moment of the cell about its own center, with the target direction uniform inside the cell.
A \healpix\ pixel is the unit cell of a lattice indexed by two integers that run along the north-east and north-west directions of a base resolution pixel \citep[Eqs.~13 and 14]{Gorski2005}.
We write $\xi$ and $\eta$ for the offsets of the target direction from the pixel center along these two directions, so that the pixel is the square $[-1/2,\,1/2]^{2}$ in these coordinates.
The \healpix\ grid is built on an area preserving projection \citep{Gorski2005}, so a target direction spread uniformly over the pixel is spread uniformly over that square, and $\xi$ and $\eta$ are independent and uniform on $[-1/2,\,1/2]$.
A variable uniform on an interval of unit length has variance $1/12$, so the second moments of the offsets are:
\begin{equation}
   \big\langle \xi^{2}\big\rangle = \big\langle \eta^{2}\big\rangle = \frac{1}{12},
   \qquad
   \big\langle \xi\eta\big\rangle = 0.
   \label{eq:app-uniform}
\end{equation}

In the equatorial belt the number of pixels per ring is the same on both rings that bound a cell, so the two indices map to the tangent plane linearly.
Their sum advances the ring and their difference advances the longitude, and the cell is the rhombus with half diagonals $h_\varphi/2$ along longitude and $h_\theta$ along colatitude, which can be written as:
\begin{equation}
   \tvec{u} = \left(\frac{h_\varphi}{2}\left(\xi - \eta\right),\ h_\theta\left(\xi + \eta\right)\right).
   \label{eq:app-cell}
\end{equation}
Inserting Eq.~(\ref{eq:app-uniform}), we obtain the second moments of the cell as:
\begin{equation}
   \big\langle u_\varphi^{2}\big\rangle = \frac{h_\varphi^{2}}{24},
   \qquad
   \big\langle u_\theta^{2}\big\rangle = \frac{h_\theta^{2}}{6},
   \label{eq:app-nn-belt}
\end{equation}
\begin{equation}
   \big\langle u_\varphi u_\theta\big\rangle
   = \frac{h_\varphi h_\theta}{2}\left(\big\langle \xi^{2}\big\rangle - \big\langle \eta^{2}\big\rangle\right) = 0,
   \label{eq:app-nn-belt-cross}
\end{equation}
which is $\mat{Z}^{\mathrm{nn}}_{\mathrm{belt}}$ of Eq.~(\ref{eq:kernel-moments-values}).
The colatitude entry repeats the bilinear one of Eq.~(\ref{eq:app-bil-avg}) because the rhombus is a diamond whose width shrinks linearly away from its own ring, so its marginal along colatitude is the same triangular kernel that bilinear interpolation builds explicitly.

In the polar caps the number of pixels per ring changes from ring to ring, and the map from the two indices to the tangent plane is no longer linear, and it can be written as:
\begin{equation}
   \xi = t\,\tau,
   \qquad
   \eta = (1-t)\,\tau,
   \qquad
   \tau = \nside\sqrt{3\left(1-|z|\right)}.
   \label{eq:app-cap-map}
\end{equation}
Here $\tau$ is the ring index of Sect.~\ref{app:healpix:spacings} treated as a continuous variable, obtained by inverting the height law $z = 1 - i^{2}/3\nside^{2}$, and $t \in [0,1]$ is the position of the pixel within the quadrant of its base resolution pixel.
A ring of the cap holds $\tau$ pixels per quadrant, so the longitude displacement is $u_\varphi = h_\varphi\,\tau\,\delta t$ while the colatitude displacement stays $u_\theta = h_\theta\,\delta\tau$.
We differentiate Eq.~(\ref{eq:app-cap-map}) and obtain:
\begin{equation}
   \delta\tau = \delta\xi + \delta\eta,
   \qquad
   \delta t = \frac{(1-t)\,\delta\xi - t\,\delta\eta}{\tau}.
   \label{eq:app-cap-diff}
\end{equation}
Inserting Eq.~(\ref{eq:app-uniform}) again, we obtain the moments of the polar cap cell as:
\begin{equation}
   \big\langle u_\varphi^{2}\big\rangle = h_\varphi^{2}\,\frac{(1-t)^{2} + t^{2}}{12},
   \qquad
   \big\langle u_\theta^{2}\big\rangle = \frac{h_\theta^{2}}{6},
   \label{eq:app-nn-cap}
\end{equation}
\begin{equation}
   \big\langle u_\varphi u_\theta\big\rangle = h_\varphi h_\theta\,\frac{1 - 2t}{12}.
   \label{eq:app-nn-cap-cross}
\end{equation}
The colatitude moment is the same as in the equatorial belt, while the longitude moment takes the belt value $h_\varphi^{2}/24$ at the middle of a quadrant and widens to $h_\varphi^{2}/12$ at its edges, and its average over $t$ uniform on $[0,1]$ is:
\begin{equation}
   \big\langle u_\varphi^{2}\big\rangle_{\mathrm{cap}} = \frac{h_\varphi^{2}}{18} = \frac{4}{3}\cdot\frac{h_\varphi^{2}}{24}.
   \label{eq:app-nn-cap-avg}
\end{equation}
The cross term of Eq.~(\ref{eq:app-nn-cap-cross}) changes sign across each quadrant and vanishes on the same average.
Therefore, an individual polar cap cell is sheared, but the shear averages out of the direction-averaged transfer function of Eq.~(\ref{eq:interp-transfer}), and the second moment of the nearest pixel kernel in the polar caps can be written as:
\begin{equation}
   \mat{Z}^{\mathrm{nn}}_{\mathrm{cap}} = \mathrm{diag}\!\left(\frac{h_\varphi^2}{18},\ \frac{h_\theta^2}{6}\right),
   \label{eq:kernel-moments-nn-cap}
\end{equation}
which differs from its belt counterpart of Eq.~(\ref{eq:kernel-moments-values}) only in the longitude entry.

%% file: sections/appendix_other_interp.tex
\section{Other interpolation methods}
\label{app:other_interp}

The two interpolation schemes of Sect.~\ref{sec:method:interp} act directly on the irregular \healpix\ pixelization, whose varying pixel spacing limits the accuracy attainable.
We considered several alternative interpolators that handle the sphere geometry differently, but none of them was adopted, for the reasons given below.

\subsection{Bicubic interpolation}
\label{app:other_interp:bicubic}

A bicubic interpolation, using a Keys kernel \citep{Keys1982} over a local patch of the order of a few tens of pixels, can in principle reach higher accuracy than the bilinear scheme. 
The Keys kernel is an interpolation over a Catmull-Rom spline, which has the property that it passes through the points it interpolates over. 
This property makes a Catmull-Rom spline preferable to the more commonly used B-spline.
We require this passing by construction of the interpolation problem, where we assume that the map pixel values are exact, and we need to find a smoothly varying function between these points. 
In order to apply it, a local sky patch is projected onto a gnomonic tangent plane, and the interpolation is applied there. 
However, the points that feed it remain unevenly spaced \healpix\ pixels.
The regular-grid assumption built into the kernel is therefore violated, which biases the result and makes it unsuitable for the analysis.
The natural approach is then to first resample the sky onto an equidistant cylindrical projection (ECP) grid, also known as the CAR grid, which is regular in latitude and longitude, and to apply the bicubic kernel there, similar to \cite{Muciaccia1997}.
This would restore the conditions the kernel requires, but it adds a global resampling of the sky onto a separate grid that must be precomputed and stored ahead of the convolution.
We did not pursue this route, preferring an interpolator that acts natively on the \healpix\ map without an auxiliary grid.

\subsection{Optimal statistical interpolation}
\label{app:other_interp:lavaux}

\citet{Lavaux2010} introduced an optimal statistical interpolation on the sphere, developed for CMB lensing.
It predicts the value at the displaced direction as a minimum-variance estimate from neighboring pixels under the theory of isotropic Gaussian random fields, and it supports fields of arbitrary spin.
The optimality is thus tied to that statistical model, which takes the field covariance as input and holds only when the field is an isotropic Gaussian realization.
The sky we convolve does not satisfy that condition, because foregrounds and compact sources are markedly non-Gaussian, so the assumption underpinning the method does not hold and we did not adopt it.

\subsection{Taylor expansion about the pixel center}
\label{app:other_interp:taylor}

Another method, also in the context of CMB lensing, was proposed by \citet{Naess2013}.
They interpolate by Taylor expanding the map about the nearest pixel center and evaluating the small residual offset to the target direction.
The expansion order $n$ then sets the residual to $\mathcal{O}(h^{n+1})$ and hence the accuracy of the scheme. 
At first order this matches the accuracy of the bilinear interpolation that scales as $\mathcal{O}(h^{2})$.
So to achieve the full strength of the method, higher expansion orders are required, which means higher order map derivatives. 
\citet{Naess2013} compute these derivatives through repeated spherical harmonic transforms of the map, and each Stokes component is expanded independently.
Derivatives computed by spherical harmonic transforms of a partially observed map include the edge of the observed region, so near this edge they differ from the derivatives of the sky.
We designed our method to operate on the map itself and to require only the observed pixels, so that it applies equally to partially observed or masked maps.
For this reason we did not retain the expansion.
At order zero the expansion reduces to the nearest pixel lookup, and \citet{Naess2013} find that it does not reproduce the $BB$ power spectrum at any scale, even at their highest resolution.

\subsection{Evaluation in harmonic space}
\label{app:other_interp:harmonic}

Finally, we can find the value of the sky map in any direction exactly in harmonic space, the approach underlying the \texttt{totalconvolve} algorithm \citep{Prezeau2010}.
In our tests this was realized through the NUFFT synthesis of \texttt{ducc0} \citep{Reinecke2023}, treating $I$ as spin~0 and $Q,U$ as spin~2, with the accuracy set by a tunable tolerance.
However, it runs about 30 times slower than the bilinear kernel.
The convolution evaluates the sky at every beam pixel for every TOD sample, so for a full scan this slowdown adds up to a prohibitive cost.

%% file: sections/appendix_pointing.tex
\section{Interpolation error of the pointing matrix}
\label{app:pointing}

\begin{figure}
    \centering
    \includegraphics[width=\linewidth]{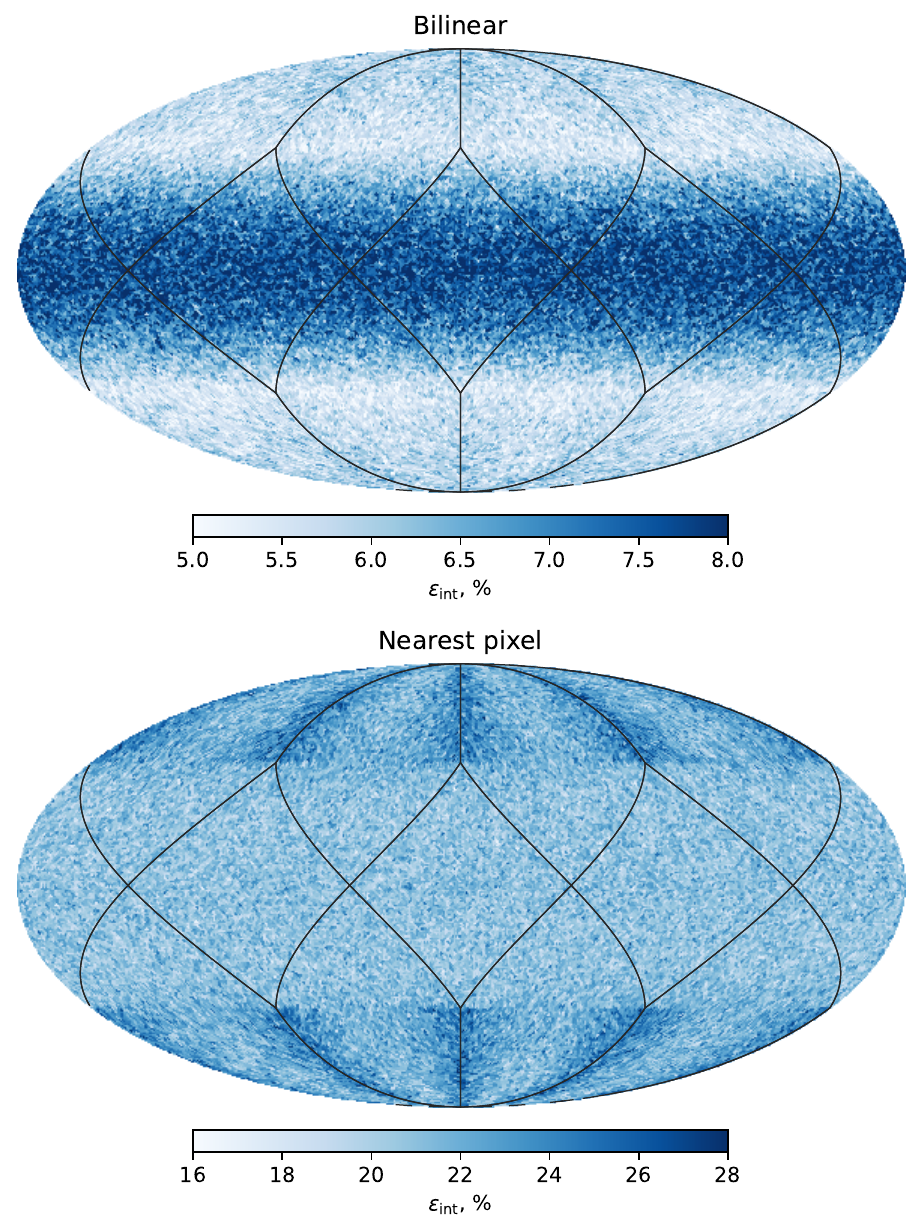}
    \caption{Relative interpolation error $\varepsilon_{\mathrm{int}}$ of Eq.~(\ref{eq:app-eps}) for bilinear interpolation (top panel) and the nearest pixel lookup (bottom panel), at $\nside = 1024$ on a white noise map band limited at $\ell_{\mathrm{max}} = \nside$, averaged over regions of $\nside = 64$ and six sky realizations.
    The black lines are the boundaries of the 12 base resolution pixels.
    The bilinear error is largest at the equator and smallest near the boundary of the polar caps.
    The nearest pixel error is nearly uniform over the equatorial belt, higher in the polar caps, and highest along the boundaries of the base resolution pixels in the caps.
    The two panels have separate color scales, and the bilinear error is lower than the nearest pixel error everywhere on the sky.}
    \label{fig:app-eps}
\end{figure}

The pointing matrix of the mapmaking in Sect.~\ref{sec:validation} reads the map once per sample.
Unlike the TOD generator, which averages the subpixel error over many beam nodes, it therefore commits the total error of a single interpolation, the interpolation transfer function term together with the subpixel error.
This total error sets the sensitivity of the map comparison in Sect.~\ref{sec:validation}.
We measure this total error through the relative interpolation error at a direction $\uvec{n}$, defined as:
\begin{equation}
   \varepsilon_{\mathrm{int}}(\uvec{n}) = \sqrt{\frac{\big\langle \left(m[\uvec{n}'] - m(\uvec{n}')\right)^{2} \big\rangle_{\uvec{n}' \in \mathcal{O}(\uvec{n})}}{\big\langle m^{2} \big\rangle}},
   \label{eq:app-eps}
\end{equation}
where the average in the numerator runs over target directions $\uvec{n}'$ spread uniformly inside the $\nside = 64$ pixel $\mathcal{O}(\uvec{n})$ that contains $\uvec{n}$ and over sky realizations, and the average in the denominator runs over the whole sky.
The interpolated value $m[\uvec{n}']$ follows from Eq.~(\ref{eq:interp-kernel}), and we compute the exact value $m(\uvec{n}')$ by harmonic synthesis at the target direction with \texttt{ducc0} \citep{Reinecke2023}.
For the sky signal we use a map with white noise spectrum $C_{\ell}$, which has equal power at every multipole up to $\ell_{\mathrm{max}} = \nside$ and none above.
Such a sky has no preferred scale below the band limit, so at a given band limit $\varepsilon_{\mathrm{int}}$ depends only on the interpolation kernel and on the geometry of the grid.
Figure~\ref{fig:app-eps} shows $\varepsilon_{\mathrm{int}}$ at $\nside = 1024$.

The leading error of the nearest pixel lookup is the pointing offset $\tvec{\zeta}\cdot\nabla m$ of Eq.~(\ref{eq:interp-expansion}), where $\tvec{\zeta}$ is the displacement from the target direction to the pixel center.
For a statistically isotropic sky its variance is proportional to the second moment of the cell $\langle u_\varphi^{2}\rangle + \langle u_\theta^{2}\rangle$ of Eqs.~(\ref{eq:app-nn-belt}) and (\ref{eq:app-nn-cap}).
In the equatorial belt this sum is $h^{2}\left(A/24 + 1/6A\right)$, so $\varepsilon_{\mathrm{int}}$ changes by less than $5\%$ across the belt and stays near $21\%$.
In the polar caps the longitude moment widens from the belt value at the middle of each quadrant to $h_\varphi^{2}/12$ at its edges, which are the boundaries of the base resolution pixels.
The cap average of Eq.~(\ref{eq:app-nn-cap-avg}) is $4/3$ of the belt value, so the error rises over the whole cap to about $22.5\%$, and it rises most along the boundaries of the base resolution pixels, where it reaches about $24\%$.

The leading error of bilinear interpolation is of second order in the pixel spacings, and its distribution follows the aspect ratio $A$ of Eq.~(\ref{eq:app-aspect}).
Both the interpolation transfer function term and the subpixel error scale as $h_\varphi^{2}$ and $h_\theta^{2}$.
The product of the two spacings is fixed by Eq.~(\ref{eq:app-equal-area}), so the error grows as the pixel departs from a square.
Hence $\varepsilon_{\mathrm{int}}$ reaches its maximum of about $7.7\%$ at the equator, where $A = 3\pi/4$.
It reaches its minimum of about $5.5\%$ near the boundary of the polar caps, where the pixels are closest to square, and it rises slightly toward the pole, where $A = \pi/2$.
Unlike the nearest pixel cell of Eq.~(\ref{eq:app-nn-cap}), the average bilinear moments of Eq.~(\ref{eq:app-bil-avg}) do not depend on the position inside the base resolution pixel, and the boundaries of the base resolution pixels are barely visible in the bilinear map.
These boundaries appear in the subpixel error alone, as the TOD residual of Fig.~\ref{fig:validation_residual} shows, in which the interpolation transfer function term cancels.

The larger subpixel error along the boundaries of the base resolution pixels follows from how neighboring rings are offset in longitude.
We measure this offset by the difference of the two fractions of Eq.~(\ref{eq:bilinear}), $\Delta f_\varphi = f_\varphi^{\rm b} - f_\varphi^{\rm a}$, which is the offset between the pixel centers of ring b and ring a in units of their longitude spacing, defined up to a whole number.
In the equatorial belt $\Delta f_\varphi = 1/2$ everywhere, while in the polar caps $\Delta f_\varphi$ changes across each quadrant, from zero at its edges, which are the boundaries of the base resolution pixels, to $1/2$ at its middle.
The part of the subpixel error that depends on $\Delta f_\varphi$ comes from the longitude second moment $Z(f) = f(1-f)\,h_\varphi^2$ of Eq.~(\ref{eq:app-bil-k}) on each ring, which changes with the position of the sample along the ring.
When $\Delta f_\varphi = 1/2$, the second moments of the two rings change out of phase, so their variations partly cancel in the weighted sum of Eq.~(\ref{eq:bilinear}).
When $\Delta f_\varphi = 0$, they change together, and the subpixel error of a single read is largest.
The amplitude of the subpixel error also depends on the local sky, because it acts on the second derivatives of the sky in Eq.~(\ref{eq:interp-expansion}).

The values of $\varepsilon_{\mathrm{int}}$ depend on the band limit of the sky.
The error of the nearest pixel lookup is of first order in $h$, and the error of bilinear interpolation is of second order $h^2$, so the bilinear error falls faster as the sky becomes smoother.
A sky observed through an instrumental beam gains an additional smoothing as compared to the unsmoothed white noise used in Fig.~\ref{fig:app-eps}, and the gap between the two kernels is wider on it.
Thus, bilinear interpolation keeps the smaller error in every region of the sphere at every band limit that a map at a given resolution can carry.